\pdfoutput=1
\documentclass[aps,prx,twocolumn,superscriptaddress,nofootinbib,longbibliography]{revtex4-2}
\usepackage[colorlinks=true,citecolor=blue,linkcolor=blue,urlcolor=blue]{hyperref}
\usepackage{amsmath, amssymb}
\usepackage{graphicx, nicefrac, textcomp}
\usepackage{mwe}
\usepackage{braket}
\usepackage{color}
\usepackage{dcolumn}
\usepackage[utf8]{inputenc}
\usepackage[T1]{fontenc}
\usepackage{float}
\usepackage{dsfont}
\usepackage[version=4]{mhchem}
\usepackage[toc,page]{appendix}
\usepackage[utf8]{inputenc}
\usepackage[margin=1in]{geometry}
\usepackage[table]{xcolor} %
\usepackage{graphicx}
\usepackage{tikz}
\usetikzlibrary{shapes,arrows,positioning}
\usepackage{amsmath}
\usepackage[normalem]{ulem}

\usepackage{algorithm}
\usepackage[noend]{algpseudocode}  %
\usepackage{algpseudocode}

\usepackage{etoolbox}
\newenvironment{widealgorithm}[1][tbp]%
  {\begin{figure*}[#1]\begin{minipage}{\textwidth}\begin{algorithm}[H]}%
  {\end{algorithm}\end{minipage}\end{figure*}}

\definecolor{tableheader}{gray}{0.80}
\definecolor{sectionheader}{gray}{0.88}
\definecolor{rowgray}{gray}{0.95}

\DeclareMathOperator*{\argmin}{arg\,min}

\usepackage{amsthm}
\usepackage{booktabs}
\usepackage{siunitx}
\newtheoremstyle{slemma}%
  {\topsep}{\topsep}%
  {\itshape}{}%
  {\bfseries}{.}%
  { }%
  {\underline{\thmname{#1}~\thmnumber{#2}}\thmnote{ (#3)}}%
\theoremstyle{slemma}
\newtheorem{lemma}{Lemma}
\newtheorem{theorem}[lemma]{Theorem}
\newtheorem{proposition}[lemma]{Proposition}
\newtheorem{corollary}[lemma]{Corollary}

\newtheoremstyle{boldremark}%
  {\topsep}{\topsep}%
  {\normalfont}{}%
  {\bfseries}{.}%
  { }%
  {}%
\theoremstyle{boldremark}
\newtheorem{remark}{Remark}

\theoremstyle{plain}

\begin{document}

\title{MEC-FIRES: Shape-Adaptive QM/MM Boundaries from Minimum-Volume Enclosing Convex Surfaces}

\author{Anoop Ajaya Kumar Nair}
\email{mailanoopanair@gmail.com}
\affiliation{Science Institute and Faculty of Physical Sciences, University of Iceland, 107 Reykjav\'ik, Iceland}

\author{André Wark}
\affiliation{Nanoscience Center, Department of Chemistry, University of Jyväskylä, P.O. Box 35 (YN), 40014 Jyväskylä, Finland}

\author{Yorick Schmerwitz}
\affiliation{Max-Planck-Institut f\"ur Kohlenforschung, 45470 M\"ulheim an der Ruhr, Germany}

\author{Elvar Örn J\'onsson}
\email{elvarorn@hi.is}
\affiliation{Science Institute and Faculty of Physical Sciences, University of Iceland, 107 Reykjav\'ik, Iceland}

\begin{abstract}
\noindent\textbf{Abstract.}\ Hybrid quantum mechanics/molecular mechanics (QM/MM) simulations of liquids
need a boundary that keeps mobile solvent molecules in their assigned regions
without perturbing the sampled ensemble. The Scattering-Adapted Flexible Inner
Region Ensemble Separator (SAFIRES) achieves this through elastic collisions,
but its spherical boundary, centred on a designated solute, encloses excess
solvent around anisotropic solutes, and it requires a reformulated propagator.
Here we present MEC-FIRES, in which the QM/MM boundary is the minimum-volume
enclosing ellipsoid (MVEE) of the centres of mass of the QM molecules, refitted
at every time step so that its shape follows the QM region without a central
solute. The MVEE is computed by a primal--dual interior-point method that
converges in a few tens of Newton steps and makes the boundary a smooth function
of the molecular positions. Boundary crossings are resolved within the time step
by splitting the drift of a standard kick--drift--kick integrator at the moments
of contact. A step without collisions reduces exactly to the unmodified
integrator, and no additional force evaluations are needed. At each contact,
momentum is exchanged pairwise along the local surface normal or, when several
QM molecules shape the boundary, through a multi-body collision. Both rules
conserve total linear momentum exactly and, without friction, the kinetic energy.
For liquid TIP3P water, the radial distribution functions around the QM region
match those of an unconstrained reference within statistical precision. Over
more than 1400 boundary collisions, the total energy, the QM-region temperature
and the total momenta agree with the reference within two standard errors.
MEC-FIRES therefore maintains the canonical ensemble while continually
separating the QM and MM regions.
\end{abstract}

\maketitle

\section{Introduction}

Understanding complex chemical and biological processes such as enzymatic catalysis, photoinduced electron transfer, and bond cleavage within macromolecular environments requires theoretical models capable of capturing localized electronic structure changes without sacrificing the contextual influence of a large and responsive surrounding matrix. Fully quantum mechanical (QM) approaches provide the requisite electronic detail for bond breaking and formation, yet they remain computationally intractable for systems comprising thousands of atoms. Conversely, classical molecular mechanics (MM) force fields efficiently simulate large-scale conformational dynamics but fundamentally lack the quantum description necessary to model chemical reactivity. To bridge this formidable gap, the Quantum Mechanics/Molecular Mechanics (QM/MM) hybrid methodology partitions the molecular system into a chemically active core region treated with high-level QM and a vast environment described by MM \cite{Warshel1976}. This dual-resolution framework uniquely reconciles the conflicting demands of computational cost and chemical accuracy, establishing QM/MM as an indispensable cornerstone of modern computational chemistry and biophysics \cite{Warshel2014,Senn2009, Kubar2023, Brunk2015, Lin2007}.

Since systems are partitioned into distinct regions (generally QM and MM), a critical challenge in these multi-scale methods involves managing the boundary where the different regions meet, particularly when mobile particles like solvent molecules attempt to cross between domains. Allowing particles to freely cross while changing their theoretical description introduces severe discontinuities in potential energy and atomic forces \cite{bernstein2012qm}, threatening energy conservation unless expensive smoothing or buffer techniques are applied \cite{Mones2015, Duster2017}.

To address these boundary artifacts, restrictive methods have been developed that prevent particles from crossing entirely while maintaining fixed theoretical assignments \cite{Rowley2012, shiga2013boundary1, shiga2013boundary2, takahashi2019calculation, Kirchhoff2021}. A prominent example is the Flexible Inner Region Ensemble Separator (FIRES) introduced by Rowley et.al \cite{Rowley2012}. In the original implementation of FIRES, particles are confined within their assigned regions using a penalty potential (harmonic restraint) that activates near the boundary, which dynamically expands (or contracts) based on the outermost particle of the inner domain. By ensuring that the same chemical species is present on both sides of the boundary, FIRES can theoretically recover correct average thermodynamic and statistical properties without altering the computational methodology for individual particles.

Despite its conceptual elegance, standard implementations of FIRES rely on soft restraining potentials rather than instantaneous boundaries, which can lead to artificial particle accumulation, bunching, and localized density distortions near the separator (evident as a kink in the radial distribution functions (RDF) \cite{Kirchhoff2021}). When particles push against these soft penalties, the local phase space distribution deviates from the true unconstrained ensemble, compromising structural properties. Furthermore, capturing rapid boundary interactions accurately with standard fixed time-step propagators requires excessively small time steps, dramatically increasing computational costs \cite{Tuckerman1992}. The FIRES algorithm was subsequently improved to include smooth minimum and
maximum functions that remove the force discontinuities of the original
restraint, nonspherical, molecularly shaped boundaries, multicomponent
solvents, and an offset of the half-harmonic potential that corrects for the
penetration of impacting molecules (sFIRES)~\cite{Giese2026}. This removes
the RDF artifacts of FIRES and conserves energy with a 2~fs time step, but
the boundary remains a soft restraint that reproduces the hard-wall limit
only for infinite force constant and smoothing exponent~\cite{Giese2026}.

The Scattering-Adapted Flexible Inner Region Ensemble Separator (SAFIRES) was developed to overcome these limitations by replacing soft penalty potentials with rigorous, instantaneous elastic collisions \cite{Kirchhoff2021}. In the SAFIRES framework, the boundary acts as an idealized separator that mediates elastic collisions, ensuring that particles approaching the interface are instantaneously redirected back into their respective regions (explained in section \ref{subsec:SAFIRES}). This hard-wall collision mechanism rigorously conserves total energy without permitting particles to cross or accumulate nonphysically at the boundary \cite{Kirchhoff2021}.

The implementation of SAFIRES relies on a multiple-time-step propagation
algorithm in which the integration time step is solved to precisely
identify the exact moment a collision occurs~\cite{Kirchhoff2021}. This
requires the particles to move along straight lines within each partial
step, so the propagation step is modified such that forces are evaluated
only at full time steps. When the time step is held constant, the scheme
reduces exactly to the Langevin algorithm of Vanden-Eijnden and
Ciccotti~\cite{langevin}, and to velocity Verlet for zero friction. By rigorously enforcing the theoretical premise of boundary-based separation through exact scattering events, SAFIRES reproduces unconstrained reference simulations across various systems such as Lennard-Jones liquids and TIP4P water models without introducing significant deviations in particle density or local solvent structure \cite{Kirchhoff2021}. Two aspects of SAFIRES nevertheless limit its use in QM/MM simulations.
First, its boundary is a sphere centred on a designated solute (or a plane
for slab geometries). Around elongated or flattened solutes, a sphere must
enclose far more solvent than the solvation shell requires, and every
additional QM molecule adds to the cost of the electronic structure
calculation~\cite{Barone2026}. Second, locating the collisions requires a
reformulated propagator in which positions advance along a precomputed
propagating vector, so SAFIRES cannot be combined with an existing
integrator without modifying it~\cite{Kirchhoff2021}.

\begin{figure*}
    \centering
    \includegraphics[width=1\linewidth]{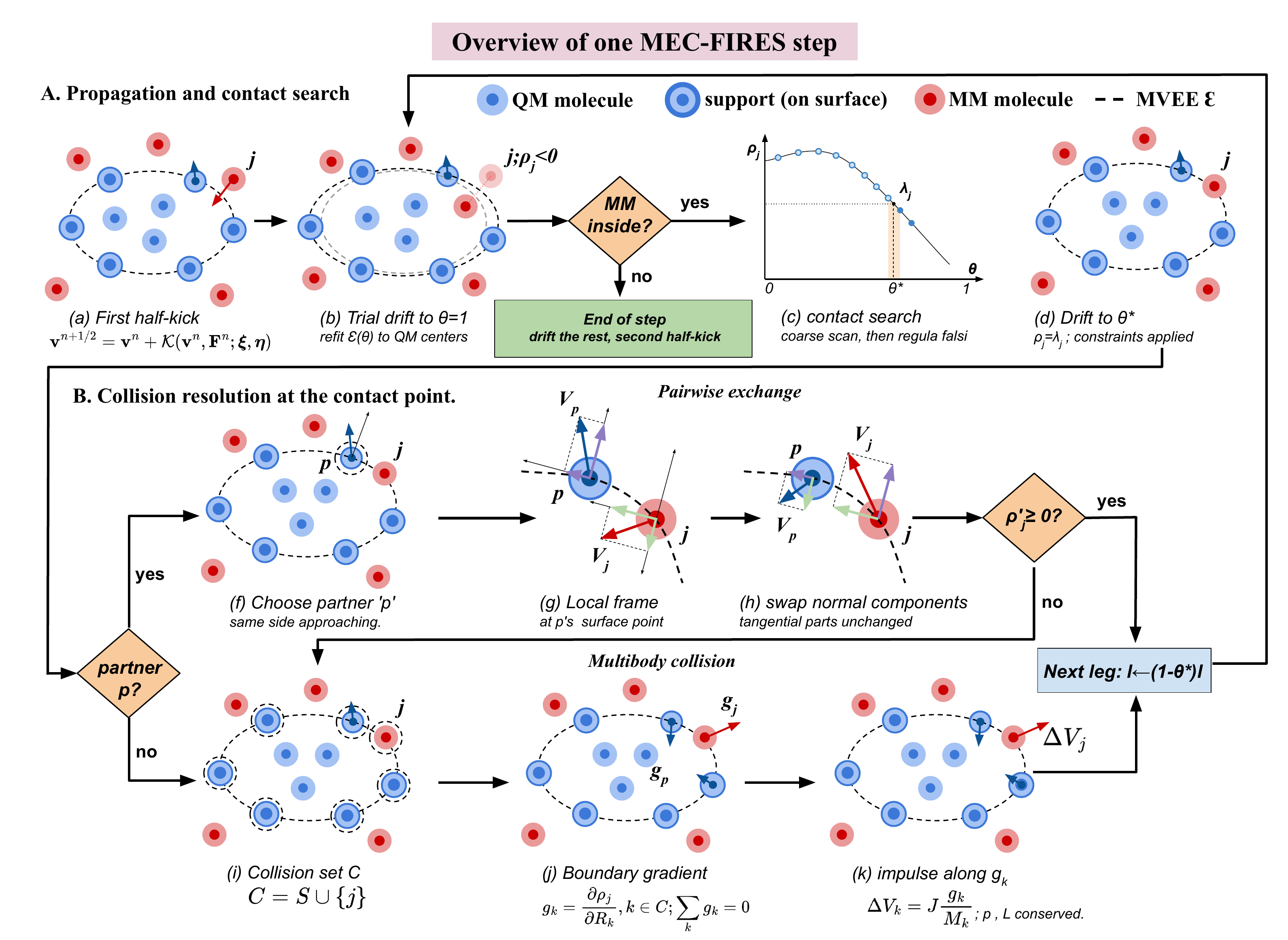}
    \caption{Schematic overview of one MEC-FIRES integration step. Light blue circles
denote QM molecules, blue circles with a dark outline denote support molecules
on the surface of the ellipsoid, red circles denote MM molecules, and the
dashed curve represents the instantaneous QM/MM ellipsoidal boundary
$\mathcal{E}$ (Sec.~\ref{sec:ellipsoid_def}).
\textbf{A. Propagation and contact search.}
\textbf{(a)} The velocities receive the first half-kick of the Langevin
integrator. \textbf{(b)} All molecules are drifted over the remaining fraction
of the step ($\theta = 1$), and $\mathcal{E}(\theta)$ is refitted to the QM
centers of mass. If no MM molecule lies inside the boundary, the step is
completed by the drift and the second half-kick. Otherwise, the deepest MM
molecule $j$, with signed distance $\rho_j < 0$ (Eq.~\eqref{eq:signed_dist}),
becomes the target. \textbf{(c)} The contact search samples $\rho_j(\theta)$
on a coarse grid and refines the bracketed crossing of the contact level
$\lambda_j$ by regula falsi, giving the contact fraction $\theta^\ast$
(Algorithm~\ref{alg:ellipsoid_search}). \textbf{(d)} The system is drifted to
$\theta^\ast$, where $\rho_j = \lambda_j$, and the constraints are applied.
\textbf{B. Collision resolution at the contact point}
(Algorithm~\ref{alg:collision}).
\textbf{(f)} A QM partner $p$ is chosen that lies on the same side of the
ellipsoid as $j$ and approaches it. \textbf{(g)} The velocities of $p$ and $j$
are expressed in a local orthonormal frame at the closest surface point of
$p$. \textbf{(h)} The normal velocity components are exchanged, while the
tangential components are unchanged. The exchange is accepted if molecule $j$
no longer approaches the boundary, $\dot\rho_j \ge 0$; otherwise it is
discarded. If no partner exists or the exchange is discarded, a multi-body
collision is applied: \textbf{(i)} the collision set $C = S \cup \{j\}$
contains the support molecules $S$ and the target $j$; \textbf{(j)} the
boundary gradient $\mathbf{g}_k = \partial\rho_j/\partial\mathbf{R}_k$ is
evaluated for all $k \in C$, with $\sum_k \mathbf{g}_k = \mathbf{0}$; and
\textbf{(k)} every molecule in $C$ receives an impulse along its gradient,
$\Delta\mathbf{V}_k = J\,\mathbf{g}_k/M_k$. With the collision-resolved
velocities, the next leg propagates the remaining fraction
$\ell \leftarrow (1-\theta^\ast)\,\ell$ of the step. This
drift--search--collide cycle ensures that no MM molecule crosses the
ellipsoidal boundary within an integration step, while both collision rules
conserve the total linear momentum and, in the absence of friction, the
kinetic energy.}
\label{fig:workflow_schematic}
    \label{fig:mecfires_overview}
\end{figure*}

In this work, we present the Minimum-volume Enclosing Convex scattering adapted FIRES
(MEC-FIRES) method (as summarized in Figure \ref{fig:mecfires_overview}), which addresses both limitations. The boundary is the
minimum-volume ellipsoid enclosing the centres of mass of all QM molecules,
refitted at every time step, so its shape follows the QM region instead of
being fixed in advance, and no central solute has to be designated. For
anisotropic QM regions, the ellipsoid encloses far fewer solvent molecules
than a circumscribing sphere. The ellipsoid is computed with a primal--dual
interior-point method that converges in a few tens of iterations and makes
the boundary a smooth function of the molecular positions. Boundary
crossings are resolved within the time step by splitting the drift of a
standard kick--drift--kick integrator at the moments of contact; a step
without collisions reduces exactly to the unmodified integrator, and no
additional force evaluations are needed. At each contact, the colliding
molecules exchange momentum along the local surface normal of the
ellipsoid, or, when several QM molecules shape the boundary, through a
multi-body collision. Both collision rules conserve the total linear
momentum exactly and, in the absence of friction, the kinetic energy. We
show for liquid water that MEC-FIRES leaves the radial distribution
functions around the QM region, the total energy, the temperature of the
QM region and the momenta indistinguishable from those of an unconstrained
reference simulation.

The manuscript is organized as follows. Section~\ref{sec:Theory} reviews
SAFIRES and introduces the ellipsoidal boundary, its computation, the
propagation scheme and the collision rules. Section~\ref{sec:compdetails}
describes the simulations, Section~\ref{sec:Results} presents the
structural and conservation tests, and Section~\ref{sec:Conclusion}
concludes.

\section{Theory}
\label{sec:Theory}
\subsection{Scattering-Adapted Flexible Inner Region Ensemble Separator}
\label{subsec:SAFIRES}
\begin{figure}
    \centering
    \includegraphics[width=1\linewidth]{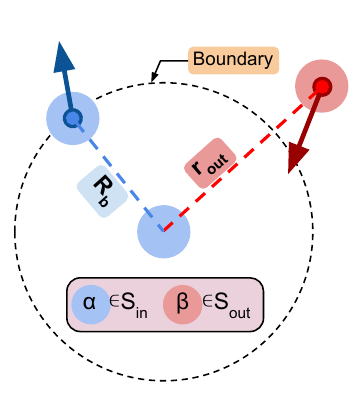}
    \caption{Schematic of the SAFIRES flexible boundary. The boundary radius
$R_\mathrm{b}$ is set by the outermost inner-region particle
$\alpha \in S_\mathrm{in}$. Outer-region particles $\beta \in S_\mathrm{out}$
at distance $r_\mathrm{out}$ are kept outside it: when
$r_\mathrm{out} = R_\mathrm{b}$, $\alpha$ and $\beta$ undergo an elastic
collision.}
    \label{fig:safire_illustration}
\end{figure}

The theoretical foundation of SAFIRES builds upon the indistinguishability of identical molecular species on opposite sides of an ensemble separator \cite{Kirchhoff2021}. The total system is divided into an inner region and an outer region, separated by a flexible spherical boundary coordinate, $R_b$, as defined in Equation~\ref{eq:safires_boundary} and Figure \ref{fig:safire_illustration}.

The inner region contains the core subsystem (often the center of the sphere, labeled $s$) along with surrounding solvent molecules denoted as $S_{\text{in}}$. The outer region consists of the remaining particles, labeled $S_{\text{out}}$.

\begin{equation}
    R_b = \mathrm{max}{||R^{i+1}(\alpha) - R^{i+1}(s)||\forall \alpha \in S_{in}}
    \label{eq:safires_boundary}
\end{equation}

The boundary position is defined dynamically by the position of outer most particle in $S_{in}$ (as in equation \ref{eq:safires_boundary}). When a particle approaches the boundary $R_b$ , standard propagation would allow it to cross or experience a soft restoring force \cite{Duster2017}. In contrast, SAFIRES treats the boundary as an elastic scattering surface.  The condition for triggering a scattering event at time-step $t+\Delta t$, is defined as

\begin{equation}
\mathbf{R}^{(t + \Delta t)}(\beta) - \mathbf{R}_b^{(t + \Delta t)} < 0; \beta \in S_{out}
\label{eq:collision_condition}
\end{equation}

To resolve these events without missing collision points or violating energy conservation, the SAFIRES algorithm employs a variable time-step propagation scheme \cite{Kirchhoff2021}. The entire system is propagated ballistically by a partial time step $\delta t$ such that equation \ref{eq:safires_propagation} is satisfied.

\begin{align}
    r^{(t+\delta t)}_{\mathrm{out}} &= \min_{\beta \in S_{\mathrm{out}}}
        \left\lVert R^{(t+\delta t)}(\beta) - R^{(t+\delta t)}(s) \right\rVert
    \nonumber\\
    R^{(t+\delta t)}_{b} &= r^{(t+\delta t)}_{\mathrm{out}}
    \label{eq:safires_propagation}
\end{align}

The normal component of the particle's ($\beta$; s.t $R_{\beta} = R_{b}$) velocity relative to the boundary-defining particle is elastically exchanged, conserving total kinetic and potential energy during the localized collision \cite{Kirchhoff2021}. This rigorous formulation ensures that the thermodynamic ensemble sampled by the inner and outer regions remains exact, avoiding the artificial density gradients and energy drifts typical of soft-penalty boundary methods. In QM/MM simulations using the SAFIRES method, which typically employs a spherical boundary for non-periodic systems or a planar boundary for 2D periodic systems, solvating planar, flattened, or linear molecules with a spherical boundary forces the inclusion of excess solvent molecules \cite{Barone2026}.  Consequently, adopting an ellipsoidal boundary can significantly reduce this computational overhead by providing a geometry that better conforms to the solvent profile around the elongated or flattened solutes.

\subsection{Ellipsoidal Boundary Determination}
\label{sec:ellipsoid_def}

We first define the ellipsoidal boundary that partitions the system into
two regions, an inner region (QM) and an outer region (MM), and that is
used throughout this work. In the tests of Sec.~\ref{sec:Results}, both
regions are described by the same TIP3P force field, so that any
difference from an unconstrained reference simulation can be attributed
to the boundary alone. The algorithm used to fit this boundary
to the instantaneous configuration of the QM region, represented by the
centers of mass (COMs) of its solvent molecules, is presented in
Sec.~\ref{sec:mvee}.

An ellipsoidal surface centered at $c \in \mathbb{R}^3$ can be written
compactly as
\begin{equation}
(x - c)^\top Q\, (x - c) = 1
\label{eq:quadric_matrix}
\end{equation}
where $x \in \mathbb{R}^3$ is a point on the surface and
$Q \in \mathbb{R}^{3\times 3}$ is a symmetric matrix that sets the shape and
orientation of the surface. All points ``$x$'' satisfying Eq.~\eqref{eq:quadric_matrix} describes an
ellipsoid if and only if $Q$ is positive definite (Lemma~\ref{SI-proof:ellipsoid}, ESI). By Sylvester's
criterion~\cite{sylvester1852}, this holds exactly when all leading principal
minors of $Q$ are positive:
\begin{equation}
Q_{11} > 0, \qquad
\det\begin{pmatrix} Q_{11} & Q_{12} \\ Q_{12} & Q_{22} \end{pmatrix} > 0, \qquad
\det(Q) > 0.
\label{eq:sylvester_criterion}
\end{equation}

The surface ($\partial\mathcal{E}$), interior ($\mathrm{int}(\mathcal{E})$), and exterior ($\mathrm{ext}(\mathcal{E})$) of the region bounded by the
ellipise (equations \ref{eq:quadric_matrix} and \ref{eq:sylvester_criterion}) are given, respectively, by the following equations %

\begin{align}
\partial\mathcal{E} &: \{x ; (x-c)^\top Q (x-c) = 1 \} \notag\\
\mathrm{int}(\mathcal{E}) &: \{x ; (x-c)^\top Q (x-c) < 1\} \notag\\
\mathrm{ext}(\mathcal{E}) &: \{x ; (x-c)^\top Q (x-c) > 1\}
\label{eq:region_defs}
\end{align}

To classify molecules relative to the fitted boundary, we define the
scalar function
\begin{equation}
f(x) = (x - c)^\top Q\, (x - c) - 1
\label{eq:level_set}
\end{equation}
whose zero level set, $f(x) = 0$, is the ellipsoidal surface. Points ``$x$'' with
$f(x) < 0$ lie inside the ellipsoid and points with $f(x) > 0$ lie outside it.
At each timestep, $f$ is evaluated at the COM ($x^{i}_{COM}; i \in \{ S_{in} \cup S_{out}\} $) of every solvent molecule to
determine whether it lies inside (QM) or outside (MM) the boundary.

Given a finite set of points (here, the QM water centers of mass), an
infinite family of ellipsoids  will enclose them;
we are specifically interested in the \emph{tightest} such enclosure, the
minimum-volume enclosing ellipsoid, whose center $c$ and shape matrix $Q$ are
obtained via the method described in section \ref{sec:mvee}.

\subsection{Minimum-Volume Enclosing Ellipsoid}
\label{sec:mvee}

The boundary between the QM and MM regions requires a compact geometric
representation of the QM sub-system that encloses it tightly, is
equivariant under rotations and translations, and is inexpensive enough to
be updated at every time step. We therefore use the \emph{minimum-volume enclosing ellipsoid}
(MVEE), also known as the L\"owner--John ellipsoid \cite{mveekhachiyan1996}. For a finite point set
$\{a_1, \dots, a_m\} \subset \mathbb{R}^3$ (here the COMs of the QM solvent
molecules), the MVEE is the ellipsoid (Eq. \eqref{eq:mvee}) of smallest volume, $\operatorname{vol}\mathcal{E} = \tfrac{4\pi}{3}\det(Q)^{-1/2}$ (Lemma~\ref{SI-lem:vol}), that contains all $m$ points, where $c^* \in \mathbb{R}^3$ is
the center and $Q^* \in \mathbb{R}^{3 \times 3}$ is the symmetric
positive-definite shape matrix introduced in Sec.~\ref{sec:ellipsoid_def}.

\begin{align}
\mathcal{E}(Q, c) &= \left\{ x \in \mathbb{R}^3 \;:\; (x - c)^\top Q\, (x - c) \le 1 \right\}
\nonumber\\
(Q^\star, c^\star) &= \operatorname*{arg\,min}_{Q \succ 0,\; c \in \mathbb{R}^3}
\operatorname{vol} \mathcal{E}(Q, c)
\nonumber \\
&\phantom{{}={}} \text{s.t.} \quad (a_i - c)^\top Q\, (a_i - c) \le 1
 \label{eq:mvee}
\end{align}

 The
MVEE (Eq. \eqref{eq:mvee}) exists and is unique provided that the points do not all lie in a common
plane (Theorem~\ref{SI-proof:mvee}, ESI).

\paragraph{Dual problem and optimality.}
We compute $\mathcal{E}$ from the convex dual of the MVEE problem ~\cite{todd2016} (Proposition~\ref{SI-prop:dual}, ESI). Each point is assigned a weight $u_i \ge 0$ with
$\sum_i u_i = 1$; the weights define a weighted centroid $c = \sum_i u_i a_i$
and covariance $X = \sum_i u_i (a_i - c)(a_i - c)^\top$, and with the lifted
points $\hat a_i = (a_i^\top, 1)^\top$ the dual is presented in equation \eqref{eq:mvee_dual} (the relation between $\hat X$, $c$ and $X$ is Lemma~\ref{SI-lem:lift}).
\begin{align}
\max_{u \in \mathbb{R}^m} \; \log\det \hat X(u)
\quad &\text{s.t.} \quad
\sum_i u_i = 1, \quad u \ge 0 \label{eq:mvee_dual}\\
\mathrm{where, }\qquad \hat X(u) &= \sum_{i=1}^m u_i\, \hat a_i \hat a_i^\top .\nonumber
\end{align}

The problem is well posed: its domain is convex (Lemma~\ref{SI-lem:domain}), its objective is strictly concave (Lemma~\ref{SI-lem:grad}), and a maximizer exists (Lemma~\ref{SI-lem:exist})
Its gradient is the vector of lifted squared Mahalanobis
distances~\cite{Mahalanobis1936} (Lemma~\ref{SI-lem:grad}),
$\hat a_i^\top \hat X(u)^{-1} \hat a_i = 1 + \kappa_i$ with
$\kappa_i = (a_i - c)^\top X^{-1} (a_i - c)$. By the Kiefer--Wolfowitz equivalence theorem~\cite{kiefer1960,titterington1975} (Theorem~\ref{SI-thm:kw}),
the weights are optimal if and only if they satisfy
Eqs.~\eqref{eq:kw_condition1} and~\eqref{eq:kw_condition2}, that is, if all
points lie inside the ellipsoid $\kappa \le 3$ and the \emph{support points}
($u_i > 0$) lie on its surface.
\begin{align}
\kappa_i &\le 3 \quad \text{for all } i \label{eq:kw_condition1}\\
\kappa_i &= 3 \quad \text{for all } i \text{ with } u_i > 0
\label{eq:kw_condition2}
\end{align}
 The ellipsoid built from these weights is then the MVEE (Theorem~\ref{SI-thm:bound}, Corollary~\ref{SI-cor:mvee}). At most nine support points are
needed in $\mathbb{R}^3$~\cite{john1948} (Sec.~\ref{SI-sec:dual}), so most optimal weights are exactly
zero. The support points are the QM molecules on the boundary, which are used
to choose exchange partners (Algorithm~\ref{alg:ellipsoid_search}).

\paragraph{Interior-point solver.}
First-order schemes such as Khachiyan's algorithm~\cite{mveekhachiyan1996} and
its away-step variant~\cite{todd2007} move weight between single points and
converge slowly when many points lie
close to
the boundary (Fig.~\ref{SI-fig:mvee_benchmark}, ESI). This is the
typical situation for a compact QM solvation shell, and it makes the
first-order scheme a bottleneck when the ellipsoid is refitted at every
timestep of the propagator and during the boundary-crossing search. We instead solve
Eq.~\eqref{eq:mvee_dual} with a primal-dual interior-point method of Mehrotra
predictor-corrector type~\cite{mehrotra1992,wright1997}, which uses the full
Hessian and updates all weights at once. The Hessian,
$-(\hat a_i^\top \hat X^{-1} \hat a_j)^2$, has rank at most $10$ (Lemma~\ref{SI-lem:hess}), so each
Newton step reduces, via the Sherman-Morrison-Woodbury identity, to a
$10 \times 10$ linear system and costs $\mathcal{O}(m)$ operations (Proposition~\ref{SI-prop:newton}). The points
are first standardized to zero mean and unit covariance, which leaves the
weights unchanged (Lemma~\ref{SI-lem:affine}, Remark~\ref{SI-rem:standardise}) and keeps all matrices well conditioned; every fit starts
from uniform weights. The interior-point method follows the central path, the
maximizers of $\log\det\hat X(u) + \mu\sum_i \log u_i$ on
$\sum_i u_i = 1$, towards $\mu \to 0$ (Proposition~\ref{SI-prop:central}).

\begin{equation}
\delta(u) = \frac{\max_i \kappa_i - 3}{4} \ge 0
\label{eq:duality_gap}
\end{equation}

Rather than driving the duality gap (Eq. \eqref{eq:duality_gap}) below a prescribed tolerance $\varepsilon$ (Corollary~\ref{SI-cor:gap}) and then
identifying the support set, we stop at the point of the central path with
$\mu_\varepsilon = 4\varepsilon/m$, for which $\delta \le \varepsilon$, and compute it to machine precision by Newton's
method (Proposition~\ref{SI-prop:central}). This point is the unique maximizer of a strictly concave function, and
hence a smooth function of the COMs that does not depend on the starting
weights (Proposition~\ref{SI-prop:smooth}). An active-set identification of the support (e.g.\
Ref.~\cite{sunfreund2004}) is ill-conditioned when many QM molecules lie
close to the surface, and the resulting ellipsoid can change discontinuously
as the molecules move (Remark~\ref{SI-rem:mu_zero}); the fixed-$\mu$ solution
avoids this, at the price of small positive weights, of order
$\mu_\varepsilon$, on the non-support points.

\paragraph{Ellipsoid.}
From the final weights, the MVEE is provided via the equation set \eqref{eq:mvee_final1}-\eqref{eq:mvee_final2}.
\begin{align}
c &= \sum_i u_i a_i \label{eq:mvee_final1}\\
Q &= \frac{1}{3 + 4\varepsilon}\, X^{-1} \label{eq:mvee_final2}
\end{align}
At the fixed-$\mu$ solution $\kappa_i = 3 + 4\varepsilon - \mu_\varepsilon/u_i
< 3 + 4\varepsilon$, so every point lies inside $\mathcal{E}$, the outermost
ones within a relative distance of order $\varepsilon$ of the surface (Corollary~\ref{SI-cor:outer}), and,
because the scale factor is a constant, $\mathcal{E}$ remains a smooth
function of the points (Remark~\ref{SI-rem:scale}). The volume exceeds that of the exact MVEE by at most a
factor $(1 + 4\varepsilon/3)^{3/2}$ (Corollary~\ref{SI-cor:approx}).

In our workflow, the MVEE is fitted at every simulation timestep on the
instantaneous COMs of the QM water molecules, with $\varepsilon = 10^{-10}$.
This yields a time-dependent boundary $\mathcal{E}(t)$, which is then used to
sort nearby QM and MM molecules (Algorithm~\ref{alg:ellipsoid_search}).

The full derivation, the
Newton system and its low-rank solution, the step and termination rules, and
the complete algorithm are given in Secs.~\ref{SI-sec:dual} and~\ref{SI-app:mvee:ipm} and
Algorithm~\ref{SI-algo:mvee} of the ESI.

\subsection{Sub-stepping and Boundary Determination at the QM/MM Interface}
\label{sec:timestepping}
Algorithm~\ref{SI-algo:mvee} gives the QM/MM boundary $\mathcal{E}$ at a single
instant, but an MM molecule may cross into the ellipsoid during a timestep
$\Delta t$. To resolve such crossings within the step, we split it into
\emph{drift legs}, each ending at the end of the step or when an MM molecule
reaches the boundary~\cite{Kirchhoff2021}. At that instant, the MM
molecule exchanges momentum with the QM region (Sec.~\ref{sec:vel_exchange}),
and the rest of the step is propagated with the post-collision velocities.
Algorithm~\ref{alg:mecfires_step} summarizes one integration step, and
Algorithm~\ref{alg:ellipsoid_search} gives the search for the contact point
within a leg.

\paragraph{Propagation within a step.}
The method applies to any integrator with a kick--drift--kick structure.
Here, to demonstrate the method, we use the Langevin scheme of Vanden-Eijnden and
Ciccotti~\cite{langevin}, which splits each step into a velocity
half-kick, a drift, and a second half-kick.

At the start of step (say, step  $n$),
the forces $\mathbf{F}^n$ are known, and the Gaussian random vectors
$\boldsymbol{\xi}$ and $\boldsymbol{\eta}$ are drawn \emph{once} for the whole
step. The first half-kick,
\begin{equation}
\mathbf{v}^{n+1/2} = \mathbf{v}^n
  + \mathcal{K}(\mathbf{v}^n, \mathbf{F}^n; \boldsymbol{\xi}, \boldsymbol{\eta})
\label{eq:halfkick}
\end{equation}
always covers the full $\Delta t$ and is applied only at the start of the
step. The random displacement of the step is
\begin{equation}
\mathbf{d}^n = \frac{\Delta t^{3/2}}{2\sqrt{3}}\,
  \boldsymbol{\sigma} \odot \boldsymbol{\eta},
\qquad
\sigma_a = \sqrt{\frac{2 k_\mathrm{B} T \gamma}{m_a}},
\label{eq:random_disp}
\end{equation}
where $m_a$ is the mass of atom $a$ and $\gamma$ is the friction coefficient.
A drift over a fraction $s \in [0,1]$ of the step maps the positions as
\begin{equation}
\mathbf{x} \mapsto \mathbf{x} + s\,\big(\Delta t\, \mathbf{v} + \mathbf{d}^n\big).
\label{eq:drift}
\end{equation}
Because the random displacement scales linearly with $s$, it is shared among
the legs in proportion to their length. A step without collisions consists of
a single leg and therefore reduces exactly to the standard Langevin step
(velocity Verlet for $\gamma = 0$). Legs after a collision are pure drifts
with the updated velocities. Forces are evaluated only once, at the end of the
step, followed by the second half-kick with the same $\boldsymbol{\xi}$ and
$\boldsymbol{\eta}$. Boundary handling therefore requires no additional force
evaluations; its only cost is the repeated MVEE fits (Algorithm \ref{SI-algo:mvee}).

\paragraph{Leg parametrization. }
Let $\ell \in (0,1]$ be the fraction of the step that remains, and let
$(\mathbf{x}^0, \mathbf{v}^0)$ be the positions and velocities at the start of
the current leg, i.e., after the half-kick for the first leg, or after the
most recent collision otherwise. Within the leg, trial configurations are
parametrized by the leg fraction $\theta \in [0,1]$,
\begin{equation}
\mathbf{x}(\theta) = \mathbf{x}^0
  + \theta\,\ell\,\big(\Delta t\, \mathbf{v}^0 + \mathbf{d}^n\big),
\label{eq:leg}
\end{equation}
which corresponds to the physical time $t_n + [(1-\ell) + \theta\ell]\,\Delta t$.
Bond constraints (SHAKE/RATTLE) are applied only to the drift that is finally
accepted, not to trial configurations. Because these constraints act within
each molecule, they do not move the molecular COMs, so the boundary test is
unaffected.

\paragraph{Boundary test.}
For a trial fraction $\theta$, the routine \textsc{Evaluate} (Algorithm \ref{alg:ellipsoid_search}) builds
$\mathbf{x}(\theta)$ from Eq.~\eqref{eq:leg}, computes the molecular COMs, and
refits the MVEE $\mathcal{E}(\theta)$, with center $\mathbf{c}$ and shape
matrix $Q$, to the QM COMs using Algorithm~\ref{SI-algo:mvee}. For each MM COM
$\mathbf{R}_m$, it then computes the signed distance to the ellipsoid surface,
\begin{equation}
\rho_m(\theta) = \pm \big\lVert \mathbf{R}_m - \mathbf{P}(\mathbf{R}_m) \big\rVert,
\label{eq:signed_dist}
\end{equation}
where $\mathbf{P}(\mathbf{R})$ is the point on the surface closest to
$\mathbf{R}$, and the sign is negative inside $\mathcal{E}$ and positive
outside (as indicated in equation \ref{eq:level_set}). The MM molecule in conflict is the one lying \emph{deepest} inside,

\begin{equation}
\rho_{j^\ast}(\theta) \le \rho_m(\theta)
\quad \text{for all } m \in \mathrm{MM}.
\label{eq:deepest}
\end{equation}
Once a target molecule $j(=j^\ast)$ has been chosen, the search tracks its own distance
$\rho_j(\theta)$ rather than the minimum over all MM molecules. This matters
immediately after a collision: the molecule that has just collided sits on the
surface at $\theta = 0$, so the minimum over all molecules would be
$\approx 0$ there, and the search would return $\theta = 0$ repeatedly.

\textsc{Evaluate} also identifies the QM collision partner $p$ of molecule
$j$. The candidates are the QM molecules that define the ellipsoid surface
(the support points defined in equation \eqref{eq:support_set}), where $\delta_s$ is a small tolerance.

\begin{align}
\mathcal{S} &= \Big\{ i \in \mathrm{QM} :
  q_i \ge \max_{k \in \mathrm{QM}} q_k - \delta_s \Big\} \nonumber\\
q_i &= (\mathbf{R}_i - \mathbf{c})^\top Q\, (\mathbf{R}_i - \mathbf{c})
\label{eq:support_set}
\end{align}

The outward unit normal of the surface
at the point closest to $\mathbf{R}$ is given in equation \eqref{eq:normal} (Lemma~\ref{SI-proof:normal}, ESI).
\begin{equation}
\hat{\mathbf{n}}(\mathbf{R}) =
  \frac{Q\,[\mathbf{P}(\mathbf{R}) - \mathbf{c}]}
       {\big\lVert Q\,[\mathbf{P}(\mathbf{R}) - \mathbf{c}] \big\rVert}.
\label{eq:normal}
\end{equation}
The partner $p$ is the candidate closest to $\mathbf{R}_j$ that satisfies equation set \eqref{eq:partner1}-\eqref{eq:partner2}, where $\mathbf{V}$ denotes a COM velocity.

\begin{align}
\hat{\mathbf{n}}(\mathbf{R}_p) \cdot \hat{\mathbf{n}}(\mathbf{R}_j) &> 0 \label{eq:partner1}\\
(\mathbf{V}_j - \mathbf{V}_p) \cdot \hat{\mathbf{n}}(\mathbf{R}_p) &< 0
\label{eq:partner2}
\end{align}

\begin{figure*}
  \centering
  \includegraphics[width=0.9\textwidth]{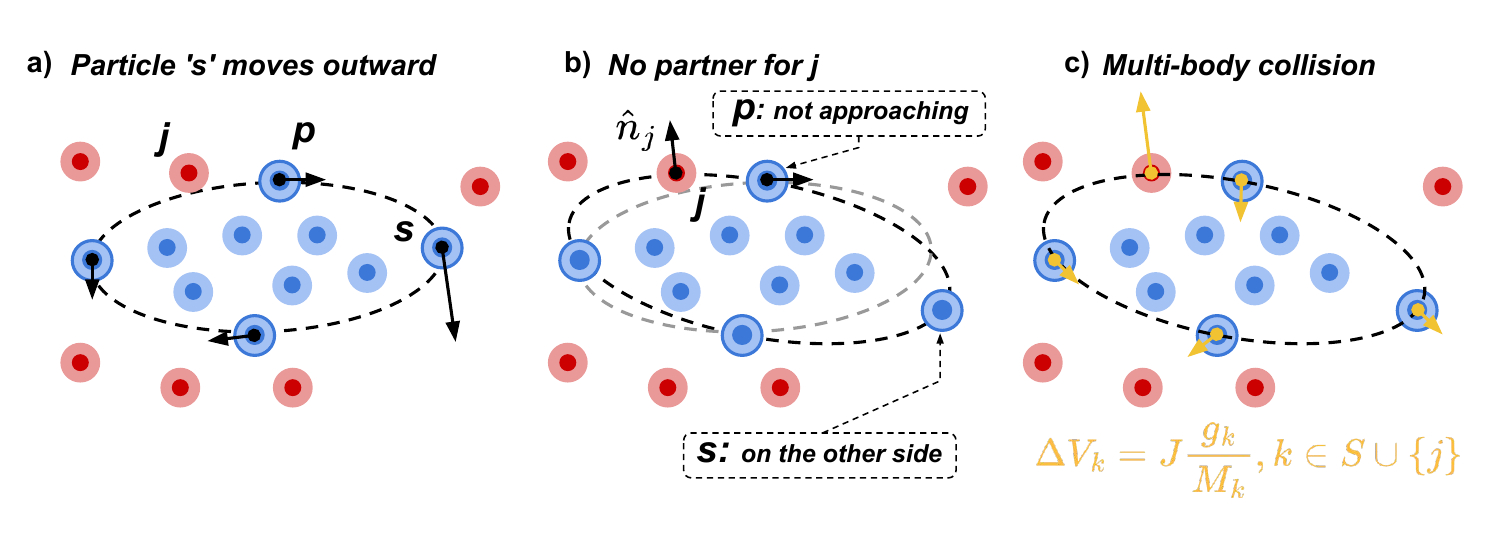}
  \caption{Boundary conflict that cannot be resolved by a pairwise exchange.
  Light blue circles denote QM molecules, blue circles with a dark outline
  the support molecules $\mathcal{S}$ that define the ellipsoid, and red
  circles MM molecules; the dashed curve is the MVEE boundary and arrows
  indicate COM velocities.
  (a) A support molecule $s$ on the far side of the QM region moves outward,
  while the MM molecule $j$ lies just outside the boundary and is nearly at rest.
  (b) The refitted ellipsoid (black; grey: before the move) extends over
  molecule $j$ although $j$ itself has barely moved. No QM molecule qualifies
  as a collision partner: $s$ lies on the opposite side of the ellipsoid
  [$\hat{\mathbf{n}}(\mathbf{R}_s)\cdot\hat{\mathbf{n}}(\mathbf{R}_j) \le 0$,
  Eq.~(23)], and the nearby support molecule $p$ does not approach $j$ along
  its surface normal [Eq.~(24)].
  (c) The conflict is therefore resolved by a multi-body collision: every
  molecule $k \in \mathcal{C} = \mathcal{S}\cup\{j\}$ receives an impulse
  $\Delta\mathbf{V}_k = J\,\mathbf{g}_k/M_k$ along its boundary gradient
  [Eq.~(32)], which sends $j$ away from the boundary while conserving the
  total linear momentum.}
  \label{fig:nopartner}
\end{figure*}

Equation \ref{eq:partner1} requires the
partner to lie on the same side of the ellipsoid as molecule $j$. Equation \ref{eq:partner2} requires the two molecules to approach each other along the partner's surface
normal; without it, the momentum exchange could push two separating molecules
back together or undo the previous collision. If no QM molecule qualifies,
which can
happen when the ellipsoid
extends
over an MM molecule because a QM molecules
elsewhere on the surface moved outward (as given in Figure \ref{fig:nopartner}), the conflict is resolved by a
multi-body collision with all support molecules that shape the surface near
$\mathbf{R}_j$ (Sec.~\ref{subsec:multi_body_collision}).

\paragraph{Search for the contact point.}
The search\label{subsec:contact_point_search} first evaluates both ends of the  drift leg (Algorithm \ref{alg:ellipsoid_search}). If at $\theta = 0$ some MM
molecule already violates the clearance $\tau$ by more than the contact
tolerance $\varepsilon_c$, i.e., $\rho_{j^\ast}(0) < \tau - \varepsilon_c$, the
search returns $\theta^\ast = 0$, and the collision is processed immediately,
without drift. If at $\theta = 1$ every MM molecule satisfies
$\rho_m(1) \ge \tau$, the whole leg is free of conflicts, and
$\theta^\ast = 1$. Otherwise, the deepest molecule at the end of the leg, $j = j^\ast(1)$, becomes
the target, the upper bound is set to $\theta_{\max} = 1$, and the search
locates the fraction at which $\rho_j$ reaches the contact level
\begin{equation}
\lambda_j = \tau + \min\bigl\{\tfrac{1}{2}\varepsilon_c,\; \rho_j(0) - \tau\bigr\}.
\label{eq:contact_level}
\end{equation}
The contact is thus placed a distance $\varepsilon_c/2$ outside the clearance
$\tau$, or at the starting distance $\rho_j(0)$ if the molecule starts the leg
closer than that. This margin keeps the contact point on the safe side of the
clearance by more than the numerical noise of the MVEE fit, while keeping it
within $\varepsilon_c$ of the clearance, so that the molecule is still
recognized as touching the boundary at the start of the next leg. The function $\rho_j(\theta)$
need not be monotonic. Within a leg the molecules move on straight lines
[Eq.~\eqref{eq:leg}], but the MVEE responds nonlinearly, and an MM molecule can
first recede and then be overtaken when QM molecules elsewhere on the surface
move outward; a local minimizer of $\rho_j$, or of a penalty on it, can then
stop at a fraction where molecule $j$ does not touch the surface. Instead,
$\rho_j$ is sampled at $\theta_i = i\,\theta_{\max}/n_s$, $i = 1, \dots, n_s$,
and the first sample below $\lambda_j$, together with the preceding one,
brackets the crossing,
\begin{align}
\rho_j(\theta_{\mathrm{lo}}) \ge \lambda_j > \rho_j(\theta_{\mathrm{hi}}).
\label{eq:bracket}
\end{align}
The bracket $[\theta_{\mathrm{lo}}, \theta_{\mathrm{hi}}]$ is then refined by
the Illinois variant of regula falsi applied to
$\phi(\theta) = \rho_j(\theta) - \lambda_j$, which is non-negative at
$\theta_{\mathrm{lo}}$ and negative at $\theta_{\mathrm{hi}}$. Each update
replaces one end of the bracket and preserves these signs, so
$\theta_{\mathrm{lo}}$ always lies on the safe side of the contact level.
The refinement stops when
\begin{align}
\phi(\theta_{\mathrm{lo}}) &\le \varepsilon_s
\quad \text{or} \quad
\theta_{\mathrm{hi}} - \theta_{\mathrm{lo}} \le \theta_{\mathrm{tol}} \nonumber\\
\qquad
\varepsilon_s &= \tfrac{1}{4}\min\{\varepsilon_c,\, 10^{-8}~\text{\AA}\}
\label{eq:rf_stop}
\end{align}
that is, when $\theta_{\mathrm{lo}}$ is within $\varepsilon_s$ of the contact
level or the bracket can no longer be narrowed, and the contact fraction is
taken as $\theta^\ast = \theta_{\mathrm{lo}}$. The stopping test of Eq.~\eqref{eq:rf_stop} is applied to the true distance
$\phi(\theta_{\mathrm{lo}}) = \rho_j(\theta_{\mathrm{lo}}) - \lambda_j$, not to
the value scaled down by the Illinois step, and the tolerance $\varepsilon_s$
stays below $10^{-8}$~\AA\ even when $\varepsilon_c$ is larger. The search
therefore stops only when molecule $j$ is genuinely at the contact level,
approaching it from outside.
One case needs special care. A leg that starts with molecule $j$ already at
the contact level, as right after a collision, passes the stopping test at
once, at $\theta_{\mathrm{lo}} = 0$. The search would then return
$\theta^\ast = 0$, where the collision has already been applied and nothing
changes. Instead, the leg is first sampled at
$\theta = \theta_{\mathrm{hi}}\,2^{-k}$, $k = 25, \dots, 1$, and the bracket is
reset to the first sample at which $j$ is inside the contact level and the
sample before it. If $j$ first moves away from the boundary and is caught up
by it later in the leg, the search thus finds this later contact.

Because the search follows a single molecule, another MM molecule may reach
the boundary earlier in the leg. All MM molecules are therefore checked again
at $\theta^\ast$. If another molecule $j' = j^\ast(\theta^\ast)$ is more than
$\varepsilon_c$ inside the clearance, it crossed first, and the search is
repeated for $j'$ on the shorter interval $[0, \theta^\ast]$. Since $j'$ is
already inside at $\theta^\ast$, each repetition shortens the interval. When
the search returns, no MM molecule is more than $\varepsilon_c$ inside the
clearance, $\rho_m(\theta^\ast) \ge \tau - \varepsilon_c$.

\paragraph{Step assembly.}
If $\theta^\ast < 1$, the system is drifted to the contact point, a fraction
$\theta^\ast \ell$ of the step [Eq.~\eqref{eq:drift}], and the constraints are
applied. The collision is then carried out, either with the single partner
$p$ or, if none was found, as a multi-body collision. The remaining fraction
is updated as $\ell \leftarrow (1 - \theta^\ast)\,\ell$, and the next leg
starts from the post-collision state. At most $N_{\max}$ collisions are
allowed per step. The step is also aborted if the selected contact does not
touch the surface, $\rho_j(\theta^\ast) > \tau + \varepsilon_c$, or if molecule $j$ collides twice within a fraction $\theta_{\mathrm{rep}}$
of the step (Sec.~\ref{sec:vel_exchange}, Table~\ref{tab:mecfires_params}) without a
change of the velocities (the impulse, $J = 0$ in
Eq.~\eqref{eq:multi_collision}), since the next search would return the same
contact. After the last leg, the remaining fraction $\ell$ is
drifted, the new forces $\mathbf{F}^{n+1}$ are computed, and the second
half-kick completes the step. Table~\ref{tab:mecfires_params} lists the
parameters used in all simulations reported here.

\begin{table}[t]
\centering
\caption{Boundary-handling parameters used in all simulations.}
\label{tab:mecfires_params}
\begin{tabular}{llc}
\hline
Symbol & Meaning & Value \\
\hline
$\tau$          & Clearance                                   & $0$~\AA \\
$\varepsilon_c$ & Contact tolerance                           & $10^{-8}$~\AA \\
$\delta_s$      & Support-set tolerance, Eq.~\eqref{eq:support_set} & $10^{-6}$ \\
$n_s$           & Coarse-scan points                          & $8$ \\
$\varepsilon_s$ & Regula falsi tolerance, Eq.~\eqref{eq:rf_stop} & $2.5\times10^{-9}$~\AA \\
$\theta_{\mathrm{tol}}$ & Bracket tolerance in $\theta$       & $10^{-14}$ \\
--              & Maximum regula falsi iterations             & $60$ \\
$N_{\max}$      & Maximum collisions per step                 & $50$ \\
$\theta_{\mathrm{rep}}$ & Repeated-contact fraction of $\Delta t$ & $10^{-4}$ \\
\hline
\end{tabular}
\end{table}

\begin{widealgorithm}[t]
\caption{One MEC-FIRES integration step with boundary-conflict resolution.}
\label{alg:mecfires_step}
\begin{algorithmic}[1]
\Require $\mathbf{x}^n, \mathbf{v}^n, \mathbf{F}^n$; timestep $\Delta t$;
         clearance $\tau$; maximum collisions $N_{\max}$
\Ensure $\mathbf{x}^{n+1}, \mathbf{v}^{n+1}, \mathbf{F}^{n+1}$
\State Draw $\boldsymbol{\xi}, \boldsymbol{\eta} \sim \mathcal{N}(\mathbf{0}, \mathbf{I})$;
       compute $\mathbf{d}^n$ [Eq.~\eqref{eq:random_disp}]
       \Comment{shared by all legs}
\State $\mathbf{v}^0 \gets \mathbf{v}^n
       + \mathcal{K}(\mathbf{v}^n, \mathbf{F}^n; \boldsymbol{\xi}, \boldsymbol{\eta})$
       \Comment{first half-kick, full $\Delta t$}
\State $\mathbf{x}^0 \gets \mathbf{x}^n$;\; $\ell \gets 1$;\; $n_c \gets 0$
\Loop
  \State $(\theta^\ast, j, p) \gets \textsc{LegSearch}(\mathbf{x}^0, \mathbf{v}^0, \ell)$
         \Comment{Algorithm~\ref{alg:ellipsoid_search}}
  \If{$\theta^\ast = 1$} \textbf{break} \Comment{rest of the step is conflict-free}
  \EndIf
  \State $n_c \gets n_c + 1$; \textbf{if} $n_c > N_{\max}$ \textbf{then} abort
  \State $(\mathbf{x}^0, \mathbf{v}^0) \gets \textsc{Constrain}\big(
         \mathbf{x}^0 + \theta^\ast \ell\, (\Delta t\, \mathbf{v}^0 + \mathbf{d}^n),\,
         \mathbf{v}^0\big)$
         \Comment{drift to contact}
  \If{$p \neq \varnothing$}
    \State $\mathbf{v}^0 \gets \textsc{Collide}(\mathbf{v}^0;\, j, p)$
  \Else
    \State $\mathbf{v}^0 \gets \textsc{MultiCollide}(\mathbf{v}^0;\, j)$
  \EndIf
  \State $\ell \gets (1 - \theta^\ast)\, \ell$
\EndLoop
\State $(\mathbf{x}^{n+1}, \mathbf{v}^0) \gets \textsc{Constrain}\big(
       \mathbf{x}^0 + \ell\, (\Delta t\, \mathbf{v}^0 + \mathbf{d}^n),\,
       \mathbf{v}^0\big)$
       \Comment{drift remaining fraction}
\State $\mathbf{F}^{n+1} \gets \mathbf{F}(\mathbf{x}^{n+1})$
       \Comment{only force call of the step}
\State $\mathbf{v}^{n+1} \gets \textsc{Rattle}\big(\mathbf{v}^0
       + \mathcal{K}(\mathbf{v}^0, \mathbf{F}^{n+1}; \boldsymbol{\xi}, \boldsymbol{\eta})\big)$
       \Comment{second half-kick}
\end{algorithmic}
\end{widealgorithm}

\begin{widealgorithm}[t]
\caption{Contact-point search within one drift leg. \textsc{Evaluate} uses
         $\mathbf{x}^0$, $\mathbf{v}^0$, $\ell$, and $\mathbf{d}^n$ of the
         current leg.}
\label{alg:ellipsoid_search}
\begin{algorithmic}[1]
\Function{Evaluate}{$\theta$;\ $j$ \textbf{optional}}
  \State $\mathbf{x}(\theta) \gets \mathbf{x}^0
         + \theta\,\ell\,(\Delta t\, \mathbf{v}^0 + \mathbf{d}^n)$
         \Comment{Eq.~\eqref{eq:leg}}
  \State Compute QM and MM COMs $\{\mathbf{R}_i\}$, $\{\mathbf{R}_m\}$
  \State $(\mathbf{c}, Q) \gets \textsc{MVEE}(\{\mathbf{R}_i\})$
         \Comment{Algorithm~\ref{SI-algo:mvee}}
  \State Compute $\rho_m(\theta)$ for all MM molecules
         \Comment{Eq.~\eqref{eq:signed_dist}}
  \If{$j$ not given} $j \gets \argmin_m \rho_m(\theta)$
         \Comment{deepest MM molecule; Eq.~\eqref{eq:deepest}}
  \EndIf
  \State $p \gets \textsc{Partner}(j)$
         \Comment{Eqs.~\eqref{eq:partner1}--\eqref{eq:partner2}; $\varnothing$ if none}
  \State \Return $(j,\, \rho_j(\theta),\, p)$
\EndFunction
\Statex
\Function{LegSearch}{$\mathbf{x}^0, \mathbf{v}^0, \ell$}
  \State $(j, \rho, p) \gets \textsc{Evaluate}(0)$
  \If{$\rho < \tau - \varepsilon_c$} \Return $(0, j, p)$
         \Comment{already inside: collide now}
  \EndIf
  \State $(j, \rho, p) \gets \textsc{Evaluate}(1)$
  \If{$\rho \ge \tau$} \Return $(1, \varnothing, \varnothing)$
         \Comment{whole leg is free}
  \EndIf
  \State $\theta_{\max} \gets 1$
  \Loop
    \State $\lambda_j \gets \tau + \min\{\varepsilon_c/2,\ \rho_j(0) - \tau\}$
           \Comment{$\rho_j$ from \textsc{Evaluate}$(\cdot;\, j)$; Eq.~\eqref{eq:contact_level}}
    \State $i \gets \min\{i \ge 1 : \rho_j(i\,\theta_{\max}/n_s) < \lambda_j\}$;\;
           $[\theta_{\mathrm{lo}}, \theta_{\mathrm{hi}}] \gets
           [i-1,\ i]\,\theta_{\max}/n_s$
           \Comment{coarse scan, Eq.~\eqref{eq:bracket}}
    \If{$\theta_{\mathrm{lo}} = 0$ \textbf{and} $\rho_j(0) - \lambda_j \le \varepsilon_s$}
      \Comment{leg starts touching}
      \State rescan $(0, \theta_{\mathrm{hi}})$ at $\theta_{\mathrm{hi}} 2^{-k}$,
             $k = 25, \dots, 1$, and reset $[\theta_{\mathrm{lo}}, \theta_{\mathrm{hi}}]$
             to the first sample below $\lambda_j$ and the one before it
    \EndIf
    \State refine $[\theta_{\mathrm{lo}}, \theta_{\mathrm{hi}}]$ by regula falsi
           on $\rho_j - \lambda_j$ until Eq.~\eqref{eq:rf_stop};\;
           $\theta^\ast \gets \theta_{\mathrm{lo}}$
    \State $(j', \rho', \cdot) \gets \textsc{Evaluate}(\theta^\ast)$
           \Comment{check all MM molecules}
    \If{$\rho' \ge \tau - \varepsilon_c$ \textbf{or} $j' = j$ \textbf{or} $\theta^\ast = 0$}
      \State \Return $(\theta^\ast, j, p)$
             \Comment{$p$: partner of $j$ at $\theta^\ast$}
    \EndIf
    \State $j \gets j'$;\; $\theta_{\max} \gets \theta^\ast$
           \Comment{earlier crossing: search again}
  \EndLoop
\EndFunction
\end{algorithmic}
\end{widealgorithm}

\subsection{Collisions at the QM/MM Boundary}
\label{sec:vel_exchange}

At the contact point $\theta^{*}$ of a leg (Sec.~\ref{subsec:contact_point_search}),
the target MM molecule $j$ is scattered off the boundary: the COM velocities
are changed so that it moves away from the QM region. Collisions act on molecular COMs only: every atom of a
molecule receives the same velocity change, so positions and internal
motion (rotation, vibration) are left unchanged, and the changes in total
momentum, angular momentum and kinetic energy are those of the COMs
(Lemma~\ref{SI-lem:col_kick}). If Algorithm~\ref{alg:ellipsoid_search}
returns a partner $p$, molecule $j$ exchanges its normal momentum with
$p$ alone (pairwise exchange, \textsc{Collide} in
Algorithm~\ref{alg:collision}). If no partner exists, or a single
partner cannot stop the crossing, $j$ collides with all QM molecules that
shape the boundary next to it (multi-body collision, \textsc{MultiCollide} in
Algorithm~\ref{alg:collision}). Proofs of the statements in this section
are given in Sec.~\ref{SI-app:collisions} of the ESI.

\paragraph{Boundary gradient.}
Regarded as a function of the COMs, the signed distance $\rho_j$ of
Eq.~\eqref{eq:signed_dist} depends on $\mathbf{R}_j$ directly and on the
QM COMs through $\mathbf{c}$ and $\mathbf{Q}$, which are determined by the
support set $\mathcal{S}$ of Eq.~\eqref{eq:support_set} up to the weights of
order $\mu_\varepsilon$ of the other QM molecules (Sec.~\ref{sec:mvee}). Its gradient
with respect to the COMs of the molecules $k \in \mathcal{C} =
\mathcal{S}\cup\{j\}$ is
\begin{equation}
  \mathbf{g}_k = \frac{\partial\rho_j}{\partial\mathbf{R}_k},
  \quad k \in \mathcal{C}, \qquad
  \mathbf{g}_j = \hat{\mathbf{n}}(\mathbf{R}_j),
\end{equation}
with $\hat{\mathbf{n}}$ the outward unit normal of
Eq.~\eqref{eq:normal} at the closest surface point
(Lemma~\ref{SI-lem:col_normal}), and $\mathbf{g}_i = \mathbf{0}$ for QM molecules
$i \notin \mathcal{S}$. The gradients $\mathbf{g}_k$ of the QM molecules ($k \in S$) are evaluated by
central finite differences, refitting the MVEE with the solver and tolerance
used for the boundary itself (Sec.~\ref{sec:mvee}) after displacing
$\mathbf{R}_k$ by $\pm h$, with $h = 10^{-10}$~\AA. The step must be this small because, when many QM
molecules crowd on the surface, the slope of $\rho_j$ changes over the
distance between neighboring molecules and, at the finest, over
$\varepsilon\,\lVert\mathbf{R}-\mathbf{c}\rVert \sim 5\times10^{-10}$~\AA, the
distance over which the weights of Sec.~\ref{sec:mvee} shift from one molecule
to its neighbor. A finite difference with $h$ below this scale is accurate only
if the fit carries no noise beyond round-off ($\sim 10^{-14}$~\AA), since any
noise in $\rho_j$ is divided by $h$ in the difference quotient
(Remark~\ref{SI-rem:col_fd}). Since $\rho_j$
is invariant under a global translation or rotation of all molecules
(Lemma~\ref{SI-lem:col_invariance}),
\begin{equation}
  \sum_{k\in\mathcal{C}} \mathbf{g}_k = \mathbf{0}, \qquad
  \sum_{k\in\mathcal{C}} (\mathbf{R}_k-\mathbf{c})\times\mathbf{g}_k
  = \mathbf{0};
  \label{eq:g_invariance}
\end{equation}
the small residual of the finite differences and of the omitted
non-support molecules is removed by a least-norm correction of the QM rows
(Proposition~\ref{SI-prop:col_lsq}), so that Eq.~\eqref{eq:g_invariance} holds
to machine precision. The rate at which molecule $j$ approaches the boundary
is
\begin{equation}
  \dot\rho_j = \sum_{k\in\mathcal{C}} \mathbf{g}_k\cdot\mathbf{U}_k,
  \qquad \mathbf{U}_k = \mathbf{V}_k + \mathbf{W}_k,
  \label{eq:approach_rate}
\end{equation}
where $\mathbf{W}_k$ is the COM of the random displacement
$\mathbf{d}_n$ [Eq.~\eqref{eq:random_disp}] of molecule $k$ divided by
$\Delta t$, which drifts with $\mathbf{V}_k$ in Eq.~\eqref{eq:drift}
($\mathbf{W}_k = \mathbf{0}$ for $\gamma = 0$); $\dot\rho_j < 0$ means that
molecule $j$ approaches the boundary.

\begin{figure}
    \centering
    \includegraphics[width=1\linewidth]{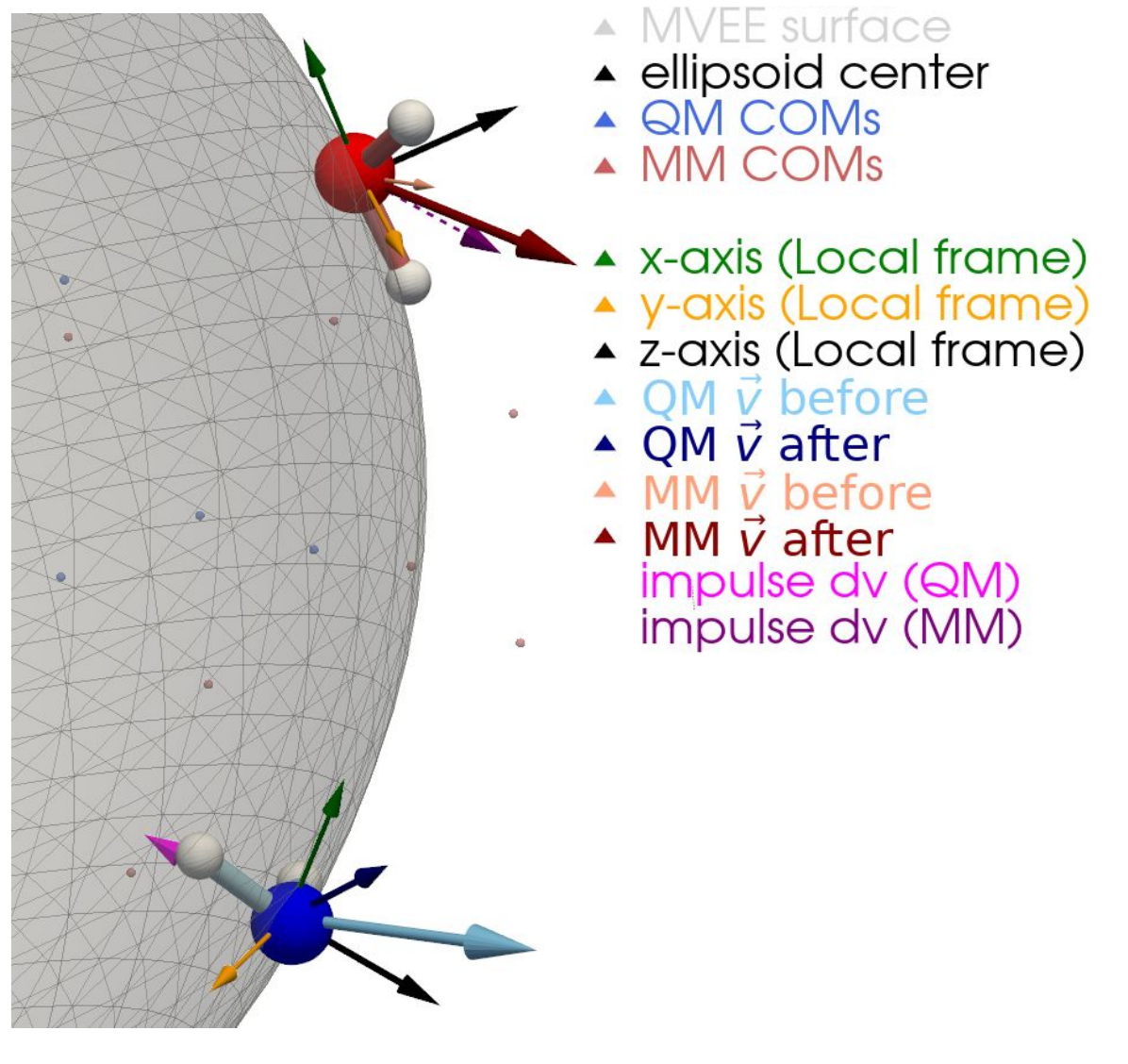}
    \caption{Pairwise collision at the ellipsoidal boundary. Shown are the
    local frame $\mathbf{\Omega}_p$ at the closest surface point of the QM
    partner $p$ (its $z$ axis is the outward surface normal
    $\hat{\mathbf{n}}_p$), the COMs of the QM partner $p$ and the MM
    molecule $j$, their velocities before and after the collision, and the
    resulting velocity changes $\Delta\mathbf{V}$ along
    $\hat{\mathbf{n}}_p$.}
    \label{fig:collision_dynamics}
\end{figure}

\paragraph{Pairwise exchange in the local frame.}
At the closest surface point of the partner $p$, selected by
Eqs.~\eqref{eq:partner1}--\eqref{eq:partner2}, a local
orthonormal frame $\mathbf{\Omega}_p = (\hat{\mathbf{t}}_1,
\hat{\mathbf{t}}_2, \hat{\mathbf{n}}_p)$ is constructed, with
$\hat{\mathbf{n}}_p \equiv \hat{\mathbf{n}}(\mathbf{R}_p)$,
$\hat{\mathbf{t}}_1$ along the tangential part of $\mathbf{V}_p$, and
$\hat{\mathbf{t}}_2 = \hat{\mathbf{n}}_p\times\hat{\mathbf{t}}_1$. Both COM
velocities are expressed in this frame,
$\tilde{\mathbf{v}} = \mathbf{\Omega}_p^{\mathsf T}\mathbf{V}$, and only
their normal ($z$) components are changed, by the one-dimensional elastic
collision
\begin{subequations}
\label{eq:pair_exchange}
\begin{align}
  \tilde v_{p,z}' &= \frac{(M_p - M_j)\,\tilde v_{p,z}
    + 2M_j\,\tilde v_{j,z}}{M_p + M_j}, \\
  \tilde v_{j,z}' &= \frac{(M_j - M_p)\,\tilde v_{j,z}
    + 2M_p\,\tilde v_{p,z}}{M_p + M_j},
\end{align}
\end{subequations}
where $M_p$ and $M_j$ are the molecular masses; for equal masses this is a
swap of the normal components (Proposition~\ref{SI-prop:col_lsq}). The tangential components are unchanged,
and the new velocities are
$\mathbf{V}' = \mathbf{\Omega}_p\tilde{\mathbf{v}}'$; the result depends on
the frame only through $\hat{\mathbf{n}}_p$. Because the MVEE is
anisotropic, its normal varies along the surface; performing the exchange
along the local normal $\hat{\mathbf{n}}_p$, rather than along a fixed
axis, makes the collision follow the boundary geometry at the point of
contact (Fig.~\ref{fig:collision_dynamics}). The exchange reverses the
relative normal velocity of the pair and conserves its total linear
momentum and kinetic energy (Proposition~\ref{SI-prop:col_pair}). It does not
conserve angular momentum in general: the two equal and opposite impulses
$\pm I\hat{\mathbf{n}}_p$, with
$I = 2M_pM_j(\tilde v_{j,z} - \tilde v_{p,z})/(M_p + M_j)$, act at different
points and change the total angular momentum by
$\Delta\mathbf{L} = (\mathbf{R}_p - \mathbf{R}_j)\times I\,\hat{\mathbf{n}}_p$,
which vanishes only if the line joining the two COMs is parallel to
$\hat{\mathbf{n}}_p$.

\paragraph{Acceptance of the pairwise exchange.}
An exchange with a single partner reverses the approach only if the
boundary next to molecule $j$ is shaped by $p$ alone. In general several
molecules of $\mathcal{S}$ shape it, and an exchange with one of them can
leave molecule $j$ still crossing. The pairwise result is therefore
accepted only if the approach rate after the exchange,
Eq.~\eqref{eq:approach_rate} with the full gradient, is non-negative.
Otherwise it is discarded and the multi-body collision is applied to the
velocities before the exchange. The multi-body collision is also used
directly when molecule $j$ collides again within the same time step after
a drift shorter than a fraction $\theta_{\mathrm{rep}} = 10^{-4}$ of the
step, which indicates that the previous collision did not separate it from
the boundary.

\paragraph{Multi-body collision.}
All molecules\label{subsec:multi_body_collision} $k \in \mathcal{C}$ receive a velocity change along their
gradient,
\begin{equation}
  \Delta\mathbf{V}_k = J\,\frac{\mathbf{g}_k}{M_k},
  \qquad
  J = -\frac{2\dot\rho_j}{\Gamma}, \qquad
  \Gamma = \sum_{k\in\mathcal{C}} \frac{|\mathbf{g}_k|^2}{M_k},
  \label{eq:multi_collision}
\end{equation}
for an approaching molecule ($\dot\rho_j < 0$), and $J = 0$ otherwise. This
is the velocity change of smallest kinetic energy that reverses the
approach rate (Proposition~\ref{SI-prop:col_multi}). The collision changes
only the velocities $\mathbf{V}_k$; the random-displacement velocities
$\mathbf{W}_k$ are unchanged. The approach rate after the collision is
$\dot\rho_j + J\Gamma = -\dot\rho_j > 0$, so molecule $j$ always leaves
the boundary (Proposition~\ref{SI-prop:col_multi}). By Eq.~\eqref{eq:g_invariance}, which together with
$\sum_k \mathbf{g}_k = \mathbf{0}$ also gives
$\sum_k \mathbf{R}_k\times\mathbf{g}_k = \mathbf{0}$, the total linear and
angular momentum are conserved exactly,
$\Delta\mathbf{P}_{\mathrm{tot}} = J\sum_k\mathbf{g}_k = \mathbf{0}$ and
$\Delta\mathbf{L}_{\mathrm{tot}} = J\sum_k\mathbf{R}_k\times\mathbf{g}_k =
\mathbf{0}$, and the kinetic energy changes by
\begin{equation}
  \Delta E_{\mathrm{kin}} = -J \sum_{k\in\mathcal{C}}
  \mathbf{g}_k\cdot\mathbf{W}_k,
\end{equation}
i.e.\ it is conserved exactly for $\gamma = 0$. Since $J$ is computed from
the same $\mathbf{g}_k$ that define the impulse, the reversal of the
approach rate and the energy change hold for any $\mathbf{g}_k$, and the
conservation of momentum and angular momentum holds whenever
Eq.~\eqref{eq:g_invariance} is satisfied; all of these properties are
therefore independent of the finite-difference error in $\mathbf{g}_k$
(Remark~\ref{SI-rem:col_robust}).
Equation~\eqref{eq:multi_collision} is the specular reflection of the
mass-weighted velocities of $\mathcal{C}$ at the constraint surface
$\rho_j = 0$ in configuration space, i.e.\ the elastic collision with the
hard constraint $\rho_j \ge 0$ (Proposition~\ref{SI-prop:col_reflect}). If a
single QM molecule $p$ shapes the boundary ($\mathbf{g}_p = -\hat{\mathbf{n}}$,
$\mathbf{g}_j = \hat{\mathbf{n}}$) and $\gamma = 0$, it reduces to the
pairwise exchange of Eq.~\eqref{eq:pair_exchange} for any masses
(Proposition~\ref{SI-prop:col_reduce}). As a safeguard, the
step is aborted if molecule $j$ is found inside the boundary at the start
of a leg ($\theta^{*} = 0$ in Algorithm~\ref{alg:ellipsoid_search}) while
already moving away from it ($J = 0$), a situation that a collision cannot
resolve; with converged MVEE fits it does not occur.

\begin{widealgorithm}[t]
\caption{Collision resolution at the contact point. Both functions act on
the velocities $\mathbf{v}$ at the contact configuration; \textsc{Collide}
also uses $\theta^{*}$ and $\ell$ of the current leg and the set
$\mathcal{D}$ of MM molecules that have already collided in this step.}
\label{alg:collision}
\begin{algorithmic}[1]
\Function{Collide}{$\mathbf{v};\, j, p$}
  \If{$j \in \mathcal{D}$ \textbf{and} $\theta^{*}\ell \le \theta_{\mathrm{rep}}$}
    \State \Return \Call{MultiCollide}{$\mathbf{v};\, j$}
      \Comment{repeated contact}
  \EndIf
  \State $\mathbf{\Omega}_p \gets (\hat{\mathbf{t}}_1,\hat{\mathbf{t}}_2,\hat{\mathbf{n}}_p)$
    at the closest surface point of $\mathbf{R}_p$
  \State $\tilde{\mathbf{v}}_p \gets \mathbf{\Omega}_p^{\mathsf T}\mathbf{V}_p$,
    \; $\tilde{\mathbf{v}}_j \gets \mathbf{\Omega}_p^{\mathsf T}\mathbf{V}_j$
  \State update $\tilde v_{p,z}$, $\tilde v_{j,z}$ by
    Eq.~\eqref{eq:pair_exchange}; \;
    $\mathbf{V}_p^{*} \gets \mathbf{\Omega}_p\tilde{\mathbf{v}}_p'$,
    \; $\mathbf{V}_j^{*} \gets \mathbf{\Omega}_p\tilde{\mathbf{v}}_j'$
  \State $\{\mathbf{g}_k\}_{k\in\mathcal{C}} \gets \textsc{BoundaryGradient}(j)$
  \If{$\dot\rho_j(\mathbf{V}^{*}) \ge 0$}
    \Comment{Eq.~\eqref{eq:approach_rate}}
    \State add $\mathbf{V}_p^{*}-\mathbf{V}_p$, $\mathbf{V}_j^{*}-\mathbf{V}_j$
      to all atoms of $p$, $j$; \Return $\mathbf{v}$
      \Comment{pairwise accepted}
  \EndIf
  \State \Return \Call{MultiCollide}{$\mathbf{v};\, j$}
    \Comment{discard $\mathbf{V}^{*}$}
\EndFunction
\Statex
\Function{MultiCollide}{$\mathbf{v};\, j$}
  \State $\{\mathbf{g}_k\}_{k\in\mathcal{C}} \gets \textsc{BoundaryGradient}(j)$
    \textbf{if} not yet computed
  \State $\dot\rho_j \gets \sum_{k} \mathbf{g}_k\cdot\mathbf{U}_k$; \;
    $J \gets -2\min(\dot\rho_j,0)/\Gamma$
  \State add $\Delta\mathbf{V}_k = J\,\mathbf{g}_k/M_k$ to all atoms of
    each $k \in \mathcal{C}$
    \Comment{Eq.~\eqref{eq:multi_collision}}
  \State \Return $\mathbf{v}$
\EndFunction
\end{algorithmic}
\end{widealgorithm}

\section{Computational details}
\label{sec:compdetails}
All simulations were performed with the Atomic Simulation Environment (ASE)~\cite{ase}, using a modified version that implements the MEC-FIRES integrator. The test system was a cubic periodic box of 512 water molecules ($8\times8\times8$) with an edge length of $L = 24.83$~\AA, which corresponds to 1.00~g\,cm$^{-3}$. The water was described by the rigid TIP3P model~\cite{tip3p} with a 7.0~\AA{} cutoff applied on the O--O distance of each molecule pair, using the minimum-image convention. The rigid geometry was enforced by holding the O--H and H--H distances fixed with SHAKE/RATTLE to a tolerance of $10^{-10}$. The initial configuration was built by placing water molecules with random orientations on a slightly perturbed cubic lattice (spacing 3.104~\AA). It was relaxed with up to 100 FIRE~\cite{fire} steps ($f_\mathrm{max} = 0.5$~eV\,\AA$^{-1}$) and then equilibrated for 200 steps (100~fs) of Langevin dynamics at 300~K with a strong friction of 0.1~fs$^{-1}$. The QM region was then defined as the water molecules whose centers of mass (COMs) lay, in the minimum image, inside an ellipsoid centered in the box with semi-axes of 6.5, 5.0 and 4.0~\AA. Any MM molecule whose COM fell inside the minimum-volume enclosing ellipsoid (MVEE) of the QM COMs was added to the QM region, and this was repeated until the partition was self-consistent. The final partition had 20 QM and 492 MM molecules. Because the whole system was described by TIP3P, the QM/MM partition is only a label, so any structural differences come from the MEC-FIRES boundary alone.

In MEC-FIRES, the boundary is the MVEE of the QM COMs, refitted at every step. An MM molecule that reaches it undergoes an elastic collision with a QM molecule on the ellipsoid surface. To handle periodicity, every molecule was shifted as a whole by lattice vectors before each step, so that its COM lay in the minimum image around the current ellipsoid center. These shifts leave energies and forces unchanged. The largest semi-axis of the ellipsoid was required to stay below $L/2 - 1$~\AA. MEC-FIRES dynamics were run at 300~K with a friction coefficient of 0.01~fs$^{-1}$ and a 0.5~fs time step, using the Langevin integrator of Vanden-Eijnden and Ciccotti~\cite{langevin} combined with RATTLE.  The run lasted about $1.15\times10^{5}$ steps ($\approx$58~ps), and configurations were saved every 100 steps (50~fs).
 A reference Langevin (NVT) simulation without a boundary was run in lockstep with ASE's implementation of the same integrator. It started from the same positions and velocities, used no center-of-mass correction, and was given the same random numbers as the MEC-FIRES run at every step. Up to the first collision the two trajectories therefore agree to within round-off and the constraint tolerance.

Radial distribution functions for O--O, O--H and H--H pairs were computed from the frames saved after the first 5~ps of each trajectory. In the MEC-FIRES run the QM molecules served as centers. In the reference run all molecules served as centers, which gives the unperturbed bulk $g(r)$. Distances were evaluated in the minimum image up to 10~\AA (below $L/2$) with a bin width of 0.05~\AA, and $g(r)$ was normalized by the ideal-gas pair density of the cell volume. Uncertainties are standard errors over five consecutive blocks of frames, and the difference $\Delta g(r) = g_\mathrm{MEC-FIRES} - g_\mathrm{NVT}$ is shown together with its $\pm 2\sigma$ band.

\section{Results}
\label{sec:Results}

\begin{figure*}[t]
    \centering
    \includegraphics[width=\textwidth]{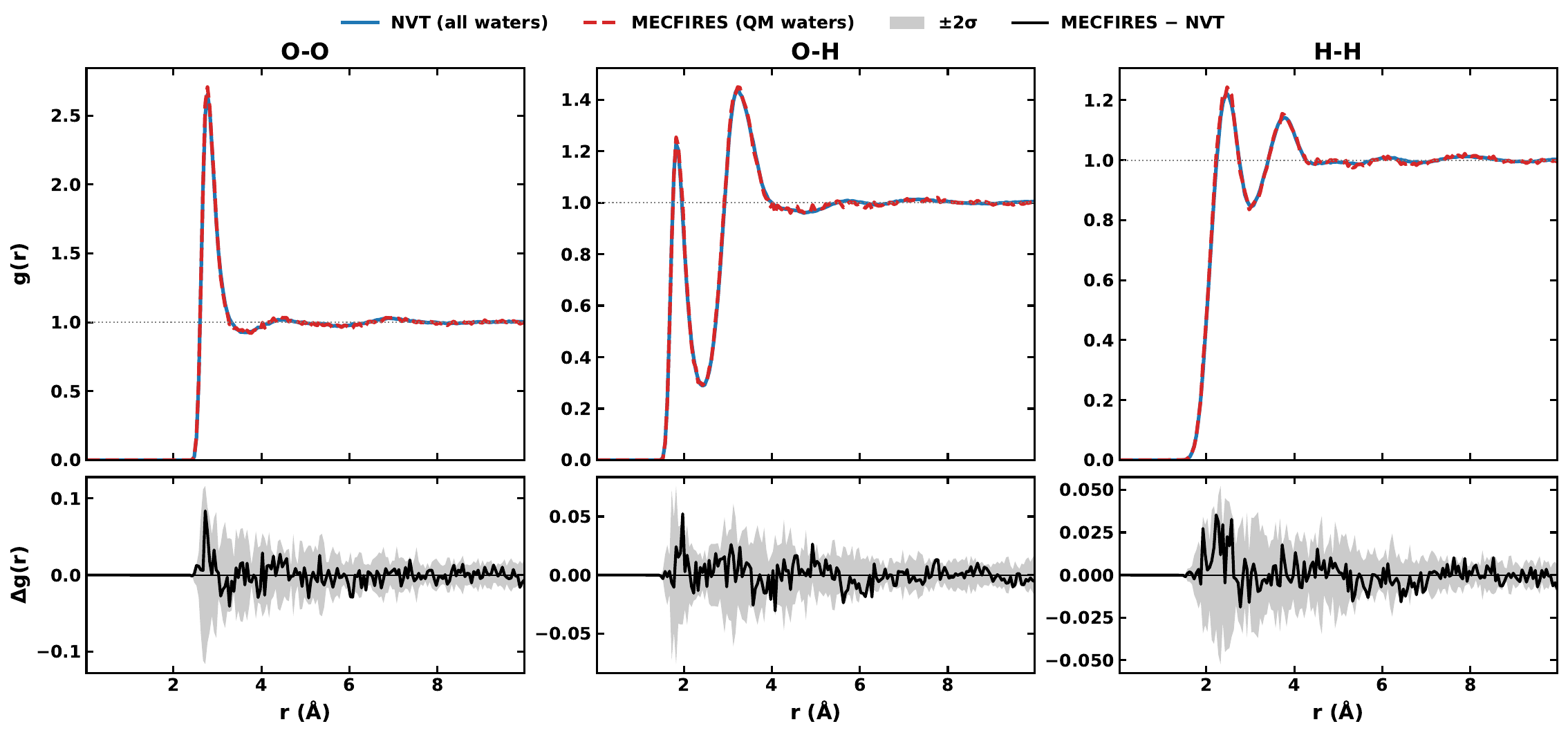}
    \caption{Radial distribution functions of TIP3P water. Top: $g(r)$ for O--O, O--H and H--H pairs around the QM water molecules in the MEC-FIRES simulation (dashed red) and around all water molecules in the reference NVT simulation without a boundary (solid blue). Bottom: the difference $\Delta g(r) = g_\mathrm{MEC-FIRES} - g_\mathrm{NVT}$ (black), with the $\pm 2\sigma$ uncertainty from block averaging (grey band).}
    \label{fig:rdf}
\end{figure*}

\subsection{Radial distribution functions (O-O, O-H and H-H)}

Figure~\ref{fig:rdf} compares the radial distribution functions around the 20 QM water molecules in the MEC-FIRES simulation with those around all 512 water molecules in the reference NVT simulation without a boundary, and Table~\ref{tab:rdf} lists their main features. The two sets of curves overlap over the whole range of 0--10~\AA. The O--O distribution has its first maximum at 2.78~\AA{} in both simulations, with heights of 2.71 (MEC-FIRES) and 2.65 (NVT). It is followed by a minimum near 3.5~\AA{} and the weak second shell characteristic of TIP3P~\cite{tip3p}. In the O--H distribution, the hydrogen-bond peak at $r \approx 1.85$~\AA{} and the deep minimum at $r \approx 2.4$~\AA{} coincide in the two simulations. So does the highest maximum, at 3.23~\AA{} ($g = 1.45$ vs.\ 1.44). The H--H distribution has its first maximum at 2.48~\AA{} in both simulations ($g = 1.24$ vs.\ 1.22). The positions of all maxima therefore agree to within the bin width of 0.05~\AA, and their heights agree to within 0.06. The differences $\Delta g(r) = g_\mathrm{MEC-FIRES} - g_\mathrm{NVT}$ (lower panels of Fig.~\ref{fig:rdf}) fluctuate around zero with no systematic trend. The largest deviation for each pair occurs on the flanks of the first-shell peaks, where $g(r)$ changes most steeply (Table~\ref{tab:rdf}). For O--O and H--O it lies within the $2\sigma$ uncertainty. For O--H and H--H it slightly exceeds $2\sigma$ (0.052 vs.\ 0.042 and 0.035 vs.\ 0.031), each in a single bin. This is expected from chance alone: with 200 bins per distribution, about 5\% of them, roughly ten, should lie outside $\pm 2\sigma$. The uncertainty is dominated by the MEC-FIRES data, because that simulation averages over only 20 center molecules rather than 512.

\begin{table*}
    \centering
    \small
    \setlength{\tabcolsep}{4pt}
    \caption{Highest maximum of $g(r)$ beyond 1.5~\AA{} for the MEC-FIRES simulation (centers: the 20 QM water molecules) and the reference NVT simulation (centers: all 512 water molecules), and the largest deviation $\max|\Delta g|$ between the two, with its position and the $2\sigma$ uncertainty at that position. The first atom of each pair belongs to the center molecule.}
    \label{tab:rdf}
    \begin{tabular}{|l|c|c|c|c|c|c|}
        \hline
        Pair & $r_\mathrm{max}$ (\AA) & $g_\mathrm{max}^\mathrm{MEC-FIRES}$ & $g_\mathrm{max}^\mathrm{NVT}$ & $\max|\Delta g|$ & $r$ (\AA) & $2\sigma$ \\
        \hline
        O--O & 2.78 & 2.71 & 2.65 & 0.084 & 2.73 & 0.116 \\
        O--H & 3.23 & 1.45 & 1.44 & 0.052 & 1.98 & 0.042 \\
        H--O & 3.23 & 1.47 & 1.44 & 0.047 & 1.83 & 0.056 \\
        H--H & 2.48 & 1.24 & 1.22 & 0.035 & 2.23 & 0.031 \\
        \hline
    \end{tabular}
\end{table*}

The QM region is small: on average, the QM oxygen atoms lie only 4.8~\AA{} from the center of the box. As a result, the boundary runs through the first solvation shell of the QM molecules. In the MEC-FIRES simulation, the first O--O maximum around the QM molecules splits almost evenly between QM neighbors ($g = 1.38$) and MM neighbors ($g = 1.35$). About half of the hydrogen-bonded neighbors of a QM molecule are thus MM molecules on the other side of the boundary. An artifact of the boundary, such as an accumulation or depletion of molecules near it, would therefore show up directly as a systematic feature in the first-shell region of $\Delta g(r)$, and no such feature is observed. Within the statistical precision of the simulation, the elastic-collision boundary of MEC-FIRES leaves the local liquid structure around the QM region indistinguishable from that of the unconstrained liquid.

\begin{figure*}[t]
    \centering
    \includegraphics[width=\textwidth]{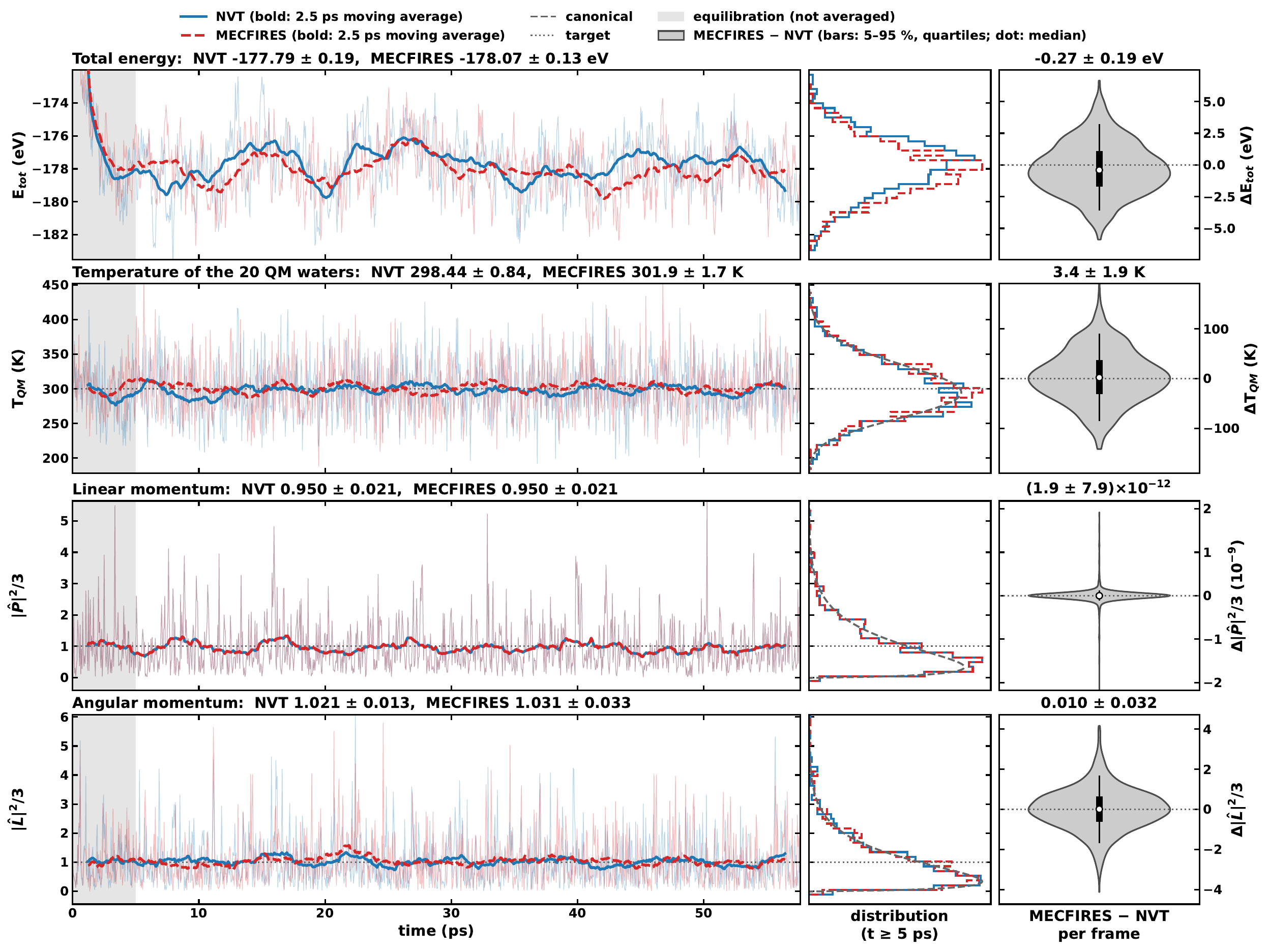}
   \caption[Energy, temperature and momenta in the MEC-FIRES water box]{%
    Total energy, temperature and momenta of the MEC-FIRES simulation (red, dashed) and the reference NVT simulation without a boundary (blue, solid). The system is a periodic box of 512 rigid TIP3P water molecules, of which 20 are QM and 492 MM; both runs start from the same configuration and use the same random numbers. From top to bottom: total energy $E_\mathrm{tot}$; temperature $T_\mathrm{QM}$ of the 20 QM molecules; and the normalized squared linear and angular momenta of the whole system, $|\hat{P}|^2/3$ and $|\hat{L}|^2/3$. These are defined by $\hat{P} = \mathbf{P}/\sqrt{M k_\mathrm{B} T}$ and $\hat{L} = \mathbf{I}^{-1/2}\mathbf{L}/\sqrt{k_\mathrm{B} T}$, where $M$ is the total mass and $\mathbf{L}$ and the inertia tensor $\mathbf{I}$ are taken about the center of mass. Left: values every 50~fs (thin lines) and their 2.5~ps moving averages (thick lines). The shaded first 5~ps are treated as equilibration and excluded from all averages and distributions. Middle: distributions for $t \geq 5$~ps, together with the canonical distributions (gray, dashed). These are $T\chi^2_{120}/120$ for $T_\mathrm{QM}$ (six degrees of freedom per rigid molecule) and $\chi^2_3/3$ for $|\hat{P}|^2/3$ and $|\hat{L}|^2/3$. Dotted lines mark the target values (300~K and 1). Right: distributions of the frame-by-frame difference MEC-FIRES $-$ NVT for $t \geq 5$~ps, shown as violins with the median (white dot), the interquartile range (thick bar) and the 5--95\,\% range (thin bar); dotted lines mark zero difference. Titles above the left panels give the production means of both runs, and titles above the right panels give the mean difference, each with a standard error from ten blocks. The linear-momentum traces of the two runs coincide: their frame-by-frame differences stay below $2\times10^{-9}$.}
    \label{fig:conservation}
\end{figure*}

\subsection{Energy, temperature and momentum conservation}

A boundary that separates QM and MM molecules by elastic collisions must not act as a source or sink of energy or momentum. In particular, it must not heat or cool the QM region, which exchanges momentum with the MM region at every collision. Figure~\ref{fig:conservation} tests this by comparing the MEC-FIRES simulation with the reference NVT simulation 58~ps. During this time, 1471 boundary collisions occurred, on average one every 39~fs. In the first few picoseconds, the total energy of both runs drops by about 4~eV as the liquid relaxes from its lattice-derived starting structure. We therefore treat the first 5~ps as equilibration and report averages over the remaining 53~ps. After this initial relaxation, all four quantities are stationary in both simulations, and their 2.5~ps moving averages fluctuate about constant values with no drift.

The two runs are identical until the first boundary collision and decorrelate afterwards. Because they share the starting configuration and the random numbers, we compare them both through their separate averages and through the frame-by-frame difference MEC-FIRES $-$ NVT (Fig.~\ref{fig:conservation}, right). The total energies fluctuate independently after decorrelation, so their per-frame difference spreads over several eV, but its distribution is centered on zero. The production averages are $-178.07 \pm 0.13$~eV for MEC-FIRES and $-177.79 \pm 0.19$~eV for NVT, and the mean difference, $-0.27 \pm 0.19$~eV, is 1.4 standard errors from zero. The temperature of the 20 QM molecules is the most direct test of the collision scheme. It averages $301.9 \pm 1.7$~K in MEC-FIRES and $298.44 \pm 0.84$~K in NVT, both within two standard errors of the 300~K target. The mean difference between the runs, $3.4 \pm 1.9$~K, is 1.8 standard errors from zero. In both runs, the distribution of $T_\mathrm{QM}$ follows the canonical distribution of a subsystem with 120 degrees of freedom (Fig.~\ref{fig:conservation}, middle). This shows that the collisions conserve the kinetic energy of the QM region on average and do not distort its fluctuations. In the NVT run, the 20 molecules labeled QM in the starting structure diffuse apart, so $T_\mathrm{QM}$ there is simply the temperature of a fixed 20-molecule subset of the liquid.

The total linear momentum provides an exact check. The pairwise forces sum to zero, and every collision conserves $\mathbf{P}$. In both runs, the total momentum therefore evolves only through the Langevin friction and noise, which are identical. Accordingly, the $|\hat{P}|^2/3$ traces of the two simulations coincide: their frame-by-frame difference stays below $2\times10^{-9}$, with a mean of $(1.9 \pm 7.9)\times10^{-12}$. Both runs give $\langle|\hat{P}|^2\rangle/3 = 0.950 \pm 0.021$. This value is slightly below the canonical value of 1, but it is the same in both runs, so it is a property of the sampled noise rather than of the boundary. The total angular momentum is not a constant of motion in a periodic cell, so it differs between the two runs once their trajectories decorrelate. Its distribution is nevertheless canonical in both, with means of $1.031 \pm 0.033$ (MEC-FIRES) and $1.021 \pm 0.013$ (NVT), both consistent with 1, and a mean difference of $0.010 \pm 0.032$. Taken together, the energy, the temperature of the QM region and both momenta agree with the reference simulation within two standard errors. The MEC-FIRES boundary therefore reproduces structural, thermal and momentum properties of an unconstrained reference within statistical precision while it continually separates the QM and MM molecules.

\section{Conclusion and Outlook}
\label{sec:Conclusion}

We have presented MEC-FIRES, an adaptive QM/MM boundary method in which the
QM and MM regions are separated by the minimum-volume ellipsoid enclosing the
centers of mass of the QM molecules. The ellipsoid is refitted at every time
step, so its shape follows the QM region rather than being fixed in advance,
and no central solute has to be designated. It is computed by a primal--dual
interior-point method stopped at a fixed point of the central path. This
solution is a smooth function of the molecular positions, contains every QM
molecule, and is obtained in a few tens of Newton steps, also when many
molecules lie on the boundary, where first-order schemes such as Khachiyan's
algorithm converge slowly. Boundary crossings are resolved within the time
step by splitting the drift of a kick--drift--kick integrator at the moments
of contact, so that a step without collisions reduces exactly to the
unmodified integrator and no additional force evaluations are needed. At each
contact, the MM molecule is scattered either by a pairwise exchange of
momentum along the local surface normal or, when several QM molecules shape
the boundary, by a multi-body collision. Both rules conserve the total linear
momentum exactly and, in the absence of friction, the kinetic energy.

Tests on liquid TIP3P water, in which the QM/MM partition is only a label,
show that the boundary leaves the simulated system indistinguishable from an
unconstrained reference within statistical precision. The O--O, O--H and H--H
radial distribution functions around the QM molecules reproduce those of the
bulk liquid, with peak positions within the bin width and no systematic
feature in the first solvation shell, although about half of the
hydrogen-bonded neighbors of a QM molecule lie on the other side of the
boundary. Over more than 1400 boundary collisions, the total energy, the
temperature of the QM region and both momenta agree with the reference
simulation within two standard errors, the temperature of the QM region
follows the canonical distribution, and the total linear momentum of the two
runs coincides to within $2\times10^{-9}$. The elastic-collision boundary
therefore neither heats nor cools the QM region and reproduces structural, thermal and momentum properties of an unconstrained reference
ensemble while it continually separates the two regions.

Several extensions follow naturally from this work. The most immediate is the
application to genuine QM/MM simulations, in which the QM molecules are
described by an electronic-structure method and the MM molecules by a force
field. There, the boundary prevents the discontinuities in energy and forces
that arise when molecules change their description, and the smaller QM region
enclosed by an ellipsoid around anisotropic solutes, such as elongated
molecules, ion pairs or active sites at protein surfaces, directly reduces
the cost of each electronic-structure calculation. A systematic comparison of
the number of QM molecules required by ellipsoidal and spherical boundaries
for such systems, together with the computational overhead of the collision
search, will quantify this gain. Further work includes mixtures of several
solvent species, flexible solvent models, and boundaries for QM regions that
are strongly non-convex, which could be described by unions of ellipsoids
fitted to subsets of the QM molecules. Because MEC-FIRES leaves the underlying
integrator unchanged, it can be added to existing molecular dynamics codes
with little effort, and we expect it to be useful wherever a mobile QM region
in a liquid environment must be maintained over long simulations.

\begin{acknowledgements}
This work was supported by the Icelandic Research Fund, project grant no.\ 2410644.
Computer resources, data storage, and user support were provided by the
Icelandic Research e-Infrastructure (IREI), funded by the Icelandic Infrastructure Fund.
\end{acknowledgements}

\newpage

\bibliography{references}

\onecolumngrid
\clearpage
\pdfbookmark[0]{Supporting Information}{supporting-information}
\label{SI-start}
\setcounter{section}{0}
\setcounter{equation}{0}
\setcounter{figure}{0}
\setcounter{table}{0}
\setcounter{algorithm}{0}
\makeatletter
\renewcommand{\thesection}{S\arabic{section}}
\renewcommand{\thesubsection}{S\arabic{section}.\arabic{subsection}}
\renewcommand{\p@subsection}{}
\renewcommand{\p@subsubsection}{}
\renewcommand{\theequation}{S\arabic{equation}}
\renewcommand{\thefigure}{S\arabic{figure}}
\renewcommand{\thetable}{S\arabic{table}}
\renewcommand{\thealgorithm}{S\arabic{algorithm}}
\def\theHsection{S\arabic{section}}
\def\theHsubsection{S\arabic{section}.\arabic{subsection}}
\def\theHequation{S\arabic{equation}}
\def\theHfigure{S\arabic{figure}}
\def\theHtable{S\arabic{table}}
\def\theHalgorithm{S\arabic{algorithm}}
\makeatother
\begin{center}
\textbf{\large Supporting Information}
\end{center}

\section{Theory}
\subsection{Notation}
\label{SI-sec:notation}

Equation numbers without the prefix ``S'' refer to the main text.

\begin{table}[h]
\centering
\caption{Symbols used in the derivations.}
\label{SI-tab:notation}
\begin{tabular}{@{}ll@{}}
\toprule
Symbol & Meaning \\
\midrule
$a_1,\dots,a_m \in \mathbb{R}^3$ & points to enclose (here the COMs of the QM molecules) \\
$\hat a_i = (a_i^\top, 1)^\top \in \mathbb{R}^4$ & lifted (homogeneous) points \\
$u \in \mathbb{R}^m$ & weights of the points \\
$\Delta$ & simplex of weights, $u \ge 0$, $\mathbf{1}^\top u = 1$ (Eq.~\eqref{SI-eq:weights}) \\
$c = c(u)$ & weighted centre, $\sum_i u_i a_i$ \\
$X = X(u)$ & weighted covariance, $\sum_i u_i (a_i - c)(a_i - c)^\top$ \\
$\hat X(u)$ & lifted matrix, $\sum_i u_i \hat a_i \hat a_i^\top$ ($4\times4$) \\
$\mathcal{D}$ & weights with $\hat X(u) \succ 0$ (Lemma~\ref{SI-lem:domain}) \\
$f(u)$ & dual objective, $\log\det\hat X(u)$ \\
$\kappa_i$ & squared Mahalanobis distance, $(a_i - c)^\top X^{-1}(a_i - c)$ \\
$\mathcal{E}(Q,c)$ & ellipsoid $\{x : (x - c)^\top Q (x - c) \le 1\}$, $Q \succ 0$ \\
$\delta(u)$ & duality gap, $(\max_i \kappa_i - 3)/4$ (main text Eq.~\eqref{eq:duality_gap}) \\
$\varepsilon$, $\mu_\varepsilon$ & tolerance and barrier parameter, $\mu_\varepsilon = 4\varepsilon/m$ \\
$M_k$, $\mathbf{R}_k$, $\mathbf{V}_k$ & mass, COM position and COM velocity of molecule $k$ \\
\bottomrule
\end{tabular}
\end{table}

\subsection{Ellipsoids and the minimum-volume enclosing ellipsoid}
\label{SI-sec:ellipsoids}

This section fixes what an ellipsoid is and collects its basic geometry:
when the quadratic form of main text Eq.~\eqref{eq:quadric_matrix} describes an
ellipsoid (Lemma~\ref{SI-proof:ellipsoid}), its volume (Lemma~\ref{SI-lem:vol}),
and its outward normal (Lemma~\ref{SI-proof:normal}). It ends with the
statement that the minimum-volume enclosing ellipsoid (MVEE) of a point set
exists and is unique (Theorem~\ref{SI-proof:mvee}); the full proof follows in
Sec.~\ref{SI-sec:dual}.

\begin{lemma}[Ellipsoid condition]\label{SI-proof:ellipsoid}
For symmetric $Q \in \mathbb{R}^{3\times3}$ and $c \in \mathbb{R}^3$, the set
$\{x : (x - c)^\top Q\, (x - c) = 1\}$ is an ellipsoid if and only if
$Q \succ 0$.
\end{lemma}

\begin{proof}
We call a set of points an ellipsoid if, after a rotation and a translation,
it can be written as $\sum_{i=1}^{3} y_i^2/a_i^2 = 1$ with semi-axes $a_i > 0$.
Every ellipsoid is therefore nonempty and bounded. Because $Q$ is symmetric,
the spectral theorem gives $Q = R\Lambda R^\top$, where
$\Lambda = \operatorname{diag}(\lambda_1,\lambda_2,\lambda_3)$ holds the real
eigenvalues of $Q$ and the columns of $R$ are corresponding orthonormal
eigenvectors. Replacing one column by its negative if necessary, we may take
$\det R = 1$, so that $R$ is a rotation. With the change of variables
$y = R^\top(x - c)$, a rotation and a translation, the equation becomes
\begin{equation}
\lambda_1 y_1^2 + \lambda_2 y_2^2 + \lambda_3 y_3^2 = 1 .
\label{SI-eq:si_diag}
\end{equation}

($\Leftarrow$) If $Q \succ 0$, then every $\lambda_i > 0$. Setting
$a_i = \lambda_i^{-1/2}$ turns Eq.~\eqref{SI-eq:si_diag} into
$\sum_i y_i^2/a_i^2 = 1$, an ellipsoid with semi-axes $a_i$, centre $c$ and
principal axes given by the columns of $R$.

($\Rightarrow$) Suppose $Q$ is not positive definite, so that $\lambda_k \le 0$
for some $k$.
\begin{enumerate}
  \item If every $\lambda_i \le 0$, the left-hand side of
  Eq.~\eqref{SI-eq:si_diag} is never positive, and the set is empty.
  \item Otherwise $\lambda_l > 0$ for some $l \ne k$. For any
  $t \in \mathbb{R}$, the point with $y_k = t$,
  $y_l = \sqrt{(1 - \lambda_k t^2)/\lambda_l}$ and the remaining coordinate
  equal to zero satisfies Eq.~\eqref{SI-eq:si_diag}; the square root is real
  since $\lambda_k \le 0$. Since $R$ is orthogonal and the length of a vector
  is at least the absolute value of each of its components,
  $\lvert x - c\rvert = \lvert y\rvert \ge \lvert t\rvert$. As $t$ can be
  arbitrarily large, the set is unbounded.
\end{enumerate}
In both cases the set is not an ellipsoid.
\end{proof}

\begin{lemma}[Volume of an ellipsoid]\label{SI-lem:vol}
For $Q \succ 0$ and $c \in \mathbb{R}^3$, the ellipsoid
$\mathcal{E}(Q,c) = \{x : (x-c)^\top Q (x-c) \le 1\}$ has volume
$\tfrac{4\pi}{3}\,\det(Q)^{-1/2}$.
\end{lemma}
\begin{proof}
The idea is to write the ellipsoid as a stretched and shifted unit ball, and
then use how stretching changes volume. Since $Q$ is symmetric and positive definite, it has a symmetric
positive-definite square root $Q^{1/2}$, with inverse $Q^{-1/2}$. Consider the
map $x = c + Q^{-1/2} y$, which stretches $y$ by $Q^{-1/2}$ and then shifts it by $c$. Substituting it into the ellipsoid condition gives Eq.~\eqref{SI-eq:ellipse2sphere}.
\begin{equation}
(x-c)^\top Q (x-c) = y^\top Q^{-1/2}\, Q\, Q^{-1/2} y = y^\top y = \|y\|^2
\label{SI-eq:ellipse2sphere}
\end{equation}
So $x$ lies in $\mathcal{E}(Q,c)$ exactly when $\|y\| \le 1$: the map sends
the unit ball $B = \{y : \|y\| \le 1\}$ onto the ellipsoid, one-to-one. By the \textit{change-of-variables formula}, a linear map multiplies all volumes by the
absolute value of its determinant, and a shift does not change volume. Here the linear part is $Q^{-1/2}$, with $\det Q^{-1/2} > 0$. Hence, using that the unit ball in three dimensions has volume $\tfrac{4\pi}{3}$, the ellipsoidal volume is given by Eq.~\eqref{SI-eq:evol}.
\begin{equation}
\operatorname{vol} \mathcal{E}(Q,c) = \det(Q)^{-1/2}\, \operatorname{vol} B
= \det(Q)^{-1/2} \cdot \tfrac{4\pi}{3}
\label{SI-eq:evol}
\end{equation}
\end{proof}

\begin{lemma}[Outward normal]\label{SI-proof:normal}
Let $Q \succ 0$ and let $\mathbf{P}$ be a point of the surface
$(\mathbf{x}-\mathbf{c})^\top Q(\mathbf{x}-\mathbf{c}) = 1$. Then
$\hat{\mathbf{n}} = Q(\mathbf{P}-\mathbf{c})/\lVert Q(\mathbf{P}-\mathbf{c})\rVert$
is its outward unit normal. If $\mathbf{P}$ is the surface point closest to
a point $\mathbf{R}$, then $\mathbf{R}-\mathbf{P} \parallel \hat{\mathbf{n}}$.
\end{lemma}

\begin{proof}
Let $f(\mathbf{x}) = (\mathbf{x}-\mathbf{c})^\top Q(\mathbf{x}-\mathbf{c})$,
so the surface is $f = 1$. Then
$\nabla f(\mathbf{P}) = 2Q(\mathbf{P}-\mathbf{c}) \neq \mathbf{0}$, and a
gradient is normal to its level set, so $\hat{\mathbf{n}} \parallel
\nabla f(\mathbf{P})$ is normal to the surface. It points outward because
$\hat{\mathbf{n}}^\top \nabla f(\mathbf{P}) =
2\lVert Q(\mathbf{P}-\mathbf{c})\rVert > 0$, so $f$ increases along it.
At the closest point to $\mathbf{R}$, the Lagrange condition gives
$\mathbf{R}-\mathbf{P} \parallel \hat{\mathbf{n}}$.
\end{proof}

\begin{theorem}[Existence and uniqueness of the MVEE]\label{SI-proof:mvee}
If the points $a_1,\dots,a_m \in \mathbb{R}^3$ do not all lie in a common
plane, the minimum-volume ellipsoid enclosing them exists and is unique.
\end{theorem}

\begin{proof}
Existence and uniqueness follow from Lemma~\ref{SI-lem:exist} and
Corollary~\ref{SI-cor:mvee} in Sec.~\ref{SI-sec:dual}, which also give the MVEE
explicitly. We sketch here a direct geometric argument.

Write $Q = A^2$ with $A \succ 0$ the symmetric positive-definite square root
of $Q$, and $b = Ac$. Then $\mathcal{E} = \{x : \lvert Ax - b\rvert \le 1\}$,
and by Lemma~\ref{SI-lem:vol} its volume is $\tfrac{4\pi}{3}\det(A)^{-1}$.
Finding the MVEE is therefore the problem
\begin{equation}
\max_{A \succ 0,\; b}\ \log\det A
\quad \text{subject to} \quad \lvert A a_i - b\rvert \le 1, \quad i = 1,\dots,m .
\label{SI-eq:si_mvee_problem}
\end{equation}
Each constraint is convex in $(A,b)$, and $\log\det$ is strictly concave on
positive-definite matrices.

\emph{Existence.} A large ball around all points is one enclosing ellipsoid,
so only ellipsoids at most as large as this ball need to be considered.
Because the points are not all in one plane, four of them form a
tetrahedron, and a small ball of radius $r > 0$ fits inside it. Every
enclosing ellipsoid contains the tetrahedron, and therefore this small ball.
This prevents the ellipsoid from becoming arbitrarily thin in any direction:
its semi-axes are at least $r$, so the eigenvalues of $A$ are at most $1/r$.
Since only ellipsoids no larger than the starting ball are considered, the
ellipsoid cannot become arbitrarily long in any direction either, so the
eigenvalues of $A$ are also bounded away from zero. Its centre is also
confined, as the ellipsoid must contain the small ball. The candidate
ellipsoids therefore form a closed and bounded set of parameters $(A, b)$,
with $A$ positive definite throughout, and the continuous function
$\log\det A$ attains its maximum on it.

\emph{Uniqueness.} Suppose two different ellipsoids, with parameters
$(A_1, b_1)$ and $(A_2, b_2)$, both have the minimum volume. Their average
$(A, b) = \tfrac12 (A_1 + A_2,\ b_1 + b_2)$ still encloses all points:
averaging the two conditions $\lvert A_1 a_i - b_1\rvert \le 1$ and
$\lvert A_2 a_i - b_2\rvert \le 1$ keeps each point inside. If the shapes
differ ($A_1 \ne A_2$), the average has a strictly larger $\log\det A$, and
hence a strictly smaller volume, because $\log\det$ is strictly concave.
This contradicts optimality, so $A_1 = A_2 = A$. If the positions differ
($b_1 \ne b_2$), every point lies strictly inside the average ellipsoid,
since the midpoint of two different points of a ball lies strictly inside
the ball. Such an ellipsoid can be shrunk slightly and still enclose all
points, again a contradiction. So $b_1 = b_2$.
\end{proof}

\subsection{Dual formulation and optimality}
\label{SI-sec:dual}

Instead of searching over ellipsoids directly, we assign a weight to each
point and maximise $\log\det\hat X(u)$ over the weights. This section shows
that this problem is well posed (Lemmas~\ref{SI-lem:lift}--\ref{SI-lem:exist}),
that it is the dual of the MVEE problem (Proposition~\ref{SI-prop:dual}), and
that its solution gives the MVEE (Theorems~\ref{SI-thm:bound} and~\ref{SI-thm:kw},
Corollary~\ref{SI-cor:mvee}).

\textbf{General assumptions.} Assume the points $a_1,\dots,a_m \in \mathbb{R}^3$
are not all coplanar. The admissible weights form the simplex
\begin{equation}
\Delta = \{u \in \mathbb{R}^m : u \ge 0,\ \mathbf{1}^\top u = 1\} .
\label{SI-eq:weights}
\end{equation}
For $u \in \Delta$ we write $c = \sum_i u_i a_i$,
$X = \sum_i u_i (a_i - c)(a_i - c)^\top$,
$\kappa_i = (a_i - c)^\top X^{-1} (a_i - c)$, and
$\hat a_i = (a_i^\top, 1)^\top \in \mathbb{R}^4$. The dual MVEE problem
(Eq.~\eqref{eq:mvee_dual} of the main text) is
\begin{equation}
\max_{u \in \Delta} \; \log\det \hat X(u),
\qquad
\hat X(u) = \sum_{i=1}^m u_i\, \hat a_i \hat a_i^\top ,
\label{SI-eq:mvee_dual}
\end{equation}
and its optimality conditions
(Eqs.~\eqref{eq:kw_condition1}--\eqref{eq:kw_condition2} of the main text)
are
\begin{align}
\kappa_i &\le 3 \quad \text{for all } i, \label{SI-eq:kw_condition1}\\
\kappa_i &= 3 \quad \text{for all } i \text{ with } u_i > 0. \label{SI-eq:kw_condition2}
\end{align}

\begin{lemma}[Lifting]\label{SI-lem:lift}
Let $u \in \mathbb{R}^m$ with $u \ge 0$ and $\mathbf{1}^\top u = \sum_{i=1}^{m} u_i = 1$, and let
\begin{equation}
c = \sum_{i=1}^m u_i a_i, \qquad
X = \sum_{i=1}^m u_i (a_i - c)(a_i - c)^\top, \qquad
\hat X = \sum_{i=1}^m u_i \hat a_i \hat a_i^\top, \quad
\hat a_i = \begin{pmatrix} a_i \\ 1 \end{pmatrix} \in \mathbb{R}^4 .
\label{SI-eq:lift_1}
\end{equation}
Then:
\begin{enumerate}
  \item[(i)] $\hat X$ has the block form
  \begin{equation}
  \hat X = \begin{pmatrix} X + cc^\top & c \\ c^\top & 1 \end{pmatrix}
         = L \begin{pmatrix} X & 0 \\ 0 & 1 \end{pmatrix} L^\top,
  \qquad
  L = \begin{pmatrix} I_3 & c \\ 0 & 1 \end{pmatrix};
\label{SI-eq:lift_2}
\end{equation}
  \item[(ii)] $\det \hat X = \det X$, and $\hat X \succ 0$ if and only if $X \succ 0$;
\end{enumerate}
and, if $X \succ 0$,
\begin{enumerate}
  \item[(iii)] $\hat X^{-1} = \begin{pmatrix} X^{-1} & -X^{-1}c \\
                -c^\top X^{-1} & 1 + c^\top X^{-1} c \end{pmatrix}$;
  \item[(iv)] for every $x \in \mathbb{R}^3$,
  \begin{equation}
  \begin{pmatrix} x \\ 1 \end{pmatrix}^{\!\top} \hat X^{-1}
  \begin{pmatrix} x \\ 1 \end{pmatrix}
  = 1 + (x - c)^\top X^{-1} (x - c);
\label{SI-eq:lift_3}
\end{equation}
  in particular $\hat a_i^\top \hat X^{-1} \hat a_i = 1 + \kappa_i$.
\end{enumerate}
\end{lemma}

\begin{proof}
\emph{(i)} Each lifted outer product is
\begin{equation}
\hat a_i \hat a_i^\top = \begin{pmatrix} a_i a_i^\top & a_i \\ a_i^\top & 1 \end{pmatrix},
\label{SI-eq:lift_4}
\end{equation}
so, using $\sum_i u_i a_i = c$ and $\sum_i u_i = 1$,
\begin{equation}
\hat X = \begin{pmatrix} \sum_i u_i a_i a_i^\top & c \\ c^\top & 1 \end{pmatrix}.
\label{SI-eq:lift_5}
\end{equation}
Expanding the covariance,
\begin{equation}
X = \sum_i u_i a_i a_i^\top - \Big(\sum_i u_i a_i\Big) c^\top
    - c \Big(\sum_i u_i a_i\Big)^{\!\top} + \Big(\sum_i u_i\Big) cc^\top
  = \sum_i u_i a_i a_i^\top - cc^\top ,
\label{SI-eq:lift_6}
\end{equation}
so the upper-left block equals $X + cc^\top$. Multiplying out confirms the
factorisation:
\begin{equation}
L \begin{pmatrix} X & 0 \\ 0 & 1 \end{pmatrix} L^\top
= \begin{pmatrix} X & c \\ 0 & 1 \end{pmatrix}
  \begin{pmatrix} I_3 & 0 \\ c^\top & 1 \end{pmatrix}
= \begin{pmatrix} X + cc^\top & c \\ c^\top & 1 \end{pmatrix}.
\label{SI-eq:lift_7}
\end{equation}

\emph{(ii)} $L$ is upper triangular with unit diagonal, so $\det L = 1$ and
\begin{equation}
\det \hat X = (\det L)^2 \det X \cdot 1 = \det X .
\label{SI-eq:lift_8}
\end{equation}
Since $L$ is invertible, $\hat X$ is congruent to $\operatorname{diag}(X, 1)$.
Congruence preserves positive definiteness, so $\hat X \succ 0$ if and only if
$X \succ 0$.

\emph{(iii)} With $L^{-1} = \begin{pmatrix} I_3 & -c \\ 0 & 1 \end{pmatrix}$,
\begin{equation}
\hat X^{-1} = L^{-\top} \begin{pmatrix} X^{-1} & 0 \\ 0 & 1 \end{pmatrix} L^{-1}
= \begin{pmatrix} I_3 & 0 \\ -c^\top & 1 \end{pmatrix}
  \begin{pmatrix} X^{-1} & -X^{-1}c \\ 0 & 1 \end{pmatrix}
= \begin{pmatrix} X^{-1} & -X^{-1}c \\ -c^\top X^{-1} & 1 + c^\top X^{-1}c \end{pmatrix}.
\label{SI-eq:lift_9}
\end{equation}

\emph{(iv)} $L^{-1}$ acts on homogeneous coordinates as a translation by $-c$:
\begin{equation}
L^{-1} \begin{pmatrix} x \\ 1 \end{pmatrix} = \begin{pmatrix} x - c \\ 1 \end{pmatrix}.
\label{SI-eq:lift_10}
\end{equation}
Hence
\begin{equation}
\begin{pmatrix} x \\ 1 \end{pmatrix}^{\!\top} \hat X^{-1}
\begin{pmatrix} x \\ 1 \end{pmatrix}
= \begin{pmatrix} x - c \\ 1 \end{pmatrix}^{\!\top}
  \begin{pmatrix} X^{-1} & 0 \\ 0 & 1 \end{pmatrix}
  \begin{pmatrix} x - c \\ 1 \end{pmatrix}
= (x - c)^\top X^{-1} (x - c) + 1 .
\label{SI-eq:lift_11}
\end{equation}
Setting $x = a_i$ gives $\hat a_i^\top \hat X^{-1} \hat a_i = 1 + \kappa_i$.
\end{proof}

\begin{remark}
\label{SI-remark:r1}
By (iv), the lifted ellipsoid
$\{y \in \mathbb{R}^4 : y^\top \hat X^{-1} y \le 4\}$, which is centred at the
origin, meets the plane $y_4 = 1$ exactly in
$\{x : (x - c)^\top X^{-1} (x - c) \le 3\} = \mathcal{E}$. The lifting therefore
turns the unknown centre $c$ into part of a single $4 \times 4$ matrix.
\end{remark}

\begin{lemma}[Convex domain]\label{SI-lem:domain}
The set $\mathcal{D} = \{u \in \mathbb{R}^m : \hat X(u) \succ 0\}$ is convex,
where $\hat X(u) = \sum_{i=1}^m u_i\, \hat a_i \hat a_i^\top$ with $\hat a_i$
as in Lemma~\ref{SI-lem:lift}.
\end{lemma}
\begin{proof}
Recall that a set is convex if it contains the line segment between any
two of its points. We therefore fix $u, v \in \mathcal{D}$ and
$\theta \in [0,1]$, and show that the point
$w = \theta u + (1-\theta) v$ on the segment between $u$ and $v$ lies
in $\mathcal{D}$, i.e.\ that $\hat X(w) \succ 0$.

\emph{Step 1: $\hat X(w)$ is a convex combination of $\hat X(u)$ and
$\hat X(v)$.} The map $u \mapsto \hat X(u) = \sum_{i=1}^m u_i\, \hat a_i \hat a_i^\top$
is linear in $u$, so
\begin{equation}
\hat X(w) = \sum_{i=1}^m \big(\theta u_i + (1-\theta) v_i\big)\, \hat a_i \hat a_i^\top
          = \theta\, \hat X(u) + (1-\theta)\, \hat X(v).
\label{SI-eq:domain_1}
\end{equation}

\emph{Step 2: $\hat X(w)$ is positive definite.} Let $y \in \mathbb{R}^4$,
$y \neq 0$. Since $u, v \in \mathcal{D}$, the numbers
\begin{equation}
\alpha = y^\top \hat X(u)\, y \quad\text{and}\quad \beta = y^\top \hat X(v)\, y
\label{SI-eq:domain_2}
\end{equation}
are both positive. By Eq.~\eqref{SI-eq:domain_1},
\begin{equation}
y^\top \hat X(w)\, y = \theta \alpha + (1-\theta) \beta
\;\geq\; \theta \min\{\alpha, \beta\} + (1-\theta) \min\{\alpha, \beta\}
\;=\; \min\{\alpha, \beta\} \;>\; 0,
\label{SI-eq:domain_3}
\end{equation}
where the inequality uses $\theta \geq 0$ and $1 - \theta \geq 0$.
As $y \neq 0$ was arbitrary, $\hat X(w) \succ 0$. Hence $w \in \mathcal{D}$. Since $u$, $v$ and $\theta$ were arbitrary,
$\mathcal{D}$ is convex.
\end{proof}

\begin{lemma}[Concavity and gradient of the log-determinant]\label{SI-lem:grad}
The function $f(u) = \log\det \hat X(u)$ is concave on $\mathcal{D}$, and
\begin{equation}
\frac{\partial f}{\partial u_i} = \hat a_i^\top \hat X(u)^{-1} \hat a_i ,
\qquad
\sum_{i=1}^m u_i\, \frac{\partial f}{\partial u_i} = 4 .
\label{SI-eq:grad_1}
\end{equation}
If moreover $\mathbf{1}^\top u = 1$, then
$\partial f / \partial u_i = 1 + \kappa_i$ by Lemma~\ref{SI-lem:lift}\,(iv).
\end{lemma}

\begin{proof}
For proving concavity, the idea is to look at $f$ along a straight line $u + tv$ in $\mathcal{D}$ ($u, v \in \mathcal{D}$).
Because $\hat X$ is linear in $u$, we have
$\hat X(u + tv) = Y + tZ$ with $Y = \hat X(u) \succ 0$ and $Z = \hat X(v)$,
so it suffices to study $g(t) = \log\det(Y + tZ)$.

\emph{Step 1: $g$ is a sum of logarithms.} Write
$Y + tZ = Y^{1/2}(I + tW)Y^{1/2}$ with the symmetric matrix
$W = Y^{-1/2} Z Y^{-1/2}$, whose eigenvalues we call $\mu_1,\dots,\mu_4$.
Since the determinant of a product is the product of determinants, and the
determinant of $I + tW$ is the product of its eigenvalues $1 + t\mu_k$,
\begin{equation}
g(t) = \log\det Y + \sum_{k=1}^{4} \log(1 + t\mu_k).
\label{SI-eq:grad_2}
\end{equation}

\emph{Step 2: concavity.} Each term $\log(1 + t\mu_k)$ is concave in $t$, since
its second derivative $-\mu_k^2/(1 + t\mu_k)^2$ is never positive. A sum of
concave functions is concave, so $g$ is concave. As this holds along every
line, $f$ is concave on the convex set $\mathcal{D}$ (Lemma~\ref{SI-lem:domain}).

\emph{Step 3: the gradient.} Differentiating at $t = 0$,
\begin{equation}
g'(0) = \sum_{k=1}^{4} \mu_k = \operatorname{tr} W
      = \operatorname{tr}(Y^{-1} Z),
\label{SI-eq:grad_3}
\end{equation}
using that the trace is the sum of the eigenvalues and is unchanged by
cyclic permutation. For $v = e_i$ (the $i$-th unit vector),
$Z = \hat a_i \hat a_i^\top$, so
\begin{equation}
\frac{\partial f}{\partial u_i}
= \operatorname{tr}\bigl(\hat X^{-1} \hat a_i \hat a_i^\top\bigr)
= \hat a_i^\top \hat X^{-1} \hat a_i .
\label{SI-eq:grad_4}
\end{equation}

\emph{Step 4: the weighted sum.} Summing with weights $u_i$ and using
$\sum_i u_i \hat a_i \hat a_i^\top = \hat X$,
\begin{equation}
\sum_{i=1}^m u_i\, \hat a_i^\top \hat X^{-1} \hat a_i
= \operatorname{tr}\bigl(\hat X^{-1} \hat X\bigr) = \operatorname{tr} I_4 = 4 .
\label{SI-eq:grad_5}
\end{equation}

\end{proof}

\begin{remark}
For weights with $\sum_i u_i = 1$, Eq.~\eqref{SI-eq:grad_5} and $\partial f/\partial u_i = 1 + \kappa_i$
give
\begin{equation}
\sum_{i=1}^m u_i \kappa_i = 3 :
\label{SI-eq:grad_6}
\end{equation}
the weighted average of the squared Mahalanobis distances $\kappa_i$ is always
exactly 3. So if no point has $\kappa_i > 3$, every point with $u_i > 0$ must
have $\kappa_i = 3$, i.e.\ lie on the surface of the ellipsoid. This anticipates
the Kiefer--Wolfowitz optimality conditions.
\end{remark}

\begin{lemma}[Existence of optimal weights]\label{SI-lem:exist}
The function $f(u) = \log\det\hat X(u)$ attains its maximum over
$\Delta \cap \mathcal{D}$.
\end{lemma}

\begin{proof}
A continuous function always attains its maximum on a compact (closed and
bounded) set. The set $\Delta \cap \mathcal{D}$ is bounded but not closed:
near its edge $\det\hat X(u) \to 0$ and $f(u) \to -\infty$. We therefore cut
away this edge, keeping only weights at least as good as a fixed starting
point, and show that what remains is compact.

\emph{Step 1: a starting point.}
Take uniform weights $u^0 = \tfrac1m \mathbf{1} \in \Delta$. For any nonzero
$y \in \mathbb{R}^3$,
\begin{equation}
y^\top X(u^0)\, y = \tfrac1m \sum_{i=1}^m \big(y^\top (a_i - c)\big)^2 .
\label{SI-eq:exist_1}
\end{equation}
This is a sum of squares, so it can only be zero if every term is zero, i.e.\
if all points $a_i$ lie in the plane $\{x : y^\top (x - c) = 0\}$. The points
are not coplanar, so $X(u^0) \succ 0$, and by Lemma~\ref{SI-lem:lift}\,(ii)
$u^0 \in \mathcal{D}$.

\emph{Step 2: a compact set that contains the maximum.}
Let
\begin{equation}
S = \{u \in \Delta : \det\hat X(u) \ge \det\hat X(u^0)\}
\label{SI-eq:exist_2}
\end{equation}
be the weights that are at least as good as $u^0$. The simplex $\Delta$ is
compact, and $\det\hat X(u)$ is a polynomial in $u$, hence continuous, so $S$
is a closed subset of $\Delta$ and therefore compact. On $S$ the determinant
is positive; since $\hat X(u) = \sum_i u_i \hat a_i \hat a_i^\top$ is positive
semidefinite for $u \ge 0$, this means $\hat X(u) \succ 0$, so
$S \subseteq \Delta \cap \mathcal{D}$.

\emph{Step 3: conclusion.}
$f$ is continuous on the compact set $S$, so it attains a maximum there.
Every point of $\Delta \cap \mathcal{D}$ outside $S$ is worse than $u^0$,
$f(u) < f(u^0)$, so this is also the maximum over all of
$\Delta \cap \mathcal{D}$.
\end{proof}

\begin{proposition}[Lagrangian dual]\label{SI-prop:dual}
Consider the lifted primal problem over symmetric $4 \times 4$ matrices
\begin{equation}\label{SI-eq:mvee_primal}
\min_{H \succ 0} \; -\log\det H
\quad \text{s.t.} \quad
\hat a_i^\top H \hat a_i \le 4, \quad i = 1,\dots,m,
\end{equation}
which seeks the smallest origin-centred ellipsoid
$\{y \in \mathbb{R}^4 : y^\top H y \le 4\}$ containing all lifted points.
Its Lagrangian dual is Eq.~\eqref{SI-eq:mvee_dual}, the two problems have the
same optimal value, and the optimal primal solution is
$H^\star = \hat X(u^\star)^{-1}$, where $u^\star$ maximizes
Eq.~\eqref{SI-eq:mvee_dual}.
\end{proposition}

\begin{proof}
The idea is to turn the constrained primal into an unconstrained problem by
adding each constraint, multiplied by a non-negative weight, to the
objective. Minimizing over $H$ then leaves a function of the weights alone:
this is the dual problem, and its weights are exactly the $u_i$ of
Eq.~\eqref{SI-eq:mvee_dual}.

\emph{Step 1: Lagrangian.}
Attach a multiplier $w_i \ge 0$ to each constraint. Using
$\hat a_i^\top H \hat a_i = \operatorname{tr}(H \hat a_i \hat a_i^\top)$,
\begin{equation}
\mathcal{L}(H, w)
= -\log\det H + \sum_{i=1}^m w_i \big(\hat a_i^\top H \hat a_i - 4\big)
= -\log\det H + \operatorname{tr}\!\big(H \hat X(w)\big) - 4\, \mathbf{1}^\top w ,
\label{SI-eq:dual_1}
\end{equation}
with $\hat X(w) = \sum_i w_i \hat a_i \hat a_i^\top$. For a feasible $H$ every
bracket is $\le 0$, so
\begin{equation}
\mathcal{L}(H, w) \le -\log\det H .
\label{SI-eq:dual_weak}
\end{equation}

\emph{Step 2: minimize over $H$.}
The dual function is $g(w) = \min_{H \succ 0} \mathcal{L}(H, w)$. If
$\hat X(w)$ is singular, with $\hat X(w) y = 0$ for some $y \neq 0$, then
$H = I + s\, yy^\top$ leaves the trace term unchanged while
$-\log\det H \to -\infty$ as $s \to \infty$, so $g(w) = -\infty$: such $w$
are useless. If $\hat X(w) \succ 0$, $\mathcal{L}$ is convex in $H$
($-\log\det$ is convex by Lemma~\ref{SI-lem:grad}, and the trace term is linear),
so its minimum is where the gradient vanishes:
\begin{equation}
-H^{-1} + \hat X(w) = 0
\quad\Longrightarrow\quad
H = \hat X(w)^{-1} .
\label{SI-eq:dual_2}
\end{equation}
Substituting $H = \hat X(w)^{-1}$ into Eq.~\eqref{SI-eq:dual_1}, with $\operatorname{tr}(\hat X(w)^{-1}\hat X(w)) = 4$,
\begin{equation}
g(w) = \log\det \hat X(w) + 4 - 4\, \mathbf{1}^\top w .
\label{SI-eq:dual_3}
\end{equation}

\emph{Step 3: separate size and shape.}
Write $w = t u$, where $t = \mathbf{1}^\top w > 0$ is the total weight and
$u \in \Delta$ its distribution. Since $\hat X(tu) = t\, \hat X(u)$ and
$\det(t \hat X) = t^4 \det \hat X$,
\begin{equation}
g(tu) = \log\det \hat X(u) + \big(4\log t + 4 - 4t\big) .
\label{SI-eq:dual_4}
\end{equation}
The bracket depends only on $t$ and is largest at $t = 1$
(its derivative $4/t - 4$ vanishes there), where it equals $0$. So the best
total weight is $1$, and the dual problem $\max_{w \ge 0} g(w)$ becomes
\begin{equation}
\max_{u \in \Delta} \; \log\det \hat X(u),
\label{SI-eq:dual_5}
\end{equation}
which is Eq.~\eqref{SI-eq:mvee_dual}.

\emph{Step 4: the optimal values agree.}
By Lemma~\ref{SI-lem:exist} the dual has a maximizer $u^\star$; set
$H^\star = \hat X(u^\star)^{-1}$. $H^\star$ is feasible: at a maximizer on
the simplex, no partial derivative $\partial f/\partial u_i$ can exceed the
weighted average $\sum_j u^\star_j\, \partial f/\partial u_j = 4$
(Lemma~\ref{SI-lem:grad}), since otherwise moving a little weight to point $i$
would increase $f$; and $\partial f/\partial u_i = \hat a_i^\top H^\star \hat a_i$.
Its objective value is $-\log\det H^\star = \log\det\hat X(u^\star)$, the
dual optimum. On the other hand, for any feasible $H$ and any $w \ge 0$,
the definition of $g$ and Eq.~\eqref{SI-eq:dual_weak} give $g(w) \le \mathcal{L}(H, w) \le -\log\det H$: no feasible $H$
is better than the dual optimum. Hence $H^\star$ is optimal, and both
problems have the same optimal value.

\end{proof}

\begin{remark}
With equal optimal values, the inequality of
Eq.~\eqref{SI-eq:dual_weak} holds with equality at $(H^\star, u^\star)$, so every term $u_i^\star(\hat a_i^\top H^\star \hat a_i - 4)$ vanishes
(complementary slackness): every point with $u_i^\star > 0$ lies on the
surface of the lifted ellipsoid. By Lemma~\ref{SI-lem:lift}\,(iv) this is
$\kappa_i = 3$, which is Eq.~\eqref{SI-eq:kw_condition2}. By
Remark~\ref{SI-remark:r1}, slicing the optimal lifted ellipsoid
$\{y : y^\top H^\star y \le 4\}$ at $y_4 = 1$ recovers $\mathcal{E}$.
\end{remark}

\begin{theorem}[Volume bound]\label{SI-thm:bound}
Let $u \in \Delta$ with $X(u) \succ 0$, and let $\mathcal{E}(Q,z)$ be any ellipsoid
containing all points $a_1,\dots,a_m$. Then
\begin{equation}
\operatorname{vol} \mathcal{E}(Q,z) \;\ge\; \tfrac{4\pi}{3}\,\det\!\big(3X(u)\big)^{1/2}.
\label{SI-eq:bound_1}
\end{equation}
\end{theorem}

\begin{proof}
Write $c = c(u)$ and $X = X(u)$.

\emph{Step 1: average the containment constraints.}
Since every $a_i$ lies in $\mathcal{E}(Q,z)$, we have $(a_i - z)^\top Q (a_i - z) \le 1$
for all $i$. Multiplying by $u_i \ge 0$ and summing, with $\sum_i u_i = 1$,
\begin{equation}
\sum_{i=1}^m u_i\, (a_i - z)^\top Q (a_i - z) \le 1 .
\label{SI-eq:bound_2}
\end{equation}
Split $a_i - z = (a_i - c) + (c - z)$ and expand:
\begin{equation}
\sum_i u_i (a_i - c)^\top Q (a_i - c)
\;+\; 2\,(c - z)^\top Q \sum_i u_i (a_i - c)
\;+\; (c - z)^\top Q (c - z) \;\le\; 1 .
\label{SI-eq:bound_3}
\end{equation}
The middle term vanishes because $\sum_i u_i (a_i - c) = c - c = 0$, and the
last term is nonnegative because $Q \succ 0$. For the first term of Eq.~\eqref{SI-eq:bound_3},
$(a_i - c)^\top Q (a_i - c) = \operatorname{tr}\!\big(Q (a_i - c)(a_i - c)^\top\big)$,
so by linearity of the trace it equals $\operatorname{tr}(QX)$. Hence
\begin{equation}
\operatorname{tr}(QX) \le 1 .
\label{SI-eq:bound_4}
\end{equation}

\emph{Step 2: AM--GM on the eigenvalues.}
Let $W = X^{1/2} Q X^{1/2}$. It is positive definite, with eigenvalues
$\lambda_1, \lambda_2, \lambda_3 > 0$, and
\begin{equation}
\operatorname{tr} W = \operatorname{tr}(QX), \qquad \det W = \det Q \det X .
\label{SI-eq:bound_5}
\end{equation}
By the inequality of arithmetic and geometric means,
\begin{equation}
(\det Q \det X)^{1/3} = (\lambda_1 \lambda_2 \lambda_3)^{1/3}
\le \tfrac13 (\lambda_1 + \lambda_2 + \lambda_3)
= \tfrac13 \operatorname{tr}(QX) \le \tfrac13 .
\label{SI-eq:bound_6}
\end{equation}
Cubing gives $\det Q \det X \le \tfrac{1}{27}$, i.e.
\begin{equation}
\det Q \le \frac{1}{27 \det X} = \frac{1}{\det(3X)} .
\label{SI-eq:bound_7}
\end{equation}

\emph{Step 3: convert to volume.}
By Lemma~\ref{SI-lem:vol},
\begin{equation}
\operatorname{vol} \mathcal{E}(Q,z) = \tfrac{4\pi}{3}\det(Q)^{-1/2}
\ge \tfrac{4\pi}{3}\det(3X)^{1/2}.
\label{SI-eq:bound_8}
\end{equation}
\end{proof}

By Lemma~\ref{SI-lem:lift}\,(ii), $\det(3X) = 27\det X = 27\det\hat X$, so the
bound equals
\begin{equation}
\tfrac{4\pi}{3}\, 27^{1/2} \exp\!\big(\tfrac12 f(u)\big),
\qquad f(u) = \log\det\hat X(u).
\label{SI-eq:bound_9}
\end{equation} Every choice of weights therefore yields a lower
bound on the volume of every enclosing ellipsoid, and maximising the dual
objective in Eq.~\eqref{SI-eq:mvee_dual} makes this bound as tight as possible.

\begin{theorem}[Kiefer--Wolfowitz]\label{SI-thm:kw}
Let $u^\star \in \Delta \cap \mathcal{D}$, and let $\kappa_i$ be computed from
$c(u^\star)$ and $X(u^\star)$. Then $u^\star$ maximises
$f(u) = \log\det\hat X(u)$ over $\Delta \cap \mathcal{D}$ if and only if
\begin{equation}
\kappa_i \le 3 \;\; \text{for all } i
\qquad\text{and}\qquad
\kappa_i = 3 \;\; \text{for all } i \text{ with } u_i^\star > 0,
\label{SI-eq:kw_1}
\end{equation}
i.e.\ Eqs.~\eqref{SI-eq:kw_condition1} and~\eqref{SI-eq:kw_condition2} hold.
\end{theorem}

\begin{proof}
By Lemma~\ref{SI-lem:grad}, $\partial f / \partial u_i = 1 + \kappa_i$, so for any
direction $d \in \mathbb{R}^m$ the directional derivative of $f$ at $u^\star$ is
\begin{equation}
D_d f(u^\star) = \sum_{i=1}^m d_i\, (1 + \kappa_i).
\label{SI-eq:kw_2}
\end{equation}
Lemma~\ref{SI-lem:grad} also gives $\sum_i u_i^\star (1 + \kappa_i) = 4$.

\emph{Sufficiency ($\Leftarrow$).}
Assume both conditions hold and let $u \in \Delta \cap \mathcal{D}$. The set
$\Delta \cap \mathcal{D}$ is convex (Lemma~\ref{SI-lem:domain}) and $f$ is concave
(Lemma~\ref{SI-lem:grad}), so $f$ lies below its tangent plane:
\begin{equation}
f(u) \le f(u^\star) + \sum_i (u_i - u_i^\star)(1 + \kappa_i).
\label{SI-eq:kw_3}
\end{equation}
Using $1 + \kappa_i \le 4$ and $u_i \ge 0$,
\begin{equation}
\sum_i (u_i - u_i^\star)(1 + \kappa_i)
= \sum_i u_i (1 + \kappa_i) - 4 \le 4 \sum_i u_i - 4 = 0 .
\label{SI-eq:kw_4}
\end{equation}
Hence $f(u) \le f(u^\star)$, so $u^\star$ is optimal.

\emph{Necessity ($\Rightarrow$).}
Assume $u^\star$ is optimal. If $f$ increased along a direction that keeps
$u$ in $\Delta \cap \mathcal{D}$ for small steps, $u^\star$ could not be
optimal; so the directional derivative along every such direction is
$\le 0$. ($\mathcal{D}$ is open, because positive definiteness survives small
perturbations, so it never blocks a small step.)

\begin{itemize}
\item \emph{All points: $\kappa_j \le 3$.}
  For any $j$, the direction $d = e_j - u^\star$ moves weight towards point~$j$;
  $u^\star + t d = (1-t) u^\star + t e_j \in \Delta$ for $t \in [0,1]$. Then
  \begin{equation}
  D_d f(u^\star) = (1 + \kappa_j) - \sum_i u_i^\star (1 + \kappa_i)
  = \kappa_j - 3 \le 0 .
\label{SI-eq:kw_5}
\end{equation}
\item \emph{Support points: $\kappa_j = 3$.}
  Let $u_j^\star > 0$. Note $u_j^\star < 1$, since $u^\star = e_j$ would make
  $\hat X = \hat a_j \hat a_j^\top$ of rank one, contradicting
  $u^\star \in \mathcal{D}$. The direction $d = u^\star - e_j$ moves weight
  away from point~$j$; $u^\star + t d$ stays in $\Delta$ for
  $0 \le t \le u_j^\star / (1 - u_j^\star)$. Then
  \begin{equation}
  D_d f(u^\star) = 4 - (1 + \kappa_j) = 3 - \kappa_j \le 0 ,
\label{SI-eq:kw_6}
\end{equation}
  so $\kappa_j \ge 3$. Combined with the previous item, $\kappa_j = 3$.
  \qedhere
\end{itemize}
\end{proof}

\begin{corollary}[Optimal ellipsoid]\label{SI-cor:mvee}
Let $u^\star$ be optimal (it exists by Lemma~\ref{SI-lem:exist}), with
$c = c(u^\star)$ and $X = X(u^\star)$. Then
\begin{equation}
\mathcal{E} = \{x : (x-c)^\top (3X)^{-1}(x-c) \le 1\}
\label{SI-eq:mvee_1}
\end{equation}
is the unique minimum-volume ellipsoid enclosing all points.
\end{corollary}

\begin{proof}
\emph{Optimality.}
A point $x$ lies in $\mathcal{E}$ exactly when $(x - c)^\top X^{-1}(x - c) \le 3$.
By Theorem~\ref{SI-thm:kw}, $\kappa_i \le 3$ for every $i$, so $\mathcal{E}$
contains all points. By Lemma~\ref{SI-lem:vol} with $Q = (3X)^{-1}$,
its volume is $\tfrac{4\pi}{3}\det(3X)^{1/2}$, which equals the lower bound of
Theorem~\ref{SI-thm:bound} at $u = u^\star$. No enclosing ellipsoid can be
smaller.

\emph{Uniqueness.}
Let $\mathcal{E}(Q,z)$ be any enclosing ellipsoid with the same volume. Then every
inequality in the proof of Theorem~\ref{SI-thm:bound}, Eqs.~\eqref{SI-eq:bound_2}--\eqref{SI-eq:bound_7} (with $u = u^\star$), holds
with equality. Equality in Eq.~\eqref{SI-eq:bound_3} requires $(c - z)^\top Q (c - z) = 0$, so
$z = c$. Equality in the AM--GM inequality, Eq.~\eqref{SI-eq:bound_6}, requires
$\lambda_1 = \lambda_2 = \lambda_3$, and with $\operatorname{tr} W = 1$ this
gives $W = X^{1/2} Q X^{1/2} = \tfrac13 I$, i.e.\ $Q = (3X)^{-1}$. Hence
$\mathcal{E}(Q,z) = \mathcal{E}$.
\end{proof}

\paragraph{Number of support points.}
The optimal $\hat X^\star$ is unique, since $\log\det$ is strictly concave. By
Eq.~\eqref{SI-eq:kw_condition2} it is a convex combination of the matrices
$\hat a_i\hat a_i^\top$ with $\kappa_i = 3$. These lie in the 10-dimensional
space of symmetric $4\times 4$ matrices and satisfy two independent linear
constraints: unit $(4,4)$ entry and
$\operatorname{tr}(\hat X^{\star -1}\hat a_i\hat a_i^\top) = 4$. They therefore
lie in an 8-dimensional affine subspace, and by Carath\'eodory's theorem at
most nine of them are needed~\cite{john1948}. Conversely,
$\operatorname{rank}\hat X^\star = 4$ requires at least four support points.

\subsection{Computing the MVEE: interior-point method and central path}
\label{SI-app:mvee:ipm}

The dual problem of Sec.~\ref{SI-sec:dual} is solved with a primal--dual
interior-point method. Its Hessian has rank at most ten
(Lemma~\ref{SI-lem:hess}), so each Newton step costs $\mathcal{O}(m)$
(Proposition~\ref{SI-prop:newton}); standardising the points first does not
change the weights (Lemma~\ref{SI-lem:affine}). Instead of the exact optimum,
the method returns the point of the central path at $\mu_\varepsilon$
(Proposition~\ref{SI-prop:central}), which is within $\varepsilon$ of optimal
(Corollaries~\ref{SI-cor:gap} and~\ref{SI-cor:approx}) and, unlike the exact
optimum, a smooth function of the points (Proposition~\ref{SI-prop:smooth}).
The complete method is Algorithm~\ref{SI-algo:mvee}.

In the following proofs, $A \in \mathbb{R}^{m\times 4}$ denotes the matrix with rows
$\hat a_i^\top$, and $P_i = \hat a_i \hat a_i^\top$.

\begin{lemma}[Hessian]\label{SI-lem:hess}
On $\mathcal{D}$, the Hessian of $f(u) = \log\det\hat X(u)$ is
\begin{equation}
\frac{\partial^2 f}{\partial u_i\,\partial u_j}
= -\big(\hat a_i^\top \hat X^{-1} \hat a_j\big)^2 ,
\qquad\text{i.e.}\qquad
\nabla^2 f = -\,G \circ G, \quad G = A \hat X^{-1} A^\top ,
\label{SI-eq:hess_1}
\end{equation}
where $\circ$ is the elementwise product. Moreover $\nabla^2 f = -VV^\top$
for a matrix $V \in \mathbb{R}^{m \times 10}$, so $\nabla^2 f$ is negative
semidefinite with rank at most $10$.
\end{lemma}

\begin{proof}
\emph{Second derivatives.}
By Lemma~\ref{SI-lem:grad}, $\partial_i f = \operatorname{tr}(\hat X^{-1} P_i)$.
Differentiating $\hat X^{-1}\hat X = I$ gives
$\partial_j \hat X^{-1} = -\hat X^{-1} P_j \hat X^{-1}$, so
\begin{equation}
\partial_j \partial_i f
= -\operatorname{tr}\!\big(\hat X^{-1} P_j \hat X^{-1} P_i\big)
= -\big(\hat a_j^\top \hat X^{-1} \hat a_i\big)\big(\hat a_i^\top \hat X^{-1} \hat a_j\big)
= -\big(\hat a_i^\top \hat X^{-1} \hat a_j\big)^2 ,
\label{SI-eq:hess_2}
\end{equation}
where the middle step uses
$\operatorname{tr}(\hat X^{-1}\hat a_j \hat a_j^\top \hat X^{-1}\hat a_i \hat a_i^\top)
= (\hat a_i^\top \hat X^{-1}\hat a_j)(\hat a_j^\top \hat X^{-1}\hat a_i)$
and the symmetry of $\hat X^{-1}$.

\emph{Rank.}
Let $b_i = \hat X^{-1/2}\hat a_i \in \mathbb{R}^4$, so that
$G_{ij} = b_i^\top b_j$. Symmetric $4 \times 4$ matrices form a
$10$-dimensional space; let $\operatorname{svec}(S) \in \mathbb{R}^{10}$ list
the diagonal entries of $S$ and $\sqrt2$ times its upper off-diagonal entries,
so that $\operatorname{svec}(S)^\top \operatorname{svec}(T) = \operatorname{tr}(ST)$.
With $v_i = \operatorname{svec}(b_i b_i^\top)$,
\begin{equation}
G_{ij}^2 = (b_i^\top b_j)^2
= \operatorname{tr}\!\big(b_i b_i^\top\, b_j b_j^\top\big)
= v_i^\top v_j .
\label{SI-eq:hess_3}
\end{equation}
Hence $G \circ G = VV^\top$, where $V$ has rows $v_i^\top$. A product
$VV^\top$ with $V \in \mathbb{R}^{m\times 10}$ is positive semidefinite with
rank at most $10$.
\end{proof}

\begin{proposition}[Low-rank Newton step]\label{SI-prop:newton}
Let $\Lambda = \operatorname{diag}(\lambda_1,\dots,\lambda_m)$ with
$\lambda_i > 0$, and $N = \Lambda + VV^\top$. For any $g \in \mathbb{R}^m$,
the Newton step
\begin{equation}
\Delta u = N^{-1}(g - \nu \mathbf{1}),
\qquad
\nu = \frac{\mathbf{1}^\top N^{-1} g}{\mathbf{1}^\top N^{-1}\mathbf{1}},
\label{SI-eq:newton_1}
\end{equation}
which maximises the quadratic model
$g^\top \Delta u - \tfrac12 \Delta u^\top N \Delta u$ subject to
$\mathbf{1}^\top \Delta u = 0$, can be computed in $\mathcal{O}(m)$ operations
by solving one $10\times 10$ linear system.
\end{proposition}

\begin{proof}
\emph{The step.}
Stationarity of
$g^\top \Delta u - \tfrac12 \Delta u^\top N \Delta u - \nu\, \mathbf{1}^\top \Delta u$
gives $N\Delta u = g - \nu \mathbf{1}$, and $\mathbf{1}^\top \Delta u = 0$
fixes $\nu$ as stated. $N \succ 0$, so both are well defined.

\emph{Sherman--Morrison--Woodbury.}
\begin{equation}
N^{-1} = \Lambda^{-1}
- \Lambda^{-1} V \big(I_{10} + V^\top \Lambda^{-1} V\big)^{-1} V^\top \Lambda^{-1}.
\label{SI-eq:newton_2}
\end{equation}
Applying $N^{-1}$ to the two vectors $g$ and $\mathbf{1}$ therefore requires
forming the $10\times10$ matrix $I_{10} + V^\top \Lambda^{-1} V$
($\mathcal{O}(100\,m)$ operations), factorising it once ($\mathcal{O}(1)$), and
multiplications by $V$, $V^\top$ and the diagonal $\Lambda^{-1}$
($\mathcal{O}(m)$ each). The scalar $\nu$ then costs $\mathcal{O}(m)$.
\end{proof}

\begin{remark}
In the barrier problem of Proposition~\ref{SI-prop:central}, the Hessian is
$\nabla^2 f - \mu\,\operatorname{diag}(u_i^{-2}) = -(\Lambda + VV^\top)$ with
$\Lambda = \mu\,\operatorname{diag}(u_i^{-2})$. In the primal--dual method,
eliminating the dual slacks $s$ gives the same structure with
$\Lambda = \operatorname{diag}(s_i/u_i)$; on the central path $s_i = \mu/u_i$
and the two coincide. The equality constraint adds only the scalar $\nu$.
\end{remark}

\begin{lemma}[Affine invariance]\label{SI-lem:affine}
Let $a_i' = B a_i + t$ with $B \in \mathbb{R}^{3\times3}$ invertible and
$t \in \mathbb{R}^3$. For every $u \in \Delta$:
\begin{equation}
c' = Bc + t, \qquad X' = B X B^\top, \qquad \kappa_i' = \kappa_i, \qquad
f'(u) = f(u) + 2\log\lvert\det B\rvert .
\label{SI-eq:affine_1}
\end{equation}
Hence the optimal weights, the central path, and the weights at every
Newton iterate are unchanged, and the ellipsoid transforms as
$\mathcal{E}' = B\mathcal{E} + t$.
\end{lemma}

\begin{proof}
$c' = \sum_i u_i (Ba_i + t) = Bc + t$, so $a_i' - c' = B(a_i - c)$ and
$X' = \sum_i u_i B(a_i - c)(a_i - c)^\top B^\top = BXB^\top$. Then
\begin{equation}
\kappa_i' = (a_i - c)^\top B^\top (B X B^\top)^{-1} B (a_i - c)
= (a_i - c)^\top X^{-1} (a_i - c) = \kappa_i .
\label{SI-eq:affine_2}
\end{equation}
By Lemma~\ref{SI-lem:lift}\,(ii),
$f'(u) = \log\det(BXB^\top) = \log\det X + 2\log\lvert\det B\rvert$.
Since $f'$ and $f$ differ by a constant, they have the same gradient, Hessian
and maximisers, with or without the barrier term $\mu\sum_i\log u_i$.
Finally, $x \in \mathcal{E}$ iff $(x - c)^\top X^{-1}(x - c) \le 3$ iff
$(Bx + t - c')^\top X'^{-1}(Bx + t - c') \le 3$.
\end{proof}

\begin{remark}
\label{SI-rem:standardise}
Standardisation uses $t = -B\bar a$ and $B = S^{-1/2}$, with $\bar a$ and $S$
the ordinary mean and covariance of the points. Then $X(u^0) = I_3$ at the
uniform starting weights, so all matrices start perfectly conditioned, while
by Lemma~\ref{SI-lem:affine} the weights are exactly those of the original
problem. The ellipsoid is mapped back with $B^{-1}$ and $\bar a$.
\end{remark}

\begin{proposition}[Central path]\label{SI-prop:central}
For each $\mu > 0$, the barrier problem
\begin{equation}
\max_{u}\; \varphi_\mu(u) = \log\det\hat X(u) + \mu \sum_{i=1}^m \log u_i
\quad\text{s.t.}\quad \mathbf{1}^\top u = 1
\label{SI-eq:barrier_problem}
\end{equation}
has a unique maximiser $u(\mu)$, with $u_i(\mu) > 0$ for all $i$. At $u(\mu)$,
\begin{equation}\label{SI-eq:central_kappa}
\kappa_i = 3 + m\mu - \frac{\mu}{u_i},
\qquad\text{equivalently}\qquad
u_i = \frac{\mu}{3 + m\mu - \kappa_i}.
\end{equation}
In particular, for
\begin{equation}
\mu_\varepsilon = \frac{4\varepsilon}{m} ,
\label{SI-eq:mu_eps}
\end{equation}
\begin{equation}
\kappa_i = 3 + 4\varepsilon - \frac{\mu_\varepsilon}{u_i} < 3 + 4\varepsilon
\quad\text{for all } i,
\qquad\text{so}\qquad
\delta\big(u(\mu_\varepsilon)\big) < \varepsilon ,
\label{SI-eq:central_1}
\end{equation}
and any point with $\kappa_i \le 3 - \eta$, $\eta > 0$, carries weight
$u_i \le \mu_\varepsilon/\eta = \mathcal{O}(\mu_\varepsilon)$.
\end{proposition}

\begin{proof}
\emph{Existence.}
$\det\hat X(u)$ is continuous on the compact simplex $\Delta$, so $f$ is
bounded above there, while $\mu\log u_i \to -\infty$ as $u_i \to 0$. Starting
from the uniform weights $u^0$, which lie in $\mathcal{D}$
(Lemma~\ref{SI-lem:exist}), the set
$\{u \in \Delta : u > 0,\ \varphi_\mu(u) \ge \varphi_\mu(u^0)\}$ therefore stays
a positive distance away from the boundary of $\Delta$ and from the set
$\det\hat X = 0$. It is closed and bounded, hence compact, and the continuous
function $\varphi_\mu$ attains its maximum on it.

\emph{Uniqueness.}
$f$ is concave (Lemma~\ref{SI-lem:grad}) and $\mu\sum_i\log u_i$ is strictly
concave, with Hessian $-\mu\operatorname{diag}(u_i^{-2}) \prec 0$. Their sum is
strictly concave on the convex set $\{u > 0\} \cap \mathcal{D} \cap \Delta$,
so it has at most one maximiser.

\emph{Stationarity.}
The maximiser is interior ($u > 0$), so only the equality constraint is
active. With multiplier $\lambda$, Lemma~\ref{SI-lem:grad} gives
\begin{equation}
1 + \kappa_i + \frac{\mu}{u_i} = \lambda \qquad \text{for all } i .
\label{SI-eq:central_2}
\end{equation}
Multiplying by $u_i$, summing, and using $\sum_i u_i(1 + \kappa_i) = 4$ and
$\sum_i u_i = 1$ gives $4 + m\mu = \lambda$. Substituting $\lambda$ into Eq.~\eqref{SI-eq:central_2} yields
Eq.~\eqref{SI-eq:central_kappa}.

\emph{The choice $\mu_\varepsilon$.}
With $m\mu_\varepsilon = 4\varepsilon$ and $u_i > 0$,
$\kappa_i = 3 + 4\varepsilon - \mu_\varepsilon/u_i < 3 + 4\varepsilon$, so
$\max_i \kappa_i - 3 < 4\varepsilon$ and $\delta < \varepsilon$. If
$\kappa_i \le 3 - \eta$, then
$u_i = \mu_\varepsilon/(3 + 4\varepsilon - \kappa_i) \le \mu_\varepsilon/\eta$.
\end{proof}

\begin{corollary}[Duality gap]\label{SI-cor:gap}
For any $u \in \Delta \cap \mathcal{D}$ with $\delta = \delta(u)$, the matrix
$H = \hat X(u)^{-1}/(1 + \delta)$ is feasible for the primal
Eq.~\eqref{SI-eq:mvee_primal}, and
\begin{equation}
f^\star - f(u) \;\le\; 4\log(1 + \delta) \;\le\; 4\delta ,
\label{SI-eq:gap_1}
\end{equation}
where $f^\star$ is the optimal value of Eq.~\eqref{SI-eq:mvee_dual}.
\end{corollary}

\begin{proof}
By Lemma~\ref{SI-lem:lift}\,(iv),
$\hat a_i^\top H \hat a_i = (1 + \kappa_i)/(1 + \delta)$. Since
$\kappa_i \le \max_j \kappa_j = 3 + 4\delta$, this is at most
$(4 + 4\delta)/(1 + \delta) = 4$, so $H$ is feasible. Its objective value is
$-\log\det H = \log\det\hat X(u) + 4\log(1 + \delta) = f(u) + 4\log(1 + \delta)$.
By weak duality (Proposition~\ref{SI-prop:dual}),
$f(u) \le f^\star \le f(u) + 4\log(1 + \delta)$. Finally,
$\log(1 + \delta) \le \delta$.
\end{proof}

\begin{corollary}[Approximate ellipsoid]\label{SI-cor:approx}
Let $u = u(\mu_\varepsilon)$, with $c = c(u)$ and $X = X(u)$. The ellipsoid
\begin{equation}
\mathcal{E}_\varepsilon
= \Big\{x : (x - c)^\top \tfrac{1}{3 + 4\varepsilon} X^{-1} (x - c) \le 1\Big\}
\label{SI-eq:mvee_final}
\end{equation}
contains all points, and
\begin{equation}
\operatorname{vol}\mathcal{E}_\varepsilon
\le \big(1 + \tfrac{4\varepsilon}{3}\big)^{3/2} \operatorname{vol}\mathcal{E},
\label{SI-eq:approx_1}
\end{equation}
where $\mathcal{E}$ is the exact MVEE.
\end{corollary}

\begin{proof}
By Proposition~\ref{SI-prop:central}, $\kappa_i < 3 + 4\varepsilon$ for all $i$,
so every point lies in $\mathcal{E}_\varepsilon$. By Lemma~\ref{SI-lem:vol} with
$Q = X^{-1}/(3 + 4\varepsilon)$,
$\operatorname{vol}\mathcal{E}_\varepsilon = \tfrac{4\pi}{3}\big((3 + 4\varepsilon)^3 \det X\big)^{1/2}$.
Theorem~\ref{SI-thm:bound}, applied to $\mathcal{E}$ with the same weights $u$,
gives $\operatorname{vol}\mathcal{E} \ge \tfrac{4\pi}{3}\big(27 \det X\big)^{1/2}$.
Dividing,
\begin{equation}
\frac{\operatorname{vol}\mathcal{E}_\varepsilon}{\operatorname{vol}\mathcal{E}}
\le \Big(\frac{3 + 4\varepsilon}{3}\Big)^{3/2}.
\label{SI-eq:approx_2}
\end{equation}
\end{proof}

\begin{proposition}[Smoothness]\label{SI-prop:smooth}
For fixed $\mu > 0$, the central-path point $u(\mu)$, and hence $c$, $X$ and
$\mathcal{E}_\varepsilon$, are infinitely differentiable functions of the
points $a_1,\dots,a_m$, and do not depend on the starting weights.
\end{proposition}

\begin{proof}
Independence of the start follows from uniqueness
(Proposition~\ref{SI-prop:central}). For smoothness, write the stationarity
conditions as $F(u, \lambda; a) = 0$, with
\begin{equation}
F(u, \lambda; a) =
\begin{pmatrix}
\nabla_u \varphi_\mu(u; a) - \lambda \mathbf{1} \\
\mathbf{1}^\top u - 1
\end{pmatrix}.
\label{SI-eq:smooth_1}
\end{equation}
Since $\kappa_i$ is a rational function of $u$ and $a$ wherever $X \succ 0$,
$F$ is infinitely differentiable. Its Jacobian with respect to $(u, \lambda)$,
\begin{equation}
J = \begin{pmatrix} \nabla^2 \varphi_\mu & -\mathbf{1} \\ \mathbf{1}^\top & 0 \end{pmatrix},
\label{SI-eq:smooth_2}
\end{equation}
is nonsingular: if $J(w, s) = 0$ then $\mathbf{1}^\top w = 0$ and
$\nabla^2\varphi_\mu\, w = s\mathbf{1}$, so
$w^\top \nabla^2\varphi_\mu\, w = s\, \mathbf{1}^\top w = 0$, which forces
$w = 0$ because $\nabla^2\varphi_\mu \prec 0$ (Lemma~\ref{SI-lem:hess} and the
barrier term), and then $s = 0$. By the implicit function theorem,
$u(\mu)$ is an infinitely differentiable function of $a$, and so are $c$, $X$
and $\mathcal{E}_\varepsilon$.
\end{proof}

\begin{remark}
\label{SI-rem:mu_zero}
At $\mu = 0$ this argument fails. The constraints $u_i \ge 0$ become active,
and the exact optimum changes non-smoothly whenever a point enters or leaves
the support set. Identifying that set from nearly equal $\kappa_i$ values is
ill-conditioned, which is why the exact ellipsoid can jump as the molecules
move. Because $\varphi_\mu$ is smooth and strictly concave, Newton's method
converges quadratically to $u(\mu_\varepsilon)$ once close to it, so the
fixed-$\mu$ point can be computed to machine precision in a few steps.
\end{remark}

\begin{corollary}[Outermost points]\label{SI-cor:outer}
Let $u = u(\mu_\varepsilon)$ and $\mathcal{E}_\varepsilon$ be as in
Corollary~\ref{SI-cor:approx}. For $x \neq c$, define the scaled radius
\begin{equation}
\rho(x) = \sqrt{\frac{(x - c)^\top X^{-1} (x - c)}{3 + 4\varepsilon}},
\label{SI-eq:outer_1}
\end{equation}
so that $x \in \mathcal{E}_\varepsilon$ iff $\rho(x) \le 1$, and the ray from
$c$ through $x$ meets the surface at $c + (x - c)/\rho(x)$. The quantity
$1 - \rho(x)$ is the relative distance of $x$ to the surface along this ray.
Then every point with $u_i \ge 1/m$ satisfies
\begin{equation}
0 < 1 - \rho(a_i) \le \tfrac{2}{3}\,\varepsilon ,
\label{SI-eq:outer_2}
\end{equation}
and at least one such point exists.
\end{corollary}

\begin{proof}
\emph{Existence.} Since $\sum_i u_i = 1$, the largest weight is at least $1/m$.

\emph{Lower bound on $\kappa_i$.}
By Proposition~\ref{SI-prop:central} with $m\mu_\varepsilon = 4\varepsilon$,
\begin{equation}
\kappa_i = 3 + 4\varepsilon - \frac{\mu_\varepsilon}{u_i}
\ge 3 + 4\varepsilon - m\mu_\varepsilon = 3
\qquad\text{whenever } u_i \ge 1/m .
\label{SI-eq:outer_3}
\end{equation}

\emph{Relative distance.}
With $t = 4\varepsilon/3$,
\begin{equation}
\rho(a_i)^2 = \frac{\kappa_i}{3 + 4\varepsilon}
\ge \frac{3}{3 + 4\varepsilon} = \frac{1}{1 + t}.
\label{SI-eq:outer_4}
\end{equation}
The function $s \mapsto (1 + s)^{-1/2}$ is convex, so it lies above its
tangent line at $s = 0$: $(1 + t)^{-1/2} \ge 1 - t/2$. Hence
\begin{equation}
\rho(a_i) \ge 1 - \tfrac{t}{2} = 1 - \tfrac{2}{3}\varepsilon .
\label{SI-eq:outer_5}
\end{equation}
The strict inequality $1 - \rho(a_i) > 0$ follows from
$\kappa_i < 3 + 4\varepsilon$ (Proposition~\ref{SI-prop:central}).
\end{proof}

\begin{remark}
The points with $u_i \ge 1/m$ are those carrying at least the average weight.
In practice these are exactly the support points of the exact MVEE: the
remaining points have weights of order $\mu_\varepsilon = 4\varepsilon/m$
(Proposition~\ref{SI-prop:central}). With $\varepsilon = 10^{-10}$ the support
points therefore lie within a relative distance of about $10^{-10}$ of the
surface, while no point lies outside it.
\end{remark}

\begin{remark}[Why the scale factor is a constant]
\label{SI-rem:scale}
By Proposition~\ref{SI-prop:smooth}, $c$ and $X$ are infinitely differentiable
functions of the points, and so is $X^{-1}$, since matrix inversion is smooth
on positive-definite matrices. Therefore
$Q = X^{-1}/(3 + 4\varepsilon)$ is smooth as well. A natural alternative would
rescale $X$ so that the outermost point lies exactly on the surface, i.e.\
$Q = X^{-1}/\max_i \kappa_i$. That choice fails to be smooth: $\max_i \kappa_i$
has a kink whenever the outermost point changes from one molecule to another,
so the boundary would move non-smoothly in time. The constant $3 + 4\varepsilon$
is a valid bound for every configuration (Proposition~\ref{SI-prop:central}), and
avoids this kink.
\end{remark}

\paragraph{Newton system.}
With $\hat\kappa_i = \hat a_i^\top \hat X(u)^{-1} \hat a_i$, slacks $s \ge 0$
and multiplier $\nu$, the primal--dual method solves
$r_\mathrm{d} = \hat\kappa + s - \nu\mathbf{1} = 0$,
$r_\mathrm{p} = \mathbf{1}^\top u - 1 = 0$ and $u \circ s = \mu\mathbf{1}$.
Linearizing, with $H = G \circ G$ (Lemma~\ref{SI-lem:hess}) and eliminating
$\Delta s$, gives
\begin{equation}
(H + D)\,\Delta u + \Delta\nu\, \mathbf{1} = r_\mathrm{d} + r_\mathrm{c} \oslash u,
\qquad
\mathbf{1}^\top \Delta u = -r_\mathrm{p},
\qquad
\Delta s = (r_\mathrm{c} - s \circ \Delta u) \oslash u,
\label{SI-eq:newton_solve}
\end{equation}
with $D = \operatorname{diag}(s/u)$, solved by Proposition~\ref{SI-prop:newton}.
The predictor uses $r_\mathrm{c} = -u \circ s$; the corrector uses
\begin{equation}
r_\mathrm{c} = \max\{\sigma\mu,\, \mu_\varepsilon\}\,\mathbf{1}
- u \circ s - \Delta u^\mathrm{a} \circ \Delta s^\mathrm{a},
\qquad
\sigma = (\mu^\mathrm{a}/\mu)^3 .
\label{SI-eq:corrector_rhs}
\end{equation}
In the fixed-$\mu$ phase, $s = \mu_\varepsilon/u$ is eliminated, so
$r_\mathrm{d} = \hat\kappa + \mu_\varepsilon u^{-1} - \nu\mathbf{1}$,
$D = \operatorname{diag}(\mu_\varepsilon/u^2)$ and $r_\mathrm{c} = r_\mathrm{p} = 0$.
Step lengths keep $u$ and $s$ positive:
$\alpha_{\max}(x, \Delta x) = \min\{1,\ \min_{i:\Delta x_i < 0} -x_i/\Delta x_i\}$,
and in the fixed-$\mu$ phase
\begin{equation}
\alpha = \min\{1,\ 0.99\,\alpha_{\max}(u, \Delta u)\} .
\label{SI-eq:fixed_mu_step}
\end{equation}

\begin{widealgorithm}[p]
  \caption{Primal--dual interior-point method stopped at a fixed point of the
           central path, for the minimum-volume enclosing ellipsoid in
           $\mathbb{R}^3$}
  \label{SI-algo:mvee}
  \small\begin{algorithmic}[1]
    \Require Points $a_1,\dots,a_m \in \mathbb{R}^3$ ($m \ge 4$, not coplanar),
             tolerance $\varepsilon > 0$
    \Ensure Center $c \in \mathbb{R}^3$, shape matrix $Q \in \mathbb{R}^{3 \times 3}$,
            weights $u$
            \Comment{$\mathcal{E} = \{x : (x-c)^\top Q (x-c) \le 1\}$}

    \Statex \textit{Standardization}
    \State $\bar a \gets \frac{1}{m}\sum_i a_i$;\;
           $V\Gamma V^\top \gets \frac{1}{m}\sum_i (a_i-\bar a)(a_i-\bar a)^\top$;\;
           $W \gets \Gamma^{-1/2}V^\top$
    \State $y_i \gets W(a_i - \bar a)$,\;
           $\hat a_i \gets (y_i^\top, 1)^\top$,\;
           $\hat A \gets [\,\hat a_1 \ \dots \ \hat a_m\,] \in \mathbb{R}^{4\times m}$

    \Statex \textit{Initialization}
    \State $u \gets \mathbf{1}/m$;\; $\mu_\varepsilon \gets 4\varepsilon/m$
           \Comment{Eq.~\eqref{SI-eq:mu_eps}}
    \State $\hat\kappa_i \gets \hat a_i^\top \hat X(u)^{-1} \hat a_i$ for all $i$
           \Comment{$\hat X(u) = \hat A\,\mathrm{diag}(u)\,\hat A^\top$}
    \State $\nu \gets 1.1\max_i \hat\kappa_i$;\; $s \gets \nu\mathbf{1} - \hat\kappa$

    \Statex \textit{Interior-point phase}
    \Loop
      \State $\mu \gets u^\top s/m$
      \If{$\mu \le 1.5\,\mu_\varepsilon$}
        \State \textbf{break}
      \EndIf
      \State $L L^\top \gets \hat X(u)$;\; $p_i \gets L^{-1}\hat a_i$;\;
             $H_{ij} \gets (p_i^\top p_j)^2$
             \Comment{$H = FF^\top$, rank $\le 10$}
      \State $D \gets \mathrm{diag}(s/u)$;\;
             $r_\mathrm{d} \gets \hat\kappa + s - \nu\mathbf{1}$;\;
             $r_\mathrm{p} \gets \mathbf{1}^\top u - 1$
      \State $(\Delta u^\mathrm{a}, \Delta s^\mathrm{a}) \gets$ solve
             Eq.~\eqref{SI-eq:newton_solve} with $r_\mathrm{c} = -u\circ s$
             \Comment{predictor}
      \State $\alpha^\mathrm{a} \gets \min\{\alpha_{\max}(u,\Delta u^\mathrm{a}),
             \alpha_{\max}(s,\Delta s^\mathrm{a})\}$
      \State $\mu^\mathrm{a} \gets (u+\alpha^\mathrm{a}\Delta u^\mathrm{a})^\top
             (s+\alpha^\mathrm{a}\Delta s^\mathrm{a})/m$;\;
             $\sigma \gets (\mu^\mathrm{a}/\mu)^3$
      \State $r_\mathrm{c} \gets \max\{\sigma\mu, \mu_\varepsilon\}\mathbf{1} - u\circ s
             - \Delta u^\mathrm{a}\circ\Delta s^\mathrm{a}$
             \Comment{Eq.~\eqref{SI-eq:corrector_rhs}}
      \State $(\Delta u, \Delta s, \Delta\nu) \gets$ solve
             Eq.~\eqref{SI-eq:newton_solve}
             \Comment{corrector}
      \State $\alpha \gets 0.99\,\min\{\alpha_{\max}(u,\Delta u),
             \alpha_{\max}(s,\Delta s)\}$
      \While{$\hat X(u + \alpha\Delta u)$ is not positive definite}
        \State $\alpha \gets \alpha/2$
      \EndWhile
      \State $u \gets u + \alpha\Delta u$;\; $s \gets s + \alpha\Delta s$;\;
             $\nu \gets \nu + \alpha\Delta\nu$
      \State $\hat\kappa_i \gets \hat a_i^\top \hat X(u)^{-1}\hat a_i$ for all $i$
    \EndLoop

    \Statex \textit{Newton solve at fixed $\mu = \mu_\varepsilon$}
    \State $u \gets u/\mathbf{1}^\top u$;\;
           $\nu \gets \sum_i u_i(\hat\kappa_i + \mu_\varepsilon/u_i)$
    \Loop
      \State $r_\mathrm{d} \gets \hat\kappa + \mu_\varepsilon u^{-1} - \nu\mathbf{1}$
      \If{$\lVert r_\mathrm{d}\rVert_\infty \le 256\,\epsilon_\mathrm{mach}$
          \textbf{or} no progress below $10^{-10}$}
        \State \textbf{break}
      \EndIf
      \State $(\Delta u, \Delta\nu) \gets$ solve Eq.~\eqref{SI-eq:newton_solve}
             with $D = \mathrm{diag}(\mu_\varepsilon/u^2)$, $r_\mathrm{c} = 0$
      \State $\alpha \gets$ Eq.~\eqref{SI-eq:fixed_mu_step};\;
             halve $\alpha$ until $\varphi_{\mu_\varepsilon}(u + \alpha\Delta u) \ge \varphi_{\mu_\varepsilon}(u)$
             \Comment{Eq.~\eqref{SI-eq:barrier_problem}}
      \State $u \gets u + \alpha\Delta u$;\; $\nu \gets \nu + \alpha\Delta\nu$;\;
             $\hat\kappa_i \gets \hat a_i^\top \hat X(u)^{-1}\hat a_i$ for all $i$
    \EndLoop

    \Statex \textit{Ellipsoid}
    \State $c_y \gets \sum_i u_i y_i$;\;
           $X \gets \sum_i u_i (y_i - c_y)(y_i - c_y)^\top$;\;
           $Q_y \gets X^{-1}/(3 + 4\varepsilon)$
           \Comment{Eq.~\eqref{SI-eq:mvee_final}}
    \State $c \gets \bar a + W^{-1}c_y$;\; $Q \gets W^\top Q_y W$
           \Comment{back to original coordinates}
    \State \Return $c, Q, u$
  \end{algorithmic}
\end{widealgorithm}

\clearpage
\subsection{Performance of the MVEE solver}
\label{SI-sec:mvee_performance}

\begin{figure}
    \centering
    \includegraphics[width=1\linewidth]{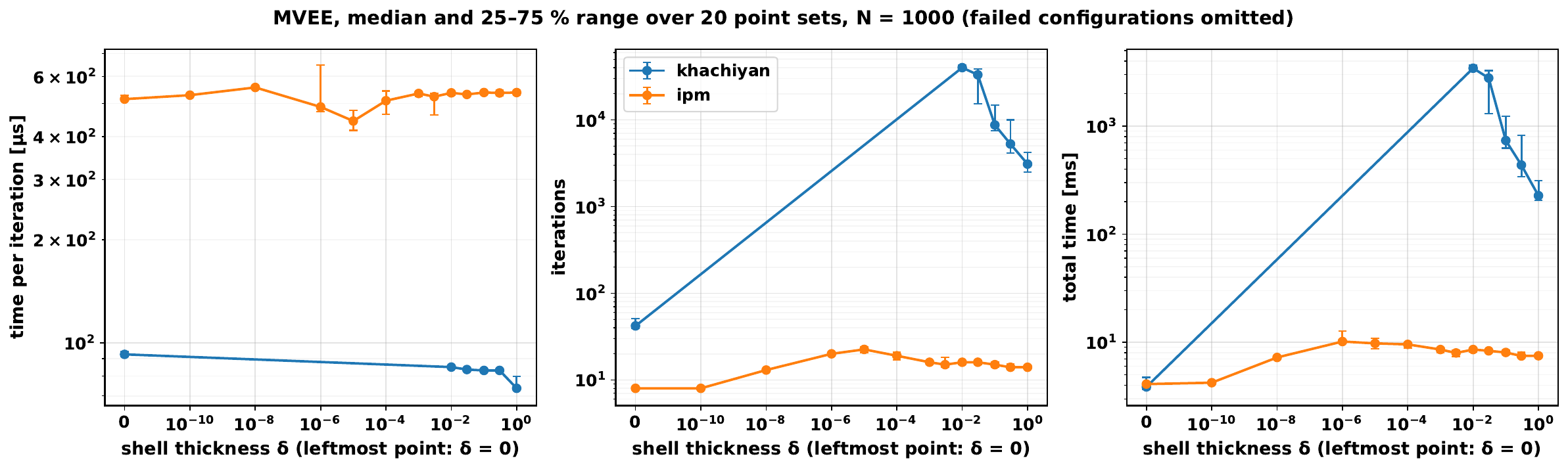}
    \caption{Performance of Khachiyan's first-order algorithm (blue) and the
    primal-dual interior-point method (IPM, orange) for computing the MVEE of
    $N = 1000$ points, as a function of the shell thickness $\delta$. Points are
    sampled within a shell of relative thickness $\delta$ just inside the surface
    of an ellipsoid; the leftmost point, $\delta = 0$, places all points on the
    surface. Markers show the median and error bars the 25--75\,\% range over
    20 random point sets. \textbf{Left:} wall-clock time per iteration.
    \textbf{Centre:} number of iterations to convergence. \textbf{Right:} total
    solve time. Runs that did not converge within the iteration limit are
    omitted: Khachiyan's algorithm failed for 2, 9 and 16 of the 20 point sets at
    $\delta = 0.1$, $0.03$ and $0.01$, and for all of them at
    $10^{-10} \le \delta \le 3 \times 10^{-3}$, so its curve is interrupted in
    that range. An IPM iteration costs about six times as much as a Khachiyan
    iteration, but the IPM converges in 8--23 iterations at every shell
    thickness, compared with up to $4 \times 10^{4}$ for Khachiyan's algorithm,
    and its total time stays below \SI{11}{\milli\second} throughout.}
    \label{SI-fig:mvee_benchmark}
\end{figure}

Figure~\ref{SI-fig:mvee_benchmark} compares the interior-point method of
Sec.~\ref{SI-app:mvee:ipm} with Khachiyan's first-order algorithm (with the
away steps of Todd and Y{\i}ld{\i}r{\i}m) on point sets whose points lie
close to the surface of an ellipsoid, the typical situation for a compact
QM solvation shell.

\subsection{Collision model}
\label{SI-app:collisions}

This section proves the properties of the collisions of main text
Sec.~\ref{sec:vel_exchange}. Collisions act on molecular COMs only
(Lemma~\ref{SI-lem:col_kick}). The multi-body collision uses the gradient of the
signed distance to the boundary (Lemmas~\ref{SI-lem:col_normal}
and~\ref{SI-lem:col_rate}); because the boundary moves rigidly with the
molecules, this gradient satisfies two identities
(Lemma~\ref{SI-lem:col_invariance}) that make the collisions conserve linear and
angular momentum. Both collision rules reverse the approach to the boundary
and conserve the kinetic energy for $\gamma = 0$
(Propositions~\ref{SI-prop:col_pair} and~\ref{SI-prop:col_multi}), and they coincide
when a single molecule shapes the boundary
(Proposition~\ref{SI-prop:col_reduce}).

Throughout, molecule $k$ has mass $M_k$, centre of mass (COM) $\mathbf{R}_k$
and COM velocity $\mathbf{V}_k$. A collision is instantaneous: positions are
unchanged and only velocities jump.

\begin{lemma}[COM velocity changes]\label{SI-lem:col_kick}
Let molecule $k$ consist of atoms $a$ with masses $m_a$, positions
$\mathbf{r}_a$ and velocities $\mathbf{v}_a$. If every atom receives the same
velocity change $\Delta\mathbf{V}_k$, then the internal velocities relative to
the COM are unchanged, and the changes in the molecule's linear momentum,
angular momentum and kinetic energy are
\begin{equation}
\Delta\mathbf{p}_k = M_k \Delta\mathbf{V}_k, \qquad
\Delta\mathbf{l}_k = M_k\, \mathbf{R}_k \times \Delta\mathbf{V}_k, \qquad
\Delta E_k = \tfrac12 M_k \big(\lvert\mathbf{V}_k + \Delta\mathbf{V}_k\rvert^2
             - \lvert\mathbf{V}_k\rvert^2\big).
\label{SI-eq:col_kick_1}
\end{equation}
\end{lemma}

\begin{proof}
Write $\mathbf{r}_a = \mathbf{R}_k + \mathbf{s}_a$ and
$\mathbf{v}_a = \mathbf{V}_k + \mathbf{w}_a$, where by definition of the COM
$\sum_a m_a \mathbf{s}_a = \mathbf{0}$ and $\sum_a m_a \mathbf{w}_a = \mathbf{0}$.
Adding $\Delta\mathbf{V}_k$ to every $\mathbf{v}_a$ changes $\mathbf{V}_k$ by
$\Delta\mathbf{V}_k$ and leaves every $\mathbf{w}_a$ unchanged. Using the two
zero sums to remove the cross terms,
\begin{equation}
\sum_a m_a \mathbf{v}_a = M_k \mathbf{V}_k, \qquad
\sum_a m_a \mathbf{r}_a \times \mathbf{v}_a
  = M_k\, \mathbf{R}_k \times \mathbf{V}_k + \sum_a m_a\, \mathbf{s}_a \times \mathbf{w}_a,
\label{SI-eq:col_kick_2}
\end{equation}
\begin{equation}
\sum_a \tfrac12 m_a \lvert\mathbf{v}_a\rvert^2
  = \tfrac12 M_k \lvert\mathbf{V}_k\rvert^2 + \sum_a \tfrac12 m_a \lvert\mathbf{w}_a\rvert^2 .
\label{SI-eq:col_kick_3}
\end{equation}
The internal terms (rotation and vibration) depend only on $\mathbf{s}_a$ and
$\mathbf{w}_a$, which do not change, so only the COM terms change.
\end{proof}

By Lemma~\ref{SI-lem:col_kick}, conservation of the total atomic momentum,
angular momentum and kinetic energy reduces to conservation of the
corresponding COM quantities, which we consider from now on.

\begin{lemma}[Gradient of the signed distance]\label{SI-lem:col_normal}
Let $\rho(\mathbf{x})$ be the Euclidean signed distance to a smooth closed
surface, positive outside, and let $\pi(\mathbf{x})$ be the closest surface
point, which is unique near the surface. Then
$\nabla\rho(\mathbf{x}) = \hat{\mathbf{n}}(\pi(\mathbf{x}))$, the outward unit
normal at the closest point.
\end{lemma}

\begin{proof}
Write $\mathbf{d}(\mathbf{x}) = \mathbf{x} - \pi(\mathbf{x})
= \rho(\mathbf{x})\, \hat{\mathbf{n}}(\pi(\mathbf{x}))$, since the shortest
segment to a smooth surface is perpendicular to it. Differentiating
$\rho^2 = \lvert\mathbf{d}\rvert^2$,
\begin{equation}
2\rho\, \nabla\rho = 2\,(I - D\pi)^\top \mathbf{d}
= 2\,\mathbf{d} - 2\,(D\pi)^\top \mathbf{d} .
\label{SI-eq:col_normal_1}
\end{equation}
Since $\pi(\mathbf{x})$ stays on the surface, every column of $D\pi$ is
tangent to it and hence orthogonal to $\mathbf{d}$; so
$(D\pi)^\top\mathbf{d} = \mathbf{0}$. Thus
$\rho\,\nabla\rho = \rho\,\hat{\mathbf{n}}$, which gives
$\nabla\rho = \hat{\mathbf{n}}$ for $\rho \neq 0$, and on the surface by
continuity.
\end{proof}

\begin{lemma}[Invariance identities]\label{SI-lem:col_invariance}
Let $\rho_j$ be regarded as a function of the COMs of all molecules it depends
on, and let $\mathbf{g}_k = \partial\rho_j/\partial\mathbf{R}_k$. Then, for
every point $\mathbf{r}_0$,
\begin{equation}
\sum_k \mathbf{g}_k = \mathbf{0},
\qquad
\sum_k (\mathbf{R}_k - \mathbf{r}_0) \times \mathbf{g}_k = \mathbf{0}.
\label{SI-eq:col_invariance_1}
\end{equation}
In particular, both identities hold with $\mathbf{r}_0 = \mathbf{c}$
(Eq.~\eqref{eq:g_invariance}) and with $\mathbf{r}_0 = \mathbf{0}$.
\end{lemma}

\begin{proof}
\emph{Invariance.}
Translating or rotating all COMs moves the fitted ellipsoid in the same way
(Lemma~\ref{SI-lem:affine} with $B$ orthogonal), and Euclidean distances are
unchanged. Hence
$\rho_j(\{\mathbf{R}_k + \mathbf{s}\}) = \rho_j(\{\mathbf{R}_k\})$ and
$\rho_j(\{\mathbf{r}_0 + O(\mathbf{R}_k - \mathbf{r}_0)\}) = \rho_j(\{\mathbf{R}_k\})$
for every vector $\mathbf{s}$ and rotation $O$.

\emph{Translation.}
Take $\mathbf{s} = t\mathbf{e}$ and differentiate at $t = 0$:
$\sum_k \mathbf{g}_k \cdot \mathbf{e} = 0$ for every $\mathbf{e}$, so
$\sum_k \mathbf{g}_k = \mathbf{0}$.

\emph{Rotation.}
A rotation by angle $t$ about the axis $\boldsymbol{\omega}$ moves each COM at
rate $\boldsymbol{\omega} \times (\mathbf{R}_k - \mathbf{r}_0)$ at $t = 0$.
Differentiating, and using the scalar triple product
$\mathbf{g}\cdot(\boldsymbol{\omega}\times\mathbf{b})
= \boldsymbol{\omega}\cdot(\mathbf{b}\times\mathbf{g})$,
\begin{equation}
0 = \sum_k \mathbf{g}_k \cdot \big(\boldsymbol{\omega} \times (\mathbf{R}_k - \mathbf{r}_0)\big)
  = \boldsymbol{\omega} \cdot \sum_k (\mathbf{R}_k - \mathbf{r}_0) \times \mathbf{g}_k
\label{SI-eq:col_invariance_2}
\end{equation}
for every $\boldsymbol{\omega}$. Hence the second identity holds.

\emph{Any reference point.}
Since $\sum_k \mathbf{g}_k = \mathbf{0}$,
$\sum_k (\mathbf{R}_k - \mathbf{r}_0)\times\mathbf{g}_k
= \sum_k \mathbf{R}_k \times \mathbf{g}_k - \mathbf{r}_0 \times \sum_k \mathbf{g}_k$
does not depend on $\mathbf{r}_0$.
\end{proof}

\begin{remark}
The identities hold exactly for the sum over \emph{all} molecules on which
$\rho_j$ depends. Restricting the sum to $\mathcal{C} = \mathcal{S}\cup\{j\}$
drops the non-support QM molecules, whose gradients are of order
$\mu_\varepsilon$ (Proposition~\ref{SI-prop:central}), and the finite-difference
gradients carry a small error. Both effects leave a small residual, which
Proposition~\ref{SI-prop:col_lsq} removes.
\end{remark}

\begin{proposition}[Least-norm correction]\label{SI-prop:col_lsq}
Let $\mathbf{s}_k = \mathbf{R}_k - \mathbf{c}$ and let
\begin{equation}
\mathbf{r}_P = \sum_{k\in\mathcal{C}} \mathbf{g}_k, \qquad
\mathbf{r}_L = \sum_{k\in\mathcal{C}} \mathbf{s}_k \times \mathbf{g}_k
\label{SI-eq:col_lsq_1}
\end{equation}
be the residuals of Eq.~\eqref{eq:g_invariance}. The corrections
$\boldsymbol{\delta}_k$ of the QM rows $k \in \mathcal{S}$ that minimise
$\sum_{k\in\mathcal{S}} \lvert\boldsymbol{\delta}_k\rvert^2$ subject to
Eq.~\eqref{eq:g_invariance} for $\mathbf{g}_k + \boldsymbol{\delta}_k$ have
the rigid-body form
\begin{equation}
\boldsymbol{\delta}_k = \mathbf{a} + \mathbf{b} \times \mathbf{s}_k ,
\label{SI-eq:col_lsq_2}
\end{equation}
where $(\mathbf{a}, \mathbf{b})$ solves the $6\times6$ system
\begin{equation}
\begin{pmatrix} n\, I_3 & -[\bar{\mathbf{s}}]_\times \\
                [\bar{\mathbf{s}}]_\times & I_{\mathcal{S}} \end{pmatrix}
\begin{pmatrix} \mathbf{a} \\ \mathbf{b} \end{pmatrix}
= -\begin{pmatrix} \mathbf{r}_P \\ \mathbf{r}_L \end{pmatrix},
\label{SI-eq:col_lsq_3}
\end{equation}
with $n = \lvert\mathcal{S}\rvert$,
$\bar{\mathbf{s}} = \sum_{k\in\mathcal{S}} \mathbf{s}_k$,
$I_{\mathcal{S}} = \sum_{k\in\mathcal{S}} \big(\lvert\mathbf{s}_k\rvert^2 I_3
- \mathbf{s}_k \mathbf{s}_k^\top\big)$, and $[\mathbf{x}]_\times$ the matrix
with $[\mathbf{x}]_\times \mathbf{y} = \mathbf{x}\times\mathbf{y}$. The system
is nonsingular whenever the support points are not collinear, which always
holds since $\lvert\mathcal{S}\rvert \ge 4$ and the points are not coplanar.
\end{proposition}

\begin{proof}
With multipliers $\boldsymbol{\alpha}, \boldsymbol{\beta} \in \mathbb{R}^3$,
the Lagrangian is
\begin{equation}
\tfrac12 \sum_{k\in\mathcal{S}} \lvert\boldsymbol{\delta}_k\rvert^2
+ \boldsymbol{\alpha}\cdot\Big(\sum_k \boldsymbol{\delta}_k + \mathbf{r}_P\Big)
+ \boldsymbol{\beta}\cdot\Big(\sum_k \mathbf{s}_k\times\boldsymbol{\delta}_k + \mathbf{r}_L\Big).
\label{SI-eq:col_lsq_4}
\end{equation}
Since $\boldsymbol{\beta}\cdot(\mathbf{s}_k\times\boldsymbol{\delta}_k)
= \boldsymbol{\delta}_k\cdot(\boldsymbol{\beta}\times\mathbf{s}_k)$,
stationarity in $\boldsymbol{\delta}_k$ gives
$\boldsymbol{\delta}_k = -\boldsymbol{\alpha} - \boldsymbol{\beta}\times\mathbf{s}_k$,
which has the stated form with $\mathbf{a} = -\boldsymbol{\alpha}$,
$\mathbf{b} = -\boldsymbol{\beta}$.

Substituting this form into the constraints of Eq.~\eqref{SI-eq:col_lsq_4}:
$\sum_k \boldsymbol{\delta}_k = n\mathbf{a} + \mathbf{b}\times\bar{\mathbf{s}}
= n\mathbf{a} - [\bar{\mathbf{s}}]_\times \mathbf{b} = -\mathbf{r}_P$, and,
using $\mathbf{s}\times(\mathbf{b}\times\mathbf{s})
= (\lvert\mathbf{s}\rvert^2 I_3 - \mathbf{s}\mathbf{s}^\top)\mathbf{b}$,
\begin{equation}
\sum_k \mathbf{s}_k \times \boldsymbol{\delta}_k
= \bar{\mathbf{s}}\times\mathbf{a} + I_{\mathcal{S}}\,\mathbf{b}
= -\mathbf{r}_L .
\label{SI-eq:col_lsq_5}
\end{equation}
The matrix of this system equals $CC^\top$, where $C$ maps the corrections
to the six constraint values; it is therefore positive semidefinite, and
singular only if a nonzero rigid motion $\mathbf{a} + \mathbf{b}\times\mathbf{s}_k$
vanishes at every support point, which requires the points to be collinear.
\end{proof}

\begin{remark}[Finite-difference step]\label{SI-rem:col_fd}
For a central difference with step $h$ applied to a function evaluated with
noise $\eta$, the error in the derivative is about
\begin{equation}
\frac{h^2}{6}\,\lvert\rho_j'''\rvert + \frac{\eta}{h}.
\label{SI-eq:col_fd_1}
\end{equation}
If $\rho_j$ changes slope over a length $\ell$, then
$\lvert\rho_j'''\rvert \sim 1/\ell^2$ and the first term is of order
$(h/\ell)^2$; this is why $h$ must be smaller than $\ell$. The second term is
why the fit must be smooth: with round-off noise
$\eta \sim 10^{-14}$\,\AA{} and $h = 10^{-10}$\,\AA{} it is about $10^{-4}$,
whereas a fit stopped at an iterative tolerance would give $\eta/h = \mathcal{O}(1)$.
\end{remark}

\begin{lemma}[Approach rate]\label{SI-lem:col_rate}
If each COM moves as $\dot{\mathbf{R}}_k = \mathbf{U}_k$, then
$\dot\rho_j = \sum_{k\in\mathcal{C}} \mathbf{g}_k\cdot\mathbf{U}_k$.
\end{lemma}

\begin{proof}
By the chain rule,
$\dot\rho_j = \sum_k (\partial\rho_j/\partial\mathbf{R}_k)\cdot\dot{\mathbf{R}}_k$,
and $\mathbf{g}_i = \mathbf{0}$ for $i \notin \mathcal{C}$.
\end{proof}

\begin{proposition}[Pairwise exchange]\label{SI-prop:col_pair}
Let $\hat{\mathbf{n}} = \hat{\mathbf{n}}_p$, and let
$v_k = \hat{\mathbf{n}}\cdot\mathbf{V}_k$ $(k = p, j)$ be the normal
components, which equal $\tilde v_{k,z}$ because the third row of
$\mathbf{\Omega}_p^\top$ is $\hat{\mathbf{n}}^\top$. Then:
\begin{enumerate}
\item[(i)] The exchange changes the velocities only along $\hat{\mathbf{n}}$:
  $\mathbf{V}_k' = \mathbf{V}_k + (v_k' - v_k)\,\hat{\mathbf{n}}$, so the
  result does not depend on the choice of $\hat{\mathbf{t}}_1$, $\hat{\mathbf{t}}_2$.
\item[(ii)] Eq.~\eqref{eq:pair_exchange} is the unique non-trivial solution
  of conservation of normal momentum and kinetic energy, and it reverses the
  relative normal velocity: $v_j' - v_p' = -(v_j - v_p)$.
\item[(iii)] The total linear momentum and the kinetic energy of the pair
  are conserved.
\item[(iv)] The total angular momentum changes by
  \begin{equation}
  \Delta\mathbf{L} = (\mathbf{R}_p - \mathbf{R}_j) \times I\,\hat{\mathbf{n}},
  \qquad
  I = \frac{2M_pM_j}{M_p + M_j}\,(v_j - v_p),
\label{SI-eq:col_pair_1}
\end{equation}
  which vanishes only if $I = 0$ or $\mathbf{R}_p - \mathbf{R}_j \parallel \hat{\mathbf{n}}$.
\item[(v)] For $M_p = M_j$, the normal components are swapped:
  $v_p' = v_j$ and $v_j' = v_p$.
\end{enumerate}
\end{proposition}

\begin{proof}
\emph{(i)}
Since $\mathbf{\Omega}_p$ is orthogonal and only the $z$ components change,
$\mathbf{V}_k' - \mathbf{V}_k = \mathbf{\Omega}_p(\tilde{\mathbf{v}}_k' - \tilde{\mathbf{v}}_k)
= (v_k' - v_k)\,\hat{\mathbf{n}}$, the third column of $\mathbf{\Omega}_p$
being $\hat{\mathbf{n}}$.

\emph{(ii)}
Conservation of normal momentum and of normal kinetic energy reads
\begin{equation}
M_p(v_p - v_p') = M_j(v_j' - v_j), \qquad
M_p(v_p^2 - v_p'^2) = M_j(v_j'^2 - v_j^2).
\label{SI-eq:col_pair_2}
\end{equation}
Factorising the second equation of Eq.~\eqref{SI-eq:col_pair_2} as
$M_p(v_p - v_p')(v_p + v_p') = M_j(v_j' - v_j)(v_j' + v_j)$ and dividing by
the first (the non-trivial case $v_p' \neq v_p$) gives
$v_p + v_p' = v_j + v_j'$, i.e.\ $v_j' - v_p' = -(v_j - v_p)$. This linear
relation together with momentum conservation has the unique solution
Eq.~\eqref{eq:pair_exchange}, which can be checked by substitution.

\emph{(iii)}
By (i), $\Delta\mathbf{P} = \big(M_p(v_p' - v_p) + M_j(v_j' - v_j)\big)\hat{\mathbf{n}} = \mathbf{0}$.
Each velocity splits orthogonally as
$\lvert\mathbf{V}_k\rvert^2 = \lvert\mathbf{V}_k - v_k\hat{\mathbf{n}}\rvert^2 + v_k^2$.
The tangential parts are unchanged and the normal kinetic energy is conserved
by (ii), so the total kinetic energy is conserved.

\emph{(iv)}
From Eq.~\eqref{eq:pair_exchange},
$M_p(v_p' - v_p) = \frac{2M_pM_j}{M_p + M_j}(v_j - v_p) = I$, and by momentum
conservation $M_j(v_j' - v_j) = -I$. With Lemma~\ref{SI-lem:col_kick},
\begin{equation}
\Delta\mathbf{L} = \mathbf{R}_p \times I\hat{\mathbf{n}}
                 + \mathbf{R}_j \times (-I\hat{\mathbf{n}})
= (\mathbf{R}_p - \mathbf{R}_j)\times I\,\hat{\mathbf{n}}.
\label{SI-eq:col_pair_3}
\end{equation}
The two impulses are equal and opposite but act on different COMs, so they
form a couple unless the line joining the COMs is parallel to $\hat{\mathbf{n}}$.

\emph{(v)}
Setting $M_p = M_j$ in Eq.~\eqref{eq:pair_exchange} gives $v_p' = v_j$ and
$v_j' = v_p$.
\end{proof}

\begin{proposition}[Multi-body collision]\label{SI-prop:col_multi}
Assume the collision changes only the velocities $\mathbf{V}_k$, so that the
random-displacement velocities $\mathbf{W}_k$ are unchanged, and let
$\dot\rho_j < 0$. Then:
\begin{enumerate}
\item[(i)] Eq.~\eqref{eq:multi_collision} is the velocity change of smallest
  kinetic energy,
  $\tfrac12\sum_k M_k\lvert\Delta\mathbf{V}_k\rvert^2$, that turns the approach
  rate $\dot\rho_j$ into $-\dot\rho_j$.
\item[(ii)] The approach rate after the collision is $-\dot\rho_j > 0$.
\item[(iii)] The total linear momentum is conserved.
\item[(iv)] The total angular momentum is conserved.
\item[(v)] The kinetic energy changes by
  $\Delta E_{\mathrm{kin}} = -J\sum_{k\in\mathcal{C}} \mathbf{g}_k\cdot\mathbf{W}_k$,
  and is conserved for $\gamma = 0$.
\end{enumerate}
\end{proposition}

\begin{proof}
\emph{(i)}
By Lemma~\ref{SI-lem:col_rate}, the approach rate after the collision is
$\dot\rho_j + \sum_k \mathbf{g}_k\cdot\Delta\mathbf{V}_k$, so the requirement
is $\sum_k \mathbf{g}_k\cdot\Delta\mathbf{V}_k = -2\dot\rho_j$. Minimising
$\tfrac12\sum_k M_k\lvert\Delta\mathbf{V}_k\rvert^2$ subject to this
constraint, with multiplier $J$, gives
\begin{equation}
M_k\,\Delta\mathbf{V}_k = J\,\mathbf{g}_k
\quad\Longrightarrow\quad
\Delta\mathbf{V}_k = J\,\frac{\mathbf{g}_k}{M_k}.
\label{SI-eq:col_multi_1}
\end{equation}
Substituting into the constraint gives
$J\sum_k \lvert\mathbf{g}_k\rvert^2/M_k = J\Gamma = -2\dot\rho_j$, i.e.\
$J = -2\dot\rho_j/\Gamma$. Here $\Gamma > 0$ because
$\mathbf{g}_j = \hat{\mathbf{n}} \neq \mathbf{0}$.

\emph{(ii)}
$\dot\rho_j' = \sum_k \mathbf{g}_k\cdot(\mathbf{U}_k + \Delta\mathbf{V}_k)
= \dot\rho_j + J\Gamma = \dot\rho_j - 2\dot\rho_j = -\dot\rho_j > 0$.

\emph{(iii)}
By Lemma~\ref{SI-lem:col_kick} and Lemma~\ref{SI-lem:col_invariance},
$\Delta\mathbf{P}_{\mathrm{tot}} = \sum_k M_k\Delta\mathbf{V}_k
= J\sum_k \mathbf{g}_k = \mathbf{0}$.

\emph{(iv)}
By Lemma~\ref{SI-lem:col_kick} and Lemma~\ref{SI-lem:col_invariance} with
$\mathbf{r}_0 = \mathbf{0}$,
$\Delta\mathbf{L}_{\mathrm{tot}} = \sum_k \mathbf{R}_k\times M_k\Delta\mathbf{V}_k
= J\sum_k \mathbf{R}_k\times\mathbf{g}_k = \mathbf{0}$.
The same holds about any reference point, since the total momentum change is
zero.

\emph{(v)}
Expanding the square,
\begin{equation}
\Delta E_{\mathrm{kin}}
= \sum_k \Big(M_k\,\mathbf{V}_k\cdot\Delta\mathbf{V}_k
  + \tfrac12 M_k\lvert\Delta\mathbf{V}_k\rvert^2\Big)
= J\sum_k \mathbf{g}_k\cdot\mathbf{V}_k + \tfrac12 J^2\Gamma .
\label{SI-eq:col_multi_2}
\end{equation}
Since $J\Gamma = -2\dot\rho_j$, the last term of Eq.~\eqref{SI-eq:col_multi_2} is
$\tfrac12 J^2\Gamma = -J\dot\rho_j = -J\sum_k \mathbf{g}_k\cdot(\mathbf{V}_k + \mathbf{W}_k)$.
The $\mathbf{V}_k$ terms cancel, leaving
$\Delta E_{\mathrm{kin}} = -J\sum_k \mathbf{g}_k\cdot\mathbf{W}_k$. For
$\gamma = 0$, $\mathbf{W}_k = \mathbf{0}$ and $\Delta E_{\mathrm{kin}} = 0$.
\end{proof}

\begin{remark}[Robustness to errors in $\mathbf{g}_k$]\label{SI-rem:col_robust}
Parts (i), (ii) and (v) are algebraic identities that hold for \emph{any}
vectors $\mathbf{g}_k$, because $J$ is computed from the same $\mathbf{g}_k$
that define the impulse. Parts (iii) and (iv) hold for any $\mathbf{g}_k$
that satisfy Eq.~\eqref{eq:g_invariance}, which the correction of
Proposition~\ref{SI-prop:col_lsq} enforces to machine precision. Errors in
$\mathbf{g}_k$ therefore change only the direction of the impulse, never the
conservation properties.
\end{remark}

\begin{proposition}[Specular reflection]\label{SI-prop:col_reflect}
In mass-weighted coordinates $\mathbf{q}_k = \sqrt{M_k}\,\mathbf{R}_k$,
Eq.~\eqref{eq:multi_collision} is the mirror reflection of the velocity
$\dot{\mathbf{q}}_k = \sqrt{M_k}\,\mathbf{U}_k$ at the constraint surface
$\rho_j = 0$, and it conserves $\sum_k \tfrac12 M_k \lvert\mathbf{U}_k\rvert^2$
exactly.
\end{proposition}

\begin{proof}
In these coordinates
$\partial\rho_j/\partial\mathbf{q}_k = \mathbf{g}_k/\sqrt{M_k}$, whose squared
norm summed over $k$ is $\Gamma$. The unit normal of the constraint surface
is therefore $\boldsymbol{\nu}_k = \mathbf{g}_k/\sqrt{M_k\Gamma}$, and
$\boldsymbol{\nu}\cdot\dot{\mathbf{q}} = \sum_k \mathbf{g}_k\cdot\mathbf{U}_k/\sqrt{\Gamma}
= \dot\rho_j/\sqrt{\Gamma}$. The mirror reflection
$\dot{\mathbf{q}}' = \dot{\mathbf{q}} - 2(\boldsymbol{\nu}\cdot\dot{\mathbf{q}})\,\boldsymbol{\nu}$
gives
\begin{equation}
\sqrt{M_k}\,\Delta\mathbf{U}_k
= -\frac{2\dot\rho_j}{\sqrt{\Gamma}}\,\frac{\mathbf{g}_k}{\sqrt{M_k\Gamma}}
\quad\Longrightarrow\quad
\Delta\mathbf{U}_k = -\frac{2\dot\rho_j}{\Gamma}\,\frac{\mathbf{g}_k}{M_k}
= J\,\frac{\mathbf{g}_k}{M_k},
\label{SI-eq:col_reflect_1}
\end{equation}
which is Eq.~\eqref{eq:multi_collision}, since $\Delta\mathbf{U}_k = \Delta\mathbf{V}_k$.
A reflection preserves length, so
$\lvert\dot{\mathbf{q}}'\rvert^2 = \lvert\dot{\mathbf{q}}\rvert^2$, i.e.\
$\sum_k M_k\lvert\mathbf{U}_k'\rvert^2 = \sum_k M_k\lvert\mathbf{U}_k\rvert^2$.
\end{proof}

This explains Proposition~\ref{SI-prop:col_multi}\,(v): the reflection conserves
the kinetic energy built from $\mathbf{U}_k$, while the physical kinetic
energy uses $\mathbf{V}_k = \mathbf{U}_k - \mathbf{W}_k$; the two differ by
the term in $\mathbf{W}_k$.

\begin{proposition}[Reduction to the pairwise exchange]\label{SI-prop:col_reduce}
Let $\mathcal{C} = \{p, j\}$ with $\mathbf{g}_j = \hat{\mathbf{n}}$,
$\mathbf{g}_p = -\hat{\mathbf{n}}$ and $\hat{\mathbf{n}} = \hat{\mathbf{n}}_p$,
and let $\gamma = 0$. Then Eq.~\eqref{eq:multi_collision} coincides with the
pairwise exchange Eq.~\eqref{eq:pair_exchange} for any masses $M_p$, $M_j$.
\end{proposition}

\begin{proof}
With $\mathbf{W}_k = \mathbf{0}$, $\dot\rho_j = v_j - v_p$ and
$\Gamma = 1/M_p + 1/M_j = (M_p + M_j)/(M_pM_j)$, so
\begin{equation}
J = -\frac{2M_pM_j}{M_p + M_j}\,(v_j - v_p) = -I,
\label{SI-eq:col_reduce_1}
\end{equation}
with $I$ as in Proposition~\ref{SI-prop:col_pair}\,(iv). Then
$\Delta\mathbf{V}_j = J\hat{\mathbf{n}}/M_j$ and
$\Delta\mathbf{V}_p = -J\hat{\mathbf{n}}/M_p$, i.e.
\begin{equation}
v_j' = v_j - \frac{2M_p}{M_p + M_j}(v_j - v_p), \qquad
v_p' = v_p + \frac{2M_j}{M_p + M_j}(v_j - v_p),
\label{SI-eq:col_reduce_2}
\end{equation}
which are exactly Eq.~\eqref{eq:pair_exchange}.
\end{proof}

\begin{remark}
In this limit, the rotation identity of Lemma~\ref{SI-lem:col_invariance}
requires $(\mathbf{R}_j - \mathbf{R}_p)\times\hat{\mathbf{n}} = \mathbf{0}$,
which is exactly the condition under which the pairwise exchange also
conserves angular momentum (Proposition~\ref{SI-prop:col_pair}\,(iv)). The two
collision rules therefore agree on all conserved quantities whenever a single
molecule shapes the boundary.
\end{remark}

\end{document}